\documentclass[aps,pra,reprint,amsmath,amssymb,superscriptaddress,longbibliography]{revtex4-2}
\usepackage{graphicx}
\usepackage{bm}
\usepackage{mathtools}
\usepackage{booktabs}
\usepackage{multirow}
\usepackage{mathrsfs}
\usepackage{xcolor}
\usepackage{microtype}
\usepackage{hyperref}
\usepackage{cleveref}
\usepackage{enumitem}
\usepackage{algpseudocode}
\usepackage{tcolorbox}
\newcounter{napicalgorithm}
\usepackage{tikz}
\usetikzlibrary{arrows.meta,positioning,calc,fit,shapes.geometric}

\hypersetup{colorlinks=true,citecolor=blue!55!black,linkcolor=blue!55!black,urlcolor=blue!55!black}

\newcommand{\Tr}{\operatorname{Tr}}
\newcommand{\cov}{\operatorname{cov}}
\newcommand{\unwrap}{\operatorname{unwrap}}

\begin{document}

\title{Photonic circuit compilation under hardware noise for anharmonic molecular vibrational dynamics}

\author{Hamid Reza Naeij}
\email[Corresponding author: ]{hnaeij@mail.uni-paderborn.de}
\affiliation{Institute for Photonic Quantum Systems (PhoQS) and Department of Computer Science,\\ Paderborn University, Germany}
\author{Sadegh Shokatian}
\email{Sadegh@tensorchem.xyz}
\affiliation{TensorChem Technologies Inc., Vancouver, British Columbia, Canada}
\begin{abstract}
Continuous-variable photonic systems provide a suitable platform for simulating molecular vibrations, but hardware noise can compromise the nonlinear operations required for anharmonic dynamics. We introduce a noise-aware photonic interaction compiler (NAPIC) that selects among photonic circuits implementing the same ideal cubic or quartic interaction while keeping the molecular Hamiltonian and propagation protocol fixed. 
The compiler evaluates photon loss, finite-resource nonlinear-gate noise, and errors in optical phase and nonlinear gate strength throughout elementary gate sequences, using molecular-observable accuracy to guide circuit selection under resource constraints.
In simulations of three-mode water dynamics under synthetic hardware noise, the compiled photonic circuit captures the short-time redistribution of vibrational excitation and yields closer agreement with vibrational configuration interaction (CI) than the harmonic approximation does for the survival probabilities and mean mode occupations. 
Transition frequencies estimated from the phase evolution of vibrational coherences lie below the corresponding harmonic predictions for fundamental, overtone, and combination transitions. 
For all transitions studied, the photonic frequency estimates are closer to the vibrational CI values than to the experimental band origins, indicating that the adopted force field contributes to the discrepancy with experiment.
We also quantify resource costs and molecular-observable errors for two photonic circuits implementing the same quartic interaction.
These results establish a framework connecting photonic circuit design, hardware noise and the preservation of anharmonic molecular vibrational dynamics.
\end{abstract}
\maketitle
\section{Introduction}
\label{sec:introduction}
Molecular vibrations play a central role in molecular dynamics by coupling nuclear motions, redistributing energy among bonds, and influencing the pathways of chemical reactions
\cite{Christiansen2007,MeyerWorth2003}. Although the harmonic normal-mode
approximation provides an effective description near equilibrium, realistic
nuclear motion becomes increasingly anharmonic as the system explores
regions farther from the equilibrium geometry. In this regime, cubic and
quartic terms in the potential shift vibrational frequencies, couple
nominally independent normal modes, generate resonances, and drive
intramolecular vibrational energy redistribution
\cite{BowmanCarringtonMeyer2008,Conte2023,KarmakarKeshavamurthy2020}.
These effects are important in high-resolution vibrational spectroscopy,
reaction dynamics, energy flow, tunnelling, and chemical kinetics \cite{Christiansen2007,UzerMiller1991,Kastner2014}. 
Moreover, vibrational observables are widely used to probe molecular structure,
solute-solvent interactions, conformational dynamics, biochemical
processes, and functional materials \cite{Baiz2020}. In reactive systems,
finite-rate vibrational energy redistribution can alter reaction pathways
and rates \cite{KarmakarKeshavamurthy2020}, while anharmonic nuclear motion
can produce substantial corrections to rate constants obtained from
harmonic treatments \cite{Schmalz2020}. Large-amplitude motion is especially
important in hydrogen-bonded and proton-transfer systems, where anharmonic
coupling and tunnelling are closely connected to the underlying chemical
dynamics \cite{Vener1994,Murdock2010}. Accurate simulation of anharmonic
vibrational dynamics is therefore important for connecting spectroscopy
with multidimensional quantum nuclear dynamics and for resolving coupled
nuclear motion beyond the harmonic approximation
\cite{Beck2000,Meyer2012}.

Harmonic normal modes are approximately separable, whereas anharmonic
interactions generate correlated multimode wave functions whose direct
representation grows rapidly with the number of active coordinates and
accessible excitations \cite{BowmanCarringtonMeyer2008}. Although classical
computational approaches can treat many anharmonic vibrational problems
accurately, their cost can increase rapidly as the number of coupled modes
and relevant excitations grows \cite{BowmanCarringtonMeyer2008,Christiansen2007,Beck2000,Meyer2012}. This increasing complexity motivates
complementary quantum approaches. 

Bosonic quantum platforms are well suited to vibrational simulation because each molecular vibrational mode can be encoded directly in a corresponding oscillator mode of the device. This
correspondence has motivated boson-sampling formulations of molecular
vibronic spectra \cite{Huh2015}, experimental photonic simulations of
molecular vibrational dynamics \cite{Sparrow2018}, and vibronic sampling on superconducting bosonic processors \cite{Wang2020}.
Recent work has classified photonic simulation methods by their underlying molecular approximations, identifying when coherent- or squeezed-state architectures suffice in place of a full Gaussian boson sampling setup
\cite{Eickmann2026}. Complementary
algorithmic work has developed real-time simulation and Trotter-based
methods for vibrational Hamiltonians on bosonic quantum devices
\cite{Malpathak2025,Malpathak2026}. Within this broader bosonic setting,
continuous-variable (CV) photonics is particularly well suited to polynomial
vibrational Hamiltonians: molecular coordinates can be encoded directly
in optical quadratures, quadratic terms are generated by Gaussian
transformations, and cubic and quartic anharmonicities require
non-Gaussian resources
\cite{LloydBraunstein1999,BraunsteinVanLoock2005,Weedbrook2012}.
Systematic decompositions of polynomial CV operations
provide explicit routes from these molecular interactions to photonic gate
sequences
\cite{SefiVanLoock2011,Kalajdzievski2018,Kalajdzievski2019}.
Cubic-phase resources offer a compact nonlinear primitive
\cite{Budinger2024}, while measurement-induced cubic gates provide an
explicit realization using non-Gaussian resource states, adaptive
measurement, and feedforward \cite{Miyata2016}. Recent programmable and
extensible nonlinear photonic platforms further motivate treating the
nonlinear optical hardware as a physical, noisy implementation rather than
as an ideal abstract gate \cite{Nielsen2025,Yu2026}.

Several studies have shown how to decompose polynomial CV operations into elementary photonic gates \cite{SefiVanLoock2011,Kalajdzievski2018,Kalajdzievski2019}, while others have developed fragmentation and Trotterization methods for simulating anharmonic molecular vibrations \cite{Malpathak2025,Malpathak2026}.
Hardware noise
introduces a further choice. Two circuits can implement exactly the
same molecular interaction yet produce different errors in vibrational
populations and coherences. During their execution, photons can be lost
from different intermediate states, and errors introduced by a
finite-resource cubic gate or an imperfect optical control can propagate
differently through the remaining gates. 
We aim to select a photonic circuit that preserves the vibrational observables of interest under hardware noise. With the molecular Hamiltonian and propagation scheme fixed, we propagate noise through the elementary gates of each candidate circuit and compare the predicted errors in these observables among circuits that meet the hardware resource constraints.

To achieve this aim, we introduce a \emph{noise-aware photonic
interaction compiler} (NAPIC) for anharmonic molecular vibrational
dynamics. Its distinctive contribution is to make the
noise exposure of intermediate signal and ancilla states a
criterion for selecting among exact realizations of the same
molecular interaction. Although the synthesis identities and beam
search are established, NAPIC connects their physical implementation
to molecular-observable accuracy: ideal cancellations need not
remove information already lost to the environment.
This focus complements photonic software \cite{Killoran2019},
the hybrid CV-DV Hamiltonian decomposition, mapping, and routing
of Genesis \cite{Chen2025}, and calibration-aware qubit compilation
\cite{Murali2019}. Specifically, NAPIC compares equivalent polynomial constructions by
propagating photon loss, finite-resource cubic-gate noise, and errors
in optical phase and nonlinear gate strength through each elementary
gate sequence, while keeping the molecular Hamiltonian and propagation
scheme fixed.
We evaluate the molecular-observable errors and
resource requirements of alternative exact
photonic implementations under identical noise
conditions. The validation benchmark examines how
these implementation choices affect short-time
anharmonic dynamics and assesses the numerical
resolution of their accuracy differences.

To perform this validation, we consider a three-mode
water $\mathrm{H_2O}$ benchmark to assess anharmonic
molecular vibrational dynamics under synthetic
photonic hardware-noise models. The analysis examines
population redistribution, survival probabilities,
vibrational coherence, and transition frequencies estimated
from coherence-phase evolution. Vibrational CI calculations for the same Hamiltonian and
experimental band origins provide complementary references
for assessing photonic implementation errors and
molecular-model limitations. We also evaluate the resource
requirements and molecular-observable errors of alternative
exact realizations of a quartic interaction, with independent
test states and numerical refinement checks.

The paper is organized as follows.
Section \ref{sec:molecular}
introduces the molecular Hamiltonian, its photonic encoding,
and the propagation scheme.
Section \ref{sec:architecture}
presents the compiler architecture and resource constraints.
Section \ref{sec:rewrites}
describes the photonic synthesis of cubic and quartic
interactions, while
Section \ref{sec:noise}
develops the hardware-noise models.
Section \ref {sec:noise-aware-evaluation}
defines the criteria for evaluating noisy implementations.
Section \ref{sec:napic-revised}
presents the NAPIC, circuit-selection procedure,
and computational and physical resource costs.
Section \ref{sec:bench}
reports the water benchmark.
Finally,
Section \ref{sec:conclusions}
discusses the results, limitations, and future directions.
\section{Model}
\label{sec:molecular}
This section defines the molecular Hamiltonian, its CV photonic encoding, and the propagation convention used throughout the paper.
\subsection{Vibrational Hamiltonian and photonic encoding}
\label{subsec:hamiltonian}
We consider a molecule with $N$ vibrational degrees of freedom,
described by dimensionless canonical coordinate and momentum operators
$\{\hat q_j,\hat p_j\}_{j=1}^{N}$ satisfying
\begin{equation}
[\hat q_j,\hat p_k]=i\delta_{jk}
\end{equation}
and set $\hbar=1$ throughout. The index $j$ labels a molecular
vibrational coordinate and all molecular parameters are assumed to
be expressed consistently in this coordinate and unit convention
before compilation.

For a molecular vibrational Hamiltonian including terms up to quartic order, we write \cite{Malpathak2025}
\begin{equation}
\hat H=\hat T+\hat V
=\hat H_2+\hat V_3+\hat V_4 
\label{eq:H}
\end{equation}
where $\hat T$ is the kinetic-energy operator, $\hat V$ is the potential-energy operator and
\begin{align}
&\hat T=
    \frac{1}{2}\sum_{j=1}^{N}
    \omega_j \hat p_j^{\,2}
    \label{eq:T}\\
    &\hat V_2
    =
    \frac{1}{2}\sum_{j=1}^{N}
    \omega_j \hat q_j^{\,2}
    +
    \sum_{j<k}h_{jk}\hat q_j\hat q_k
    \label{eq:V2}\\
    &\hat H_2
    =
    \hat T+\hat V_2
    \label{eq:H2}\\
    &\hat V_3
    =
    \frac{1}{3!}
    \sum_{i,j,k=1}^{N}
    V^{(3)}_{ijk}
    \hat q_i\hat q_j\hat q_k
    \label{eq:V3}\\
    &\hat V_4
    =
    \frac{1}{4!}
    \sum_{i,j,k,l=1}^{N}
    V^{(4)}_{ijkl}
    \hat q_i\hat q_j\hat q_k\hat q_l
    \label{eq:V4}\\
   &\hat V
    =
    \hat V_2+\hat V_3+\hat V_4
    \label{eq:Vtotal}
\end{align}
Here $\omega_j>0$ denotes the reference frequency
associated with coordinate $j$, and
$h_{jk}=h_{kj}\in\mathbb{R}$ describes bilinear harmonic
coupling between distinct coordinates. We use fixed,
scaled rectilinear coordinates for which the kinetic
energy has the diagonal form in Eq. \eqref{eq:T}.
In harmonic normal coordinates, $\omega_j$ are the
normal-mode frequencies and $h_{jk}=0$.
Coordinate-dependent kinetic terms are excluded. Moreover,
$V^{(3)}_{ijk}$ and
$V^{(4)}_{ijkl}$ are the real cubic and quartic force-constant tensors.
The latter may be chosen fully symmetric under permutations of their
indices, with the factors $1/3!$ and $1/4!$ fixing the coefficient
convention used throughout the paper. 
Hamiltonians of the form Eq. \eqref{eq:H} are standard starting points for anharmonic
vibrational calculations and bosonic quantum simulations
\cite{BowmanCarringtonMeyer2008,Malpathak2025,Malpathak2026}.

In the photonic representation, each molecular vibrational degree of
freedom is associated with a single optical signal mode, whose
annihilation and creation operators $\hat a_j$ and $\hat a_j^\dagger$
satisfy
\begin{equation}
[\hat a_j,\hat a_k^\dagger]=\delta_{jk}
\end{equation}
We define the dimensionless optical quadratures
\begin{equation}
    \hat X_j=
    \frac{\hat a_j+\hat a_j^\dagger}{\sqrt{2}},
    \qquad
    \hat P_j=
    \frac{\hat a_j-\hat a_j^\dagger}{i\sqrt{2}}
\label{eq:optical-quadratures}
\end{equation}
for which
$[\hat X_j,\hat P_k]=i\delta_{jk}$.
The molecular-to-photonic encoding is therefore
\begin{equation}
    \hat q_j\longmapsto\hat X_j,
    \qquad
    \hat p_j\longmapsto\hat P_j 
\label{eq:encoding}
\end{equation}
The photon-number operator for optical or signal mode $j$ is
\begin{equation}
\hat n_j=
\hat a_j^\dagger\hat a_j
=
\frac{1}{2}
\left(
 \hat X_j^2+\hat P_j^2-1
\right)
\label{eq:number}
\end{equation}
Hamiltonians that are at most quadratic in the optical quadratures
generate Gaussian transformations \cite{Weedbrook2012}. Hence the
harmonic block $\hat H_2$ in Eq. \eqref{eq:H} can be implemented entirely with Gaussian
optics, whereas the cubic and quartic terms in
Eqs. \eqref{eq:V3} and \eqref{eq:V4} require non-Gaussian resources.
Systematic CV decompositions provide multiple exact
or structured realizations of such polynomial interactions
\cite{SefiVanLoock2011,Kalajdzievski2019}
. This nonuniqueness
is the starting point of NAPIC: the molecular interaction is held fixed,
while its physically distinct but mathematically equivalent photonic
realizations are generated and compared.

\subsection{Molecular propagation}
\label{subsec:propagation}
Let $t$ denote simulated molecular time and let $t_{\rm f}$ be the
final molecular propagation time. The target unitary is
\begin{equation}
\hat U(t_{\rm f})=e^{-i\hat H t_{\rm f}}
\label{eq:targetU}
\end{equation}
We divide the interval $[0,t_{\rm f}]$ into $n_t$ equal propagation
steps
\begin{equation}
\Delta t=\frac{t_{\rm f}}{n_t}
\label{eq:deltat}
\end{equation}
and use the symmetric second-order kinetic-potential product formula
\cite{Malpathak2026}
\begin{equation}
\hat U_{\Delta t}=
e^{-i\hat T\Delta t/2}
e^{-i\hat V\Delta t}
e^{-i\hat T\Delta t/2}
\label{eq:strang}
\end{equation}
The complete propagation is approximated by
\begin{equation}
\hat U(t_{\rm f})
\simeq
\left(\hat U_{\Delta t}\right)^{n_t}
\label{eq:full-propagator}
\end{equation}
Formally, the second-order symmetric Trotterization in Eq. \eqref{eq:strang} has a local
splitting error $O(\Delta t^3)$ and a global second-order
error at fixed $t_{\rm f}$. Because the bosonic operators
are unbounded, however, the numerical benchmarks do not
rely on this formal order alone. The molecular time step and the signal and ancilla
Fock-space cutoffs are examined through separate
numerical refinement tests. The molecular splitting
exhibits the expected second-order behavior.
Cutoff sensitivity and the scope of the numerical
uncertainty estimates are discussed in the
Supplemental Material.

The decomposition in
Eqs. \eqref{eq:T}-\eqref{eq:Vtotal} is particularly useful for the
present compilation problem because all terms in $\hat V$ depend only
on mutually commuting molecular coordinates. For arbitrary monomials
\begin{equation}
\left[
\hat q_{i_1}\cdots\hat q_{i_r},
\hat q_{j_1}\cdots\hat q_{j_s}\right]=0
\label{eq:qcommute}
\end{equation}
means that all coordinate-only polynomial interactions commute with one another. Consequently
\begin{equation}
e^{-i\hat V\Delta t}=
e^{-i\hat V_2\Delta t}
e^{-i\hat V_3\Delta t}
    e^{-i\hat V_4\Delta t}
\label{eq:potential-factorization}
\end{equation}
The individual coordinate-polynomial contributions within
$\hat V_3$ and $\hat V_4$ can also be reordered or regrouped
exactly. More generally, the same molecular interaction can
be expressed in different but algebraically equal polynomial
forms. We call a transformation between such forms an
\emph{exact polynomial rewrite}. Since these expressions
involve only commuting position operators, choosing one form
over another introduces no additional \emph{potential-sector}
product-formula error. The compiler therefore compares
alternative physical implementations without changing the
target interaction.

The molecular Hamiltonian, propagation step $\Delta t$, and
kinetic-potential splitting convention are held fixed when candidate
photonic circuits are compared. The Gaussian contribution
$e^{-i\hat V_2\Delta t}$ is treated as part of the Gaussian optical
layer, whereas NAPIC searches over alternative exact realizations of
the cubic and quartic phases. Any difference between two candidates
therefore originates from their physical optical synthesis and the
noise accumulated during that synthesis, rather than from a change in
the underlying molecular model or propagation formula.
The corresponding photonic implementation, physical execution time,
resource constraints, and backend noise information are introduced in
Section \ref{sec:architecture}. Here, backend denotes the specific photonic
hardware platform or hardware model used for compilation, including its
available native operations, resource constraints, operation durations,
and calibrated noise parameters.

\begin{figure*}[t]
\centering
\includegraphics[width=0.9\textwidth]{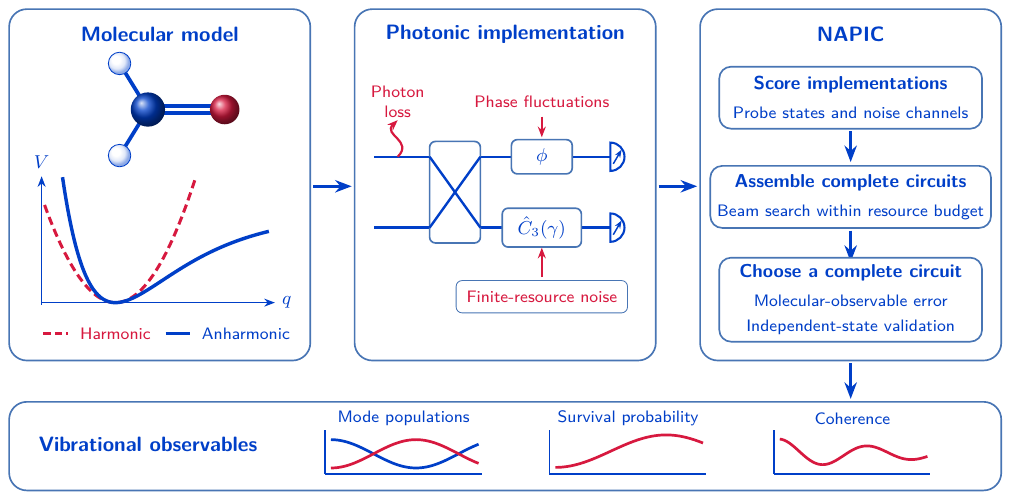}
\caption{NAPIC workflow for photonic simulation of anharmonic
molecular vibrational dynamics. The molecular Hamiltonian and
propagation protocol are held fixed while exact alternative
interaction constructions are translated into elementary optical
operations and assessed under photon loss, finite-resource gate
noise, and phase fluctuations. Local screening and resource-constrained
search identify complete circuits for noisy propagation. Final
selection uses molecular-observable errors, followed by independent
validation. The optical circuit and observable trajectories
are schematic.}
\label{fig:napic-workflow}
\end{figure*}

\section{Compiler architecture}
\label{sec:architecture}
Figure \ref{fig:napic-workflow} summarizes the NAPIC workflow. Starting from
a fixed molecular Hamiltonian and propagation protocol, the compiler
constructs exact alternatives for the nonlinear interactions, converts
each alternative into an explicit photonic circuit, attaches
backend-specific physical information and noise to its elementary
operations, and only then compares competing implementations. The
architecture is organized into four successive \emph{compiler layers}.

\subsection{Compiler layers}
\label{subsec:compiler-layers}
\paragraph{\textbf{Molecular specification layer.}}
The first layer records the molecular problem that is to remain invariant
during compilation. It contains the Hamiltonian coefficients in
Eqs. \eqref{eq:H}-\eqref{eq:V4}, coordinate labels and symmetries,
the propagation parameters $(t_{\rm f},\Delta t)$, the admissible family
of initial molecular states, and the molecular observables used for final
validation. This separation is important because NAPIC is not intended
to optimize the molecular force field itself. Holding these quantities
fixed ensures that a difference between two compiled circuits can be
attributed to their photonic implementation rather than to a different
chemical model.

For compilation purposes, the nonlinear potential
$\hat V_3+\hat V_4$ is partitioned into $M$ commuting interaction blocks
\begin{equation}
\hat V_3+\hat V_4=
\sum_{m=1}^{M}\hat W_m 
\label{eq:interaction-blocks}
\end{equation}
where each $\hat W_m$ is either an individual cubic or quartic term or a
chosen commuting group of such terms. Once the nonlinear potential is partitioned into interaction blocks
$\{\hat W_m\}$, this partition is kept unchanged throughout the
compilation. Thus, all alternative photonic realizations of a given
$\hat W_m$ are evaluated on the same local molecular interaction and
are compared consistently during both local channel characterization
and the final circuit search.

\paragraph{\textbf{Exact-rewrite layer.}}
For every nonlinear block $\hat W_m$, the compiler constructs a finite
rewrite graph
\begin{equation}
\mathcal R_m=(\mathcal V_m,\mathcal E_m)
\label{eq:rewrite-graph}
\end{equation}
where each vertex in $\mathcal V_m$ represents a polynomial form that is
exactly equivalent to the target interaction $\hat W_m$, and each edge in
$\mathcal E_m$ represents an allowed exact algebraic transformation
between two such forms.

To make rewrite-candidate generation finite and reproducible, the rewrite
layer employs a fixed library $\mathcal T$ of admissible templates rather
than applying algebraic identities without restriction. Here, a rewrite
candidate denotes an exact algebraic realization of the target interaction
block $\hat W_m$. The library includes polarization identities,
signed-square factorizations, discrete rescalings, and selected
collective-coordinate transformations. Continuous rewrite parameters are
restricted to prescribed finite sets; for example, the scale parameter
$r$ introduced in Section \ref{sec:rewrites} is sampled from a finite grid,
and the application of rewrite templates is limited to a maximum depth
$D_{\max}$. The resulting rewrite candidates are then passed to the
photonic-circuit layer for physical realization.

After each transformation, a copy of the candidate
expression is expanded into a canonical polynomial
and checked for exact equality with $\hat W_m$,
treating the supplied molecular coefficients as fixed
symbolic constants and using exact arithmetic for
template coefficients. Each vertex retains the
unexpanded construction, including its factors,
coefficients, and scaling parameters, because distinct
decompositions can yield different optical circuits.
Duplicate copies of the same construction are removed, while
distinct constructions of the same interaction are retained.
Each rewrite rule is applied only to expressions that match
its algebraic form. Adjustable parameters are selected from
fixed finite lists, and limits are imposed on both the number
of successive rewrites and the size of the resulting expressions.
These restrictions keep candidate generation finite and reproducible.

The goal of the exact-rewrite layer is to expose alternative algebraic
realizations of the same molecular interaction while keeping the target
interaction unchanged. This layer is therefore purely algebraic and acts
before numerical truncation, hardware constraints, or noise models are
introduced. Backend-specific admissibility and physical implementation are
considered only in the subsequent photonic-circuit layer. The explicit
rewrite constructions considered in this work are presented in
Section \ref{sec:rewrites}.

\paragraph{\textbf{Photonic implementation layer.}}
Each surviving polynomial candidate is translated into one or more
physical implementation templates drawn from the backend gate library
$\mathscr{G}$. These templates may include Gaussian basis transformations
followed by cubic-phase resources, ancilla-mediated constructions, or a
calibrated backend-native direct nonlinear operation when the latter
implements the same target interaction. Thus, a single algebraic node in
the rewrite graph may admit several physically distinct photonic
realizations.
The resulting circuit may contain Gaussian basis changes,
single- or collective-mode cubic-phase operations, direct nonlinear
modules, temporary interaction ancillas, measurements, feedforward, and
reset or mode-reuse operations. Here, a temporary ancillary optical mode is
an auxiliary photonic mode introduced solely as an implementation resource
for nonlinear interactions, particularly for the synthesis of quartic
phases. It does not represent an additional molecular degree of freedom and
is ideally returned to its initial state after the interaction.
Reusable interaction ancillas are distinguished from
consumed non-Gaussian resource modes and additional
auxiliaries required for preparation, injection, and
detection. Resource accounting includes their maximum
simultaneous number, the number of resource states
consumed, and preparation and reset times in the execution
schedule. Ideal closure of an ancilla trajectory permits
reuse but does not eliminate its hardware or preparation
cost.

This layer converts an algebraically valid realization into one or more
explicit physical circuits. Hardware constraints can therefore eliminate
photonic implementation candidates $c$ at this stage, for example because of unavailable mode
connectivity, excessive squeezing, nonlinear strengths outside the
calibrated operating range, or an ancilla trajectory that exceeds the
allowed storage time. Importantly, two candidates that implement the same
molecular operator can produce different intermediate optical states and
therefore experience different hardware errors during their execution.

\paragraph{\textbf{Noisy executable layer.}}
The final compiler layer assigns physical execution information
and noise models to every elementary operation. The backend (hardware and noise) specification $\mathcal N$ collects
the information needed to construct the noisy channel for
each candidate circuit. It includes operation durations,
mode-dependent photon-loss rates, phase-noise parameters,
noise models for finite-resource nonlinear gates,
control-error distributions, detector efficiencies, and
heralding statistics, including relevant correlations
over time and between operations. For each candidate photonic circuit $c$, these data define a noisy channel
$\mathcal E_{c,\boldsymbol\delta}$ conditional on calibration
parameters $\boldsymbol\delta$, and the corresponding ideal
channel $\mathcal U$. Heralded operations are represented by
their success and failure maps. Noise acts throughout the
physical sequence, including storage and feedforward delays;
errors already included in a calibrated gate channel are not
counted again. This resolution is essential because exact
polynomial rewrites can produce different intermediate photon
populations, ancilla displacements, and control strengths,
leading to different hardware errors despite implementing
the same ideal interaction.

After the four compiler layers, resource-infeasible photonic
implementations are discarded. The remaining implementations are
evaluated using representative encoded nuclear states and molecular
observables. These local scores, together with the resource requirements,
are used for Pareto pruning and to guide a budget-constrained search over
complete molecular circuits. Because the local scores do not necessarily
predict the performance of a candidate in every full-circuit context, this
pruning step is treated as heuristic. The surviving complete circuits are
therefore compared at the propagation level on validation states under the
same resource constraints. Final performance is then assessed on
independent test states that were not used during scoring or circuit
selection.

\subsection{Physical execution time and resource constraints}
\label{subsec:resources}
The molecular time introduced in Section \ref{subsec:propagation} must be
distinguished from the time required to execute the corresponding
photonic circuit. We denote physical optical time by $s$. For a
candidate circuit $c$, let
\begin{equation}
\label{eq:elementary}
 g=1,\ldots,N_g(c)
\end{equation}
index its elementary photonic operations, where $N_g(c)$ is the total
number of operations in the photonic circuit, and let $\tau_g$ be the
physical duration of operation $g$.
The step $\Delta t$ determines the target
evolution $e^{-i\hat H\Delta t}$, whereas $\tau_g$ specifies the physical
duration over which operation $g$ is exposed to loss, drift, and other
time-dependent hardware imperfections. Their relation therefore depends
on the chosen photonic implementation and backend.

We denote the total time required to execute candidate circuit
$c$ by $\tau_{\rm opt}(c)$, called the total optical latency.
When all operations are performed one after another without overlap, we have
\begin{equation}
\tau_{\rm opt}(c)=
\sum_{g=1}^{N_g(c)}\tau_g
\end{equation}
whereas for a backend allowing parallel operations,
$\tau_{\rm opt}$ is defined as the duration of the corresponding critical
execution path. The same backend convention is used for every candidate
in a comparison.
Each implementation requires an explicit schedule
specifying operation start and end times, mode conflicts,
feedforward dependencies, and storage intervals.
Overlapping operations are propagated using their joint
driven evolution, with each noise contribution counted
once. 

To ensure that improvements in noise performance are evaluated under
physically meaningful resource requirements, the compiler records the
cost of each photonic implementation explicitly. Each candidate circuit
$c$ is characterized by the resource vector
\begin{equation}
\bm R(c)=\left(N_3,N_{\rm dir},N_a,\zeta_{\max},\tau_{\rm opt},N_{\rm meas},-\log p_{\rm acc}\right)
\label{eq:resourcevector}
\end{equation}
Here $N_3$ is the number of cubic-phase-resource calls,
$N_{\rm dir}$ is the number of backend-native direct nonlinear operations,
$N_a$ is the maximum number of simultaneously active interaction ancillas,
$\zeta_{\max}\ge 0$ is the largest squeezing magnitude required by the
Gaussian transformations, $\tau_{\rm opt}$ is the optical circuit latency,
and $N_{\rm meas}$ is the number of measurement/feedforward operations.
The quantity $p_{\rm acc}\in(0,1]$ is the total acceptance probability
associated with heralded operations; $p_{\rm acc}=1$ for a deterministic
implementation. The use of $-\log p_{\rm acc}$ makes independent
acceptance probabilities additive when this approximation is applicable,
while the full state dependence of heralded operations is retained in
the channel model whenever necessary.
Eq. \eqref{eq:resourcevector} collects the resources used for budget
constraints and local screening; it is not an exhaustive
circuit-resource inventory. Additional gate counts,
depths, and total auxiliary-mode requirements are
reported separately.

The resource vector is intentionally not collapsed into a universal
single-number gate cost. Non-Gaussian resource states, squeezing,
ancilla lifetime, propagation time, and heralding overhead correspond
to distinct experimental limitations and can dominate in different
photonic platforms. Instead, the backend specifies an admissible resource
budget
\begin{equation}
\mathcal B=(\mathcal B_3,\mathcal B_{\rm dir},\mathcal B_a,\mathcal B_\zeta,
\mathcal B_\tau,\mathcal B_{\rm meas},\mathcal B_{\rm acc})
\label{eq:budgetvector}
\end{equation}
with components corresponding to those of
Eq. \eqref{eq:resourcevector}. A candidate photonic circuit is retained only if it satisfies
the applicable componentwise resource limits. Additional hard conditions,
such as mode connectivity, maximum nonlinear strength, ancilla lifetime,
or the calibrated operating interval of a native nonlinear module, are
enforced before noise-aware channel scoring.
These quantities are subsequently used in two distinct ways. First,
resource-infeasible candidates are rejected before expensive channel
simulation. Second, the surviving $\bm R(c)$ values enter the Pareto
comparison and budgeted global search, ensuring that reported improvements
in molecular accuracy are compared at physically meaningful cost.

\begin{table*}[t]
\centering
\caption{Photonic operation library considered by NAPIC, including
elementary operations and composite constructions.
Collective cubic phases and conditional ancilla couplings
are decomposed into elementary gates before resource
counting and noise evaluation.}
\label{tab:gatelibrary}
\renewcommand{\arraystretch}{1.65}
\setlength{\tabcolsep}{7pt}
\footnotesize
\begin{tabular}{
|p{0.14\textwidth}|
 p{0.16\textwidth}|
 p{0.28\textwidth}|
 p{0.28\textwidth}|}
\hline
\multicolumn{1}{|c|}{\textbf{Operation}}
&
\multicolumn{1}{c|}{\textbf{Ideal action}}
&
\multicolumn{1}{c|}{\textbf{Physical realization}}
&
\multicolumn{1}{c|}{\textbf{Role in NAPIC}}
\\
\hline
\hline
{\raggedright Gaussian operation $G$\par}
&
\multicolumn{1}{c|}{ $\hat{\bm r}\mapsto S\hat{\bm r}+\bm d$\par}
&
{\raggedright
Interferometers, phase shifts, squeezing, and displacement\par}
&
{\raggedright
Quadratic evolution and basis transformations.\par}
\\

{\raggedright Single-mode cubic phase gate\par}
&
\multicolumn{1}{c|}{
$e^{i\gamma\hat X^3}$\par}
&
{\raggedright
Resource-state gate or native cubic operation\par}
&
{\raggedright
Non-Gaussian primitive for cubic interactions.\par}
\\

{\raggedright Collective cubic-phase gate  \par}
&
\multicolumn{1}{c|}{
$e^{i\gamma\hat\ell^3}$\par}
&
{\raggedright
Gaussian basis change, cubic phase, and inverse transformation\par}
&
{\raggedright
Implements cubic phases of collective coordinates.\par}
\\

{\raggedright Conditional ancilla coupling\par}
&
\multicolumn{1}{c|}{
$e^{i\alpha Q(\hat{\bm X})\hat X_a}$ or
$e^{i\beta Q(\hat{\bm X})\hat P_a}$\par}
&
{\raggedright
Gaussian basis transformations and cubic-phase synthesis of
$Q(\hat{x})\hat{X}_a$ or $Q(\hat{x})\hat{P}_a$
\par}
&
{\raggedright
Synthesizes quartic interactions from conditional cubic couplings.\par}
\\

{\raggedright Direct nonlinear interaction\par}
&
\multicolumn{1}{c|}{
$\hat U_{\rm dir} (\lambda)$\par}
&
{\raggedright
Backend-specific nonlinear module implementing the specified
target interaction\par}
&
{\raggedright
Direct implementation of supported nonlinear interactions.\par}
\\

{\raggedright Measurement\par}
&
{\raggedright
Homodyne or number measurement\par}
&
{\raggedright
Optical detection with optional feedforward\par}
&
{\raggedright
Nonlinear-gate implementation, heralding, and readout.\par}
\\
\hline
\end{tabular}
\end{table*}

\subsection{Photonic operation library}
\label{subsec:gatelibrary}
The conversion from an exact polynomial rewrite to a physical circuit
requires an explicit backend gate library $\mathscr{G}$.
The library is deliberately small at the abstract compiler level: it
contains only the primitive classes needed to realize the Gaussian
harmonic evolution, synthesize cubic interactions, mediate quartic
interactions, incorporate platform-native nonlinear operations, and perform
the measurements required by measurement-induced gates or molecular
readout.

We collect the optical position quadratures into the vector
$\hat{\boldsymbol X}$ and all position and momentum
quadratures into the vector $\hat{\boldsymbol r}$
\begin{equation}
\hat{\bm X}
= (\hat X_1,\ldots,\hat X_N)^T,
\qquad
\hat{\bm r} =
(\hat X_1,\hat P_1,\ldots,\hat X_N,\hat P_N)^T
\label{eq:compact}
\end{equation}
A Gaussian operation transforms the phase-space quadrature vector as
$\hat{\bm r}\mapsto S\hat{\bm r}+\bm d$, where $S$ is a real
symplectic matrix and $\bm d$ is a real displacement vector
\cite{Weedbrook2012}. To represent the linear combinations of optical position quadratures
that arise in the synthesis of multimode cubic interactions, we define
the collective position quadrature
\begin{equation}
\hat\ell=\bm v^{T}\hat{\bm X}=
\sum_{j=1}^{N} v_j\hat X_j,
\qquad
\bm v=(v_1,\ldots,v_N)^T\in\mathbb{R}^{N}
\label{eq:collective-cubic}
\end{equation}
where $\hat X_j$ is the position quadrature of optical mode $j$, and
$\bm v$ is a real coefficient
vector whose component $v_j$ specifies the weight of mode $j$ in the
collective quadrature $\hat\ell$.
Thus, $\hat{\ell}$ represents a real linear combination of commuting
position quadratures. Such collective quadratures arise naturally when
multimode cubic interactions are rewritten as cubic phases $e^{i\gamma\hat{\ell}^{3}}$. The coefficient $\gamma\in\mathbb{R}$ contains the required interaction strength for
the molecular propagation step being compiled.

Table \ref{tab:gatelibrary} summarizes the baseline photonic operations
used by NAPIC. Gaussian operations implement the harmonic molecular
evolution and the basis transformations required around nonlinear
operations. The third-order anharmonic terms in $\hat V_3$ are synthesized
using cubic-phase operations. In particular, the polarization identities
introduced in Section \ref{sec:rewrites} express multimode cubic interactions
as cubes of collective quadratures, which can be implemented through a
Gaussian basis transformation, a single-mode cubic-phase operation, and
the inverse transformation.
The fourth-order anharmonic terms in $\hat V_4$ can be implemented either
through synthesized quartic constructions or, when supported by the
backend, through a direct nonlinear interaction, meaning a native
nonlinear operation whose ideal action realizes the target quartic
interaction without further ancilla-mediated synthesis. In the synthesized approach, a temporary
ancillary optical mode mediates conditional interactions of the form
$e^{i\alpha Q(\hat{\bm X})\hat X_a}$ or
$e^{i\beta Q(\hat{\bm X})\hat P_a}$, where $Q(\hat{\bm X})$ is a real polynomial of degree at most two in the
position quadratures of the photonic modes that encode the molecular
vibrational degrees of freedom. These conditional couplings are used to generate
quartic square phases through the closed-loop construction developed in
Section \ref{sec:rewrites}. The ancilla is therefore an implementation
resource rather than an additional molecular degree of freedom and,
ideally, returns to its initial state after the interaction.

Alternatively, a calibrated direct nonlinear operation is represented
by $\hat U_{\mathrm{dir}}(\lambda)$, where $\lambda$ denotes its
backend-dependent interaction parameter. Such an operation is admitted
as an exact implementation candidate only when its ideal action matches
the target molecular interaction, up to a global phase. In particular, Kerr and cross-Kerr interactions are
generated by photon-number polynomials and are not
identical to quartic phases depending only on position
quadratures. The present baseline instead implements
quartic interactions through ancilla-mediated Gaussian
and cubic-phase sequences and contains no Kerr or
cross-Kerr gates. Any future Kerr-based implementation
must include the synthesis needed to obtain the target
interaction, together with its resource costs, noise,
and any approximation error \cite{SefiVanLoock2011}.
Measurements are also included because measurement-induced
nonlinear operations, heralding, and molecular readout
may require explicit detection and classical feedforward.

Table \ref{tab:gatelibrary} does not imply that every photonic platform
provides the same set of operations. Rather, $\mathcal G$ specifies the
photonic operations available to the compiler for a given hardware model;
unavailable operations can be removed, while calibrated direct nonlinear
modules or experimentally characterized channels can be included. What
matters for NAPIC is that every candidate is ultimately reduced to an
explicit photonic sequence whose physical resources and noise can be
evaluated consistently on the same backend.

\section{Photonic synthesis of anharmonic interactions}
\label{sec:rewrites}
The compiler architecture of Section \ref{sec:architecture} separates
algebraic equivalence from physical implementation. This section specifies
the exact transformations used to generate alternative realizations of
each nonlinear molecular interaction block $\hat W_m$, and then explains
why these alternatives must ultimately be compared after decomposition
into elementary photonic operations. The objective is not to modify the
molecular Hamiltonian, but to construct mathematically equivalent
realizations of the same cubic or quartic interaction that can differ in
their physical resource requirements and sensitivity to hardware noise.
Throughout this section, $\hat x$, $\hat y$, and $\hat z$ denote mutually
commuting position quadratures of the signal, i.e., the photonic modes that encode
the molecular vibrational degrees of freedom. To implement a general square phase, we introduce a temporary ancillary
optical mode with quadratures $\hat X_a$ and $\hat P_a$.

\subsection{Decomposition of cubic interactions into cubic-phase gates}
\label{subsec:cubic-rewrites}
The cubic part of the molecular potential in Eq. \eqref{eq:V3} contains products of commuting
position quadratures. Such multivariate monomials can be rewritten
exactly as sums of cubes of linear combinations of those quadratures.
This is useful because the photonic operation library of
Section \ref{subsec:gatelibrary} contains a cubic-phase primitive, while
Gaussian transformations can map a collective quadrature onto a single
optical mode. In this regard, polarization identities provide a systematic route for mapping molecular
cubic interactions to Gaussian-cubic photonic gate sequences
\cite{SefiVanLoock2011,Kalajdzievski2019}.

As an illustrative example of a three-mode cubic term appearing in
$\hat V_3$, consider the interaction $\hat x\hat y\hat z$. It can be
rewritten using the exact polarization identity
\begin{equation}
\begin{aligned}
24\hat x\hat y\hat z={}&
(\hat x+\hat y+\hat z)^3
-(\hat x+\hat y-\hat z)^3\\
&-(\hat x-\hat y+\hat z)^3
-(-\hat x+\hat y+\hat z)^3
\end{aligned}
\label{eq:xyzpolar}
\end{equation}
rewrites the three-mode cubic interaction as a sum of cubes of linear
combinations of quadratures. This identity follows directly from polynomial
expansion and is exact because the signal-position quadratures commute.

More generally, the vector $\bm v$ in Eq. \eqref{eq:collective-cubic} is determined by the
particular polarization identity. For example,
$(\hat x+\hat y+\hat z)^3$ corresponds to
$\bm v=(1,1,1)^T$ for the three participating modes. 
For a nonzero coefficient vector $\bm v$, let
$s_v=\|\bm v\|_2$. Choose a passive interferometer $\hat G$
such that
$\hat G^\dagger\hat X_1\hat G=\hat\ell/s_v$.
The collective cubic phase is then implemented as
\begin{equation}
e^{i\gamma\hat\ell^3}
=\hat G^\dagger\hat C_{3,1}(\gamma s_v^3)\hat G
\end{equation}
where $\hat C_{3,1}$ acts on mode 1. In execution order,
the circuit applies $\hat G$, the cubic gate, and
$\hat G^\dagger$. The interferometer is constructed from
beam splitters implementing a real orthogonal matrix
whose first row is $\bm v^T/s_v$, with phase shifts
where required.

When two indices of a cubic term in $\hat V_3$ coincide, a shorter
identity can be used. For example, the interaction $\hat x^2\hat z$
satisfies
\begin{equation}
\hat x^2\hat z=\frac{(\hat x+\hat z)^3
-(\hat x-\hat z)^3-2\hat z^3}{6}
\label{eq:x2z}
\end{equation}
Besides reducing the number of cubic terms, Eq. \eqref{eq:x2z} is
particularly useful for the ancilla-mediated quartic construction
introduced below. Replacing $\hat z$ by an ancillary quadrature yields
an exact decomposition of conditional interactions such as
$\hat x^2\hat X_a$ and $\hat x^2\hat P_a$.

The same target cubic phase can be realized using different scalings of
the collective quadrature. Let
\begin{equation}
\hat\ell' = r_c\hat\ell,
\qquad r_c>0 
\end{equation}
Then
\begin{equation}
e^{i\gamma\hat\ell^3}
=
e^{i(\gamma/r_c^3)(\hat\ell')^3}
\label{eq:cubic-rescaling}
\end{equation}
Thus, $r_c$ leaves the target unitary unchanged while allowing the physical
requirements to be redistributed between the Gaussian transformation and
the cubic-phase strength. A finite set of values of $r_c$ is considered
subject to the squeezing and nonlinear-strength limits of the photonic
backend. Different values are retained as distinct implementation
candidates only when they lead to different physical gate sequences;
rescalings that produce identical sequences are treated as duplicates.

\subsection{Ancilla-mediated synthesis of quartic interactions}
\label{subsec:quartic-rewrites}
Quartic interactions in the molecular vibrational Hamiltonian Eq. \eqref{eq:V4} require an additional
construction because the baseline non-Gaussian operation is cubic. The basic strategy is to express
a quartic interaction as a combination of squares of operators that are
at most quadratic in the signal quadratures, and then implement each
square through a closed conditional trajectory of a temporary ancillary
mode.

Let
\begin{equation}
\hat u=u(\hat{\mathbf X}),
\qquad
\hat v=v(\hat{\mathbf X})
\label{eq:uv-def}
\end{equation}
be Hermitian polynomials of the signal-position quadratures
$\hat{\bm X}=(\hat X_1,\ldots,\hat X_N)^T$ in Eq. \eqref{eq:compact} with
$\deg u,\deg v\leq2$. Since all signal-position quadratures commute,
$\hat u$ and $\hat v$ also commute
\begin{equation}
[\hat u,\hat v]=0
\end{equation}
Their product $\hat u\hat v$ can therefore contain terms up to fourth
order in the quadratures and can represent the quartic anharmonic
interactions appearing in $\hat V_4$. For example,
$\hat u=\hat x^2$ and $\hat v=\hat y^2$ give
$\hat u\hat v=\hat x^2\hat y^2$.

To rewrite such a quartic interaction in a form suitable for the
ancilla-mediated construction, we use the difference-of-squares identity.
For any real scaling parameter $r>0$ 
\begin{equation}
\hat u\hat v=\frac14\left[
\left(r\hat u+\frac{\hat v}{r}\right)^2
 -\left(r\hat u-\frac{\hat v}{r}
\right)^2\right]
\label{eq:signedsquare}
\end{equation}
This identity is exact because $\hat u$ and $\hat v$ commute. It expresses
the product $\hat u\hat v$ as the difference of two squares of operators
that remain at most quadratic in the signal quadratures. These square
terms can then be implemented using the closed-loop ancillary construction
described below.
Defining
\begin{equation}
\hat Q_{\pm}=\frac12\left(
r\hat u\pm\frac{\hat v}{r}
\right)
\label{eq:Qpm-general}
\end{equation}
The corresponding phase can be written exactly as
\begin{equation}
e^{-i\theta\hat u\hat v}=
e^{-i \theta\hat Q_+^2}
e^{i \theta \hat Q_-^2}
\label{eq:quartic-square-phase}
\end{equation}
because $\hat Q_+$ and $\hat Q_-$ are functions only of mutually
commuting position quadratures. Here $\theta\in\mathbb{R}$ denotes the
interaction strength associated with the molecular propagation step.
The scale $r$ does not change the molecular interaction in
Eq. \eqref{eq:signedsquare}, but it changes the magnitudes of
$\hat Q_\pm$. It can therefore modify the required ancillary
displacements, cubic-gate strengths, squeezing requirements, and
sensitivity to calibration errors. Thus, $r$ is an implementation
parameter rather than a molecular parameter. Any quartic monomial, including repeated indices, can
be written as $uv$ by grouping its four coordinate
factors into two quadratic monomials. Eq. \eqref{eq:quartic-square-phase}
then implements its phase using at most two square
loops; a perfect-square monomial requires only one.
Grouped quartic blocks are treated term by term,
which is exact because their position-polynomial
contributions commute. Thus, a block containing $L$
quartic monomials requires at most $2L$ square loops
before cancellations.

A useful example is the quartic interaction
\begin{equation}
\hat x^2\hat y^2=(\hat x\hat y)^2
=\left(\frac{\hat x^2+\hat y^2}{2}\right)^2
-\left(\frac{\hat x^2-\hat y^2}{2}\right)^2 
\label{eq:x2y2}
\end{equation}
The first representation uses the single quadratic operator
\begin{equation}
\hat Q_1=\hat x\hat y
\end{equation}
whereas the second representation uses the two quadratic operators
\begin{equation}
\hat Q_{\pm}=
\frac{\hat x^2\pm\hat y^2}{2}
\label{eq:Qpm-example}
\end{equation}
For the choice $\hat u=\hat x^2$, $\hat v=\hat y^2$, and $r=1$,
these are the specific forms of the general operators $\hat Q_{\pm}$
introduced in Eq. \eqref{eq:Qpm-general} and they satisfy
\begin{equation}
\hat x^2\hat y^2=\hat Q_+^2-\hat Q_-^2
\end{equation}
Thus, the one-square representation $\hat Q_1=\hat x\hat y$ and the
two-square representation $\hat Q_{\pm}$ generate exactly the same ideal
quartic interaction, but they couple the ancillary mode to different
functions of the signal coordinates. Consequently, the intermediate
ancilla trajectories, conditional displacements, and sensitivity to
ancilla loss can differ even though the final ideal molecular interaction
is identical. This distinction is examined explicitly below when
elementary-gate noise and information leakage are considered.
The construction is not restricted to interactions of the form
$\hat x^2\hat y^2$. For example, a quartic term
$\hat x^2\hat y\hat z$ can be represented by choosing
$\hat u=\hat x^2$ and $\hat v=\hat y\hat z$, so that the same
difference-of-squares construction applies directly.

To implement a general square phase, let
\begin{equation}
\hat Q=Q(\hat{\bm X})
\end{equation}
be a real Hermitian polynomial of degree at most two in the signal-position
quadratures, and introduce a temporary ancillary optical mode with
quadratures $\hat X_a$ and $\hat P_a$ satisfying
\begin{equation}
[\hat X_a,\hat P_a]=i
\end{equation}
The ancilla is coupled conditionally to the signal through the operators
\begin{equation}
\hat A=i\alpha\hat Q\hat X_a,
\qquad
\hat B=i\beta\hat Q\hat P_a
\label{eq:AB}
\end{equation}
where $\alpha,\beta\in\mathbb{R}$ set the strengths of the
conditional couplings between the signal operator $\hat Q$ and the
ancillary quadratures $\hat X_a$ and $\hat P_a$, respectively.
Because $\hat Q$ acts only on the signal modes and therefore commutes with
the ancillary quadratures
\begin{equation}
[\hat A,\hat B]=-i\alpha\beta\hat Q^2
\end{equation}
Moreover, this commutator commutes with both $\hat A$ and $\hat B$.
The corresponding group commutator therefore closes exactly
\begin{equation}
e^{\hat A}e^{\hat B}e^{-\hat A}e^{-\hat B}
=e^{-i\alpha\beta\hat Q^2}
\otimes \hat I_a 
\label{eq:groupcomm}
\end{equation}
where $\hat I_a$ is the identity operator on the ancillary mode.
Eq. \eqref{eq:groupcomm} is exact and does not introduce a
product-formula approximation. Geometrically, the sequence of conditional
interactions drives the ancilla around a closed trajectory in phase space,
so that the ancilla ideally returns to its initial state while the signal
acquires the nonlinear phase $e^{-i\alpha\beta\hat Q^2}$
\cite{Muller2020}. Choosing
\begin{equation}
\alpha\beta=\chi
\label{eq:desired_ancilla}
\end{equation}
therefore implements the desired square phase
$e^{-i\chi\hat Q^2}$.
For $\chi\ne0$, we select a nonzero
$\alpha$ from a finite backend grid and set
$\beta=\chi/\alpha$; for $\chi=0$, the loop is omitted.
Each allocation has an explicit elementary-gate schedule,
including durations, since equal products $\alpha\beta$
need not yield equal noise exposure or resource costs.

Eq. \eqref{eq:groupcomm} is exact in the full bosonic Hilbert space.
Finite Fock-space truncation can introduce numerical
loop-closure errors even without physical noise.
Zero-noise validation and independent convergence checks
for the optical-mode and ancilla cutoffs are therefore
required, as discussed in Section \ref{sec:assessment}

Taken together, the construction above reduces quartic molecular
interactions to square phases $e^{-i\chi\hat Q^2}$, with
$\deg Q\leq2$, which are implemented through ancilla-mediated conditional
couplings and ultimately decomposed into Gaussian and cubic-phase
operations. This construction builds on established CV
gate-synthesis techniques
\cite{SefiVanLoock2011,SefiVaibhavVanLoock2013,
Kalajdzievski2018,Kalajdzievski2019,Budinger2024}
and geometric phase-gate constructions \cite{Muller2020}.
Importantly, mathematically equivalent decompositions of the same molecular
interaction can lead to physically different photonic implementations,
with different gate sequences, ancillary couplings, interaction strengths,
and execution times. The compiler therefore retains the explicit
elementary-operation sequence for each implementation candidate so that
these differences remain visible at the hardware level. Their sensitivity
to photon loss, nonlinear-gate imperfections, and calibration errors is
examined in the following section.

\section{Hardware noise in photonic implementations} 
\label{sec:noise}
Distinct photonic circuits can realize the same ideal molecular
interaction, yet hardware noise during their elementary operations
can lead to different errors in the simulated vibrational populations
and coherences. The target molecular dynamics remains unitary throughout;
any loss of excitation or coherence due to the optical hardware is a
simulation error. A systematic characterization of noise-induced
decoherence is therefore important for assessing
deviations from ideal quantum dynamics \cite{Naeij2025,Carlesso2021}. In this section, we construct the noise channels for
the elementary operations and compose them in execution order to
evaluate each photonic candidate circuit.

\subsection{General noise framework}
\label{noise:framework}
Hardware noise acts during the physical execution of each
photonic operation. We describe this evolution using optical
time $s$, distinct from the simulated molecular time $t$.
For a coherent elementary operation $g$ in Eq. \eqref{eq:elementary}, $\hat\varrho(s)$
denotes the joint density operator of the signal modes and
all auxiliary modes explicitly included in the model. For independent vacuum loss ports and rapid phase fluctuations,
weak coupling and environmental correlation times short compared with
the relevant optical evolution times motivate the time-local Lindblad
master equation \cite{Lindblad1976,Gorini1976,Naeij2025}
\begin{align}
\frac{d\hat\varrho}{ds}
&=-i[\hat H_g(s)+\delta\hat H_g(s),\hat\varrho]
 +\sum_\mu\kappa_\mu(s)\mathcal D[\hat c_\mu]\hat\varrho
 \nonumber\\
&\quad+\sum_\mu\gamma_{\phi,\mu}(s)
\mathcal D[\hat n_\mu]\hat\varrho
\label{noise:master}\\
\mathcal D[\hat L]\hat\varrho
&=\hat L\hat\varrho\hat L^\dagger
 -\tfrac12\{\hat L^\dagger\hat L,\hat\varrho\},
\qquad \hat n_\mu=\hat c_\mu^\dagger\hat c_\mu
\label{noise:dissipator}
\end{align}
Here $\hat H_g$ generates the intended optical operation, while the
Hermitian perturbation $\delta\hat H_g$ describes control errors
conditional on the calibration parameters $\boldsymbol\delta$.
The index $\mu$ labels the explicitly modeled optical modes. For a signal mode
$j$, which encodes a molecular vibrational coordinate,
$\hat c_\mu=\hat a_j$. For the interaction ancilla,
$\hat c_\mu=\hat b$. Additional optical modes used to
supply nonlinear-gate resources are included in the same
way when their dynamics are modeled explicitly.
The dissipator $\mathcal D$ describes the
irreversible process associated with its argument; $\hat L$ is the operator associated with a dissipative
process and $\{A,B\}=AB+BA$.
The nonnegative loss and phase-diffusion rates $\kappa_\mu$ and
$\gamma_{\phi,\mu}$ have units of inverse optical time, as do the
Hamiltonians with $\hbar=1$.

The master equation in Eq. \eqref{noise:master} describes
evolution during Gaussian operations, nonlinear
operations, and waiting periods between operations (storage intervals).
Measurement and conditional feedforward require the additional
measurement maps introduced below. Slowly varying calibration
errors are held fixed within each circuit realization, and
the resulting outputs are averaged over their distribution;
this averaged evolution need not be Markovian. The assumed
vacuum environment produces photon loss without thermal
excitation. If calibration reveals a non-vacuum background
or environmental couplings shared by several modes,
appropriate excitation or collective dissipation terms
must be added. These assumptions and parameters are
specified by the backend noise model $\mathcal N$.

\subsection{Physical noise models}
\label{noise:physical}
We consider three sources of hardware noise: photon loss, imperfections in measurement-induced cubic
gates, and phase fluctuations and nonlinear-strength errors. We model
photon loss as coupling to independent vacuum modes. Loss from a signal
mode attenuates the field encoding a vibration. During an ancilla-mediated
gate, the light escaping from the ancilla also depends on the molecular
coordinates that control its displacement. The more distinguishable the
emitted fields are for two coordinate configurations, the more coherence
is lost between them. For a measurement-induced cubic gate, the finite
width of the resource state produces a random momentum displacement
after ideal feedforward and averaging over all homodyne outcomes.
Detector inefficiency introduces a separate error because the recorded
outcome determines the correction applied to the signal. Finally, optical
phase fluctuations rotate the quadrature axes used to encode molecular
coordinates and momenta, while errors in the cubic strength change the
nonlinear phase accumulated by each coordinate component. We model the
rotation angle and the strength error as Gaussian variables whose means
describe systematic offsets and whose variances quantify fluctuations,
retaining correlations between gates when specified. The independent
vacuum loss model excludes thermal excitation and collective dissipation.
We also omit finite detector bandwidth and electronic noise, which
require a device-specific response model.

We focus on these mechanisms because photon loss and optical control errors are common in continuous-variable photonic circuits, finite-resource noise arises naturally in measurement-induced cubic gates, and different realizations of the same molecular interaction can differ in their sensitivity to each mechanism.

\subsubsection{Photon loss and information leakage}
\label{noise:loss}
For an undriven signal mode, vacuum attenuation over an optical interval
$\tau$ has transmissivity
$\eta=\exp[-\int_0^\tau\kappa(s) ds]$ \cite{Walls2008}. Its action on the first
moments and the symmetrized quadrature covariance matrix $V$ is
\cite{Weedbrook2012,Ivan2011}
\begin{equation}
\begin{aligned}
\langle\hat X\rangle_{\rm out}
 &=\sqrt\eta\,\langle\hat X\rangle_{\rm in},\qquad
\langle\hat P\rangle_{\rm out}
 =\sqrt\eta\,\langle\hat P\rangle_{\rm in}\\
V_{\rm out}&=\eta V_{\rm in}+\frac{1-\eta}{2}I_2,
\qquad
\langle\hat n\rangle_{\rm out}=\eta\langle\hat n\rangle_{\rm in}
\end{aligned}
\label{noise:attenuation}
\end{equation}
Here $I_2$ is the two-dimensional identity matrix, and
$I_2/2$ is the vacuum covariance matrix. The subscripts
$\textit{in}$ and $\textit{out}$ denote quantities immediately
before and after the photon-loss interval, respectively.
These relations also hold for non-Gaussian inputs with
finite second moments. Under the molecular encoding,
loss biases vibrational populations and coordinate and
momentum moments. During driven operations, attenuation
must be propagated together with the coherent evolution.
This applies to the Gaussian kinetic and quadratic-potential
layers, the basis transformations surrounding cubic gates,
and the intermediate operations used to synthesize quartic
interactions.

Ancilla loss can reveal information about the molecular
coordinates controlling its displacement. To isolate this
mechanism, we use a conditional driven-oscillator model,
motivated by the treatment of dissipative geometric phase
gates \cite{Muller2020}. Here $\hat Q=Q(\hat{\boldsymbol X})$
is the real polynomial of degree at most two introduced
in the quartic synthesis: the ancilla couples to $\hat Q$
to generate a phase proportional to $\hat Q^2$.
We assume an initially vacuum ancilla, a vacuum loss
environment, and no signal noise or additional signal
evolution during the loop. Under these assumptions,
$\hat Q$ is conserved, and the ancilla evolution is generated by the conditional-drive
Hamiltonian
\begin{equation}
\hat H_a(s)=\hat Q[f(s)\hat b^\dagger+f(s)^*\hat b]
\label{noise:loop-drive}
\end{equation}
This Hamiltonian describes a driven ancilla whose displacement
is controlled by the molecular-coordinate operator $\hat Q$ and can be combined
as $\hat Q[h_X(s)\hat X_a+h_P(s)\hat P_a]$, where
$h_X$ and $h_P$ are real control amplitudes. Expressing
the ancillary quadratures in terms of $\hat b$ and
$\hat b^\dagger$ and defining
$f(s)=[h_X(s)+ih_P(s)]/\sqrt2$ gives Eq. \eqref{noise:loop-drive}.
The complex drive $f$ has units of inverse optical time. 

Let $\boldsymbol x$ denote a set of simultaneous eigenvalues
of the commuting signal-position operators
$\hat{\boldsymbol X}$. For this fixed coordinate configuration,
$\hat Q$ acts as the number $Q(\boldsymbol x)$, so the ancilla
experiences a linear drive proportional to that value.
Its coherent-state amplitude can therefore be written as
$Q(\boldsymbol x)\xi(s)$, where
\begin{equation}
\frac{d\xi(s)}{ds}
=-\frac{\kappa_a(s)}{2}\xi(s)-if(s),
\qquad \xi(0)=0
\label{noise:ancilla-drive}
\end{equation}
The dimensionless complex function $\xi(s)$ describes the
ancilla response to the drive $f(s)$ for unit coupling
$Q(\boldsymbol x)=1$. The first term accounts for amplitude
damping due to photon loss, while the second generates the
displacement. The initial condition corresponds to the
ancilla starting in vacuum.

For each fixed signal-coordinate configuration, the linear
drive displaces the initial ancilla vacuum into a coherent
state, whose form is preserved under vacuum loss. This
conditional description does not imply that the joint
signal-ancilla state remains unentangled.
An emitted temporal mode of duration $ds$ has amplitude
$\sqrt{\kappa_a(s)ds}\,Q(\boldsymbol x)\xi(s)$.
Following the coherent-state treatment of dissipative
ancilla-mediated phase gates \cite{Muller2020}, we combine
the conditional phases with the overlaps of the emitted
field states and the final ancilla states. Tracing out
these modes gives the reduced signal evolution below,
with signal loss and other noise mechanisms omitted:
\begin{align}
\rho(\boldsymbol x,\boldsymbol x')&\longmapsto
 e^{i\Phi_Q[Q(\boldsymbol x)^2-Q(\boldsymbol x')^2]}
 \nonumber\\[-2pt]
&\quad\times
 e^{-\Lambda_Q[Q(\boldsymbol x)-Q(\boldsymbol x')]^2/2}
 \rho(\boldsymbol x,\boldsymbol x')
\label{noise:loop-kernel}
\end{align}
where
\begin{align}
\Lambda_Q&=|\xi(\tau)|^2+\int_0^\tau\kappa_a(s)|\xi(s)|^2 ds
\nonumber\\
\Phi_Q&=-\int_0^\tau{Re}[f(s)\xi(s)^*] ds
\label{noise:loop-coefficients}
\end{align}
Here $\rho(\boldsymbol x,\boldsymbol x')$ denotes the
signal density matrix in the joint position basis, after
tracing out the ancilla and the emitted optical field,
and $\tau$ is the physical duration of the conditional-drive
sequence. The real coefficient $\Phi_Q$ determines the
accumulated square phase; the target operation
$e^{-i\chi\hat Q^2}$ requires $\Phi_Q=-\chi$.
The nonnegative coefficient $\Lambda_Q$ quantifies the
suppression of coherence between coordinate configurations
with different values of $Q(\boldsymbol x)$.
The two contributions to $\Lambda_Q$ have distinct
physical origins. The term $|\xi(\tau)|^2$ accounts for
information remaining in the final ancilla, whereas
the integral accounts for information carried away by
photons emitted during the sequence. The factor $1/2$
in Eq. \eqref{noise:loop-kernel} follows from the coherent-state overlap
$|\langle\alpha'|\alpha\rangle|
=\exp[-|\alpha-\alpha'|^2/2]$.
Closing the damped trajectory, $\xi(\tau)=0$, removes
the residual ancilla contribution but does not recover
information already emitted to the environment
\cite{Muller2020}.

For a fixed coordinate configuration $\bm{x}$, the
conditional ancilla amplitude is $Q(\bm{x})\xi(s)$.
The coherent-drive phase obeys
$\dot{\phi}_{\bm{x}}
=-Q(\bm{x})^2 {Re}[f(s)\xi(s)^*]$,
giving the phase factor in Eq. \eqref{noise:loop-kernel}.
Writing $\Delta Q=Q(\bm{x})-Q(\bm{x}')$, the final
ancilla overlap contributes
$\exp[-(\Delta Q)^2|\xi(\tau)|^2/2]$, while the emitted
vacuum-field overlaps contribute
$\exp[-(\Delta Q)^2\int_0^\tau
\kappa_a(s)|\xi(s)|^2\,ds/2]$.
Their product gives $\Lambda_Q$ in Eq. \eqref{noise:loop-coefficients}.

During an ancilla-mediated loop, escaping photons can
carry information about the signal coordinates and thereby
reduce molecular coherence. For independent loops with
freshly prepared ancillas, the coherence-reduction factors
multiply, so their exponents add
\begin{equation}
D_c(\boldsymbol x,\boldsymbol x')
=\frac12\sum_\ell\Lambda_\ell
 [Q_\ell(\boldsymbol x)-Q_\ell(\boldsymbol x')]^2
\label{noise:exposure}
\end{equation}
Here $\ell$ labels the ancilla-mediated loops in the chosen
photonic implementation. The nonnegative coefficient
$\Lambda_\ell$, defined by Eq. \eqref{noise:loop-coefficients} for the pulse sequence,
loss rate, and duration of loop $\ell$, quantifies coherence
suppression due to information carried by the emitted field
and any residual information retained in the final ancilla.
For a closed ancillary trajectory, only the emitted-field
contribution remains. Negative coefficients in a signed-square
construction reverse the corresponding ideal phase, but do
not reverse this information leakage.

For the $Q_1$ and $Q_\pm$ constructions introduced in
Section \ref{subsec:quartic-rewrites}, the coherence between
$(x,y)$ and $(-x,y)$ is suppressed with exponent
$D_1=2\Lambda_1x^2y^2$ for $Q_1$, whereas the $Q_\pm$
loops produce no dephasing for this pair because both
polynomials are even in $x$. This distinction applies
only to the specified ancilla-loss model and does not
imply protection against signal loss or errors during
the elementary operations implementing the couplings.
The scale parameter $r$ also changes the conditional
ancilla trajectories and their noise exposure; its
admissible values are therefore compared using the
complete noisy implementation of each candidate.

The conditional-loop result is not a substitute for elementary-gate
propagation. For ideal coherent evolution $\hat U_c(s)$, the loss
operator in its interaction picture is
\begin{equation}
\tilde c_{\mu,c}(s)=\hat U^\dagger_c(s)\hat c_\mu\hat U_c(s)
\end{equation}
For a position phase $\hat U_F=e^{iF(\hat{\boldsymbol X})}$, the
canonical commutator yields
\begin{equation}
\hat U_F^\dagger\hat a_j\hat U_F
=\hat a_j+\frac{i}{\sqrt2}\partial_jF(\hat{\boldsymbol X})
\label{noise:dressed-loss}
\end{equation}
For example, Eq. \eqref{eq:x2z}, with
$\hat z=\hat X_a$, gives an exact cubic decomposition
of the conditional coupling
$e^{i\alpha\hat x^2\hat X_a}$.
The first cubic factor has
$F_1=\alpha(\hat{x}+\hat{X}_{a})^{3}/6$,
whose ancilla derivative is
\begin{equation}
\partial_{X_a}F_1
=
\frac{\alpha}{2}
\left(
\hat{x}^{2}+2\hat{x}\hat{X}_{a}
+\hat{X}_{a}^{2}
\right)
\end{equation}
The cross term $\alpha\hat{x}\hat{X}_{a}$ is odd
in $\hat{x}$, although the derivative of the
completed phase is $\alpha\hat{x}^{2}$.
This illustrates how intermediate operations can
expose coordinate-dependent loss sensitivity that
is absent from the completed ideal phase.
However, the physical implementation of each
collective cubic phase also requires Gaussian basis
transformations and their inverses. Therefore,
the intermediate derivative provides only a
diagnostic; quantitative loss evaluation propagates
the complete elementary-gate sequence, including
these Gaussian operations, with noise applied at
its actual physical locations.

Photon loss during intermediate operations can distinguish
molecular-coordinate configurations that the completed
ideal interaction treats identically. Although unwanted phase terms cancel in the complete
ideal gate sequence, information carried away by photons
lost during intermediate operations cannot be recovered
by the subsequent gates. Any protection
suggested by the symmetry of a completed interaction must
therefore be verified throughout its elementary optical
sequence. The same operation-level assessment is required
for finite-resource and control errors, considered next.

\subsubsection{Finite-resource cubic gates and measurement noise}
\label{noise:resource}
Measurement-induced cubic gates implement a nonlinear
operation on the signal by coupling it to an auxiliary
mode prepared in a non-Gaussian resource state. A quadrature
measurement of the auxiliary mode is followed by Gaussian
corrections conditioned on the measurement outcome
\cite{Gottesman2001,Miyata2016}. The resource supplies the
cubic phase, while the corrections remove the
outcome-dependent displacement and quadratic-phase terms.
Finite resource quality and imperfect measurement, such as finite detector efficiency, can
therefore modify the implemented operation even when the
coupling and corrections are otherwise ideal.

To make these effects explicit, we consider a
measurement-induced cubic gate with ideal coupling,
homodyne detection, and feedforward corrections.
The resource is an auxiliary optical mode prepared
in a non-Gaussian state that supplies the required
cubic phase. We choose a state with a finite-width
Gaussian amplitude envelope and a cubic phase.
Writing $z$ for the eigenvalue of the resource
position quadrature, its normalized wavefunction is \cite{Miyata2016}
\begin{equation}
\psi_{\gamma,V_{\rm res}}(z)
=(2\pi V_{\rm res})^{-1/4}
 \exp \left[-\frac{z^2}{4V_{\rm res}}+i\gamma z^3\right]
\label{noise:resource-state}
\end{equation}
Here $V_{\rm res}>0$ is the variance of the resource
position quadrature, and $\gamma$ sets its cubic-phase
strength. The signal and resource interact through
$e^{i\hat X\hat P_{\rm res}}$, where $\hat X$ is the signal
position quadrature and $\hat P_{\rm res}$ is the resource
momentum quadrature. Measuring the resource position
with outcome $m$ then applies the unnormalized conditional
operator $\psi_{\gamma,V_{\rm res}}(m+\hat X)$ to the signal.
Its phase contains the desired cubic term
$\gamma\hat X^3$ together with measurement-dependent
terms, since
$\gamma(m+\hat X)^3
=\gamma\hat X^3+3\gamma m\hat X^2
+3\gamma m^2\hat X+\gamma m^3$.
Using the recorded outcome $m$, a Gaussian correction
removes the quadratic and linear terms; the constant
term is an irrelevant global phase.
The finite Gaussian envelope remains, however, and
modifies the signal state. Up to this global phase,
the corrected conditional operator is
\begin{equation}
\hat M_m=(2\pi V_{\rm res})^{-1/4}
e^{-(\hat X+m)^2/(4V_{\rm res})}\hat C_3(\gamma)
\label{noise:resource-kraus}
\end{equation}
with $\int dm\,\hat M_m^\dagger\hat M_m=I$ and $\hat C_3(\gamma)=e^{i \gamma \hat{X}^3}$.
The Gaussian envelope overlap multiplies position coherences by
$\exp[-(x-x')^2/(8V_{\rm res})]$.
Equivalently, averaging over all measurement outcomes yields the ideal cubic channel followed by a Gaussian random momentum displacement
\begin{align}
\widetilde{\mathcal C}_{3,\gamma,V_{\rm res}}
 &=\mathcal Z_{\sigma_{\rm add}^2}\circ\mathcal C_{3,\gamma},
\qquad \sigma_{\rm add}^2=\frac{1}{4V_{\rm res}}
\nonumber\\
\mathcal Z_{\sigma_{\rm add}^2}(\rho)
 &=\int\frac{d\Omega}{\sqrt{2\pi\sigma_{\rm add}^2}}
 e^{-\Omega^2/(2\sigma_{\rm add}^2)}
 e^{i\Omega\hat X}\rho e^{-i\Omega\hat X}
\label{noise:resource-channel}
\end{align}
Here $\widetilde{\mathcal C}_{3,\gamma,V_{\rm res}}$ is
the noisy cubic-gate channel, whereas
$\mathcal C_{3,\gamma}(\rho)
=\hat C_3(\gamma)\rho\hat C_3^\dagger(\gamma)$
is its ideal counterpart. The finite-resource noise
channel $\mathcal Z_{\sigma_{\rm add}^2}$ applies a
Gaussian random momentum displacement $\Omega$ with
zero mean and variance $\sigma_{\rm add}^2$.
Relative to the ideal output, it preserves mean
momentum but increases the momentum variance by
$\sigma_{\rm add}^2$ and the mean photon number by
$\sigma_{\rm add}^2/2$, introducing spurious kinetic
excitation in the encoded molecular mode.
These results assume the specified resource, ideal
coupling and detection, and noiseless feedforward;
other injection schemes require their own noise models.

The homodyne outcome $m$ has unbounded support and is
not generally Gaussian for arbitrary signal states.
The outcome-dependent corrections in
Eq. \eqref{noise:resource-kraus} require quadratic-phase
and displacement strengths proportional to $m$ and
$m^2$, respectively.
To respect finite backend control ranges, we restrict
successful gate injection to the acceptance window
$|m|\leq m_{\max}$, where $m_{\max}$ is chosen such
that both corrections remain within their calibrated
operating limits. The corresponding accepted map is
\begin{equation}
\mathcal{E}_{\mathrm{acc}}(\rho)
=
\int_{-m_{\max}}^{m_{\max}}
dm\,\hat M_m\rho\hat M_m^\dagger,
\qquad
p_{\mathrm{acc}}(\rho)
=
\Tr[
\mathcal{E}_{\mathrm{acc}}(\rho)]
\end{equation}
Outcomes outside this interval are flagged as failed
gate injections and represented by a complementary
trace-nonincreasing failure map. No successful cubic
gate is assigned to these outcomes. Consequently,
the unrestricted channel in Eq. \eqref{noise:resource-channel} is recovered
only when all outcomes are accepted with ideal
feedforward. For a finite acceptance window, the
accepted channel is generally state dependent after
normalization.

For the resource state in Eq.~\eqref{noise:resource-state} and ideal homodyne detection, the uncorrected measurement outcome satisfies
$\langle m^2\rangle=V_{\mathrm{res}}+\langle\hat X^2\rangle$.
Let $E_X$ be a prescribed upper bound on the position-quadrature second moment of the states entering the cubic-gate injection, so that
$\langle\hat X^2\rangle\leq E_X$.
Applying Markov's inequality to $m^2$ and using the fact that a probability cannot exceed unity gives
\begin{equation}
p_{\mathrm{fail}}
=\Pr(|m|>m_{\max})
\leq
\min\left\{
1,\frac{V_{\mathrm{res}}+E_X}{m_{\max}^2}
\right\}
\end{equation}
This provides a conservative bound on the rejection probability without assuming a Gaussian distribution of homodyne outcomes.

The resulting acceptance probability is evaluated
for the specified input-state family and included
in the compiler resource budget through
$-\log p_{\mathrm{acc}}$. Resource consumption and
measurement/feedforward latency are evaluated under
the same acceptance policy. Rejected injections are
not treated as cost-free retries; any repeat-until-success
protocol requires an explicit recovery and reset schedule.

The Gaussian basis transformations determine how finite-resource noise acts on the encoded molecular modes.
For $\hat G_{r_c}$ satisfying
$\hat G_{r_c}^\dagger\hat X_1\hat G_{r_c}={r_c}\hat\ell$,
undoing the transformation maps the random displacement
$e^{i\Omega\hat X_1}$ to $e^{i\Omega r_c\hat\ell}$.
Writing $\hat\ell=\boldsymbol v^T\hat{\boldsymbol X}$,
with $\boldsymbol v$ defined in
Eq. \eqref{eq:collective-cubic}, this produces the momentum
shift $\Delta\boldsymbol P=r_c\Omega\boldsymbol v$.
Since the same random variable $\Omega$ acts on all
participating modes, the shifts are correlated, with
added noise covariance
\begin{equation}
\cov (\Delta\boldsymbol P)
=r_c^2\sigma_{\rm add}^2\boldsymbol v\boldsymbol v^T
\label{noise:collective-displacement}
\end{equation}
Thus the algebraic rescaling can alter physical noise even when the
ideal phase is unchanged. Polarization decompositions introduce one
such contribution per resource injection. Cubic gates used inside
quartic ancilla couplings also inject noise into their participating
signal and auxiliary quadratures; later couplings can convert an
ancilla displacement into a signal-phase error. These errors must be
propagated in their actual order, rather than assigned only to the
completed cubic or quartic interaction. Native nonlinear gates use
their calibrated noise maps instead of automatically inheriting
Eq. \eqref{noise:resource-channel}.

The comparison of alternative cubic-gate
realizations must also account for their
non-Gaussian resource requirements. In the
baseline comparison, $V_{\mathrm{res}}$ is fixed
by the backend, while the required single-mode
cubic strength depends on the collective
normalization and algebraic rescaling.
For example, Eq. \eqref{eq:cubic-rescaling} requires a cubic
coefficient proportional to $r_c^{-3}$.
Although the added momentum-noise variance
in Eq. \eqref{noise:resource-channel} remains fixed under this assumption,
the corresponding resource-state energy generally
changes with the cubic strength. Therefore,
candidate implementations are compared using
the same backend resource specification,
including admissible cubic strengths and
resource-energy limits. Candidates exceeding
these limits are rejected before noise-based
ranking.

To include finite homodyne efficiency, we model detection loss
on the measured resource mode by a beam splitter of transmissivity
$0<\eta_d\leq1$ with a vacuum input, followed by ideal homodyne
detection~\cite{Weedbrook2012}. Rescaling the detector output by
$1/\sqrt{\eta_d}$ compensates for attenuation but retains added
noise. The recorded outcome $y$ then has the conditional response
\begin{equation}
p_{\eta_d}(y|m)
=\frac{\exp[-(y-m)^2/(2\nu_d)]}{\sqrt{2\pi\nu_d}},
\qquad
\nu_d=\frac{1-\eta_d}{2\eta_d}
\end{equation}
where $m$ is the ideal outcome; for $\eta_d=1$, the response
reduces to $\delta(y-m)$. The corresponding  positive operator-valued measure (POVM) density and
corrected signal map are
\begin{align}
\hat\Pi_y^{(\eta_d)}
&=\int dm\,p_{\eta_d}(y|m)|m\rangle\langle m|\\
\mathcal I_y(\rho)
&=\int dm\,p_{\eta_d}(y|m)
\hat C(y)\hat K_m\rho\hat K_m^\dagger\hat C^\dagger(y)
\end{align}
where $\hat K_m=\psi_{\gamma,V_{\mathrm{res}}}(m+\hat X)$
is the uncorrected conditional operator and
$\hat C(y)=\exp[-i3\gamma y\hat X^2-i3\gamma y^2\hat X]$
is the Gaussian correction based on the recorded outcome.
For ideal detection, $y=m$ and
$\hat C(m)\hat K_m=e^{i\gamma m^3}\hat M_m$,
recovering Eq.~\eqref{noise:resource-kraus} up to a global phase.
Detector uncertainty therefore produces correlated quadratic-phase
and displacement errors that are not generally captured by the
added variance in Eq.~\eqref{noise:resource-channel}.
The accepted map integrates $\mathcal I_y$ over
$|y|\leq m_{\max}$.
Detector offsets are calibrated to zero; finite bandwidth and
electronic noise require a backend-specific response model.
Additional resource loss or phase noise modifies the injection
map, and any loss already represented by $\eta_d$ is not counted again.

\subsubsection{Phase fluctuations and nonlinear-strength errors}
\label{noise:control}
Optical phase errors rotate the quadrature axes used
to encode molecular coordinates and momenta.
We model an isolated phase error by
$\hat R(\phi)=e^{-i\phi\hat n}$, where
$\hat n$ is the photon-number operator and $\phi$
is a Gaussian random angle with mean $\bar\phi$
and variance $\sigma_\phi^2$.
Averaging $\hat R(\phi)\rho\hat R^\dagger(\phi)$
over this distribution gives the following channel
in the photon-number (Fock) basis \cite{Breuer2007}
\begin{equation}
\rho_{kl}\longmapsto
e^{-i\bar\phi(k-l)}e^{-\sigma_\phi^2(k-l)^2/2}\rho_{kl}
\label{noise:phase-channel}
\end{equation}
The mean angle produces a coherent offset; fluctuations suppress
number coherences without changing populations in this isolated
interval. For white frequency noise,
$\sigma_\phi^2=\int\gamma_\phi(s)\,ds$ reproduces
Eq. \eqref{noise:master}, since
$\langle k|\mathcal D[\hat n]\rho|l\rangle
=-(k-l)^2\rho_{kl}/2$.
During a driven gate, the phase term must be propagated with the
Hamiltonian rather than placed afterward without justification.

Phase errors affect both the Gaussian molecular layers and the
transformations defining collective nonlinear coordinates.
The relation
$\hat R^\dagger(\phi)\hat X\hat R(\phi)
=\hat X\cos\phi+\hat P\sin\phi$
shows that a misaligned cubic gate contains momentum-dependent terms.
Gate-dependent axis errors can therefore spoil the commuting
potential-layer structure. Ancilla phase fluctuations also rotate the
conditional-displacement directions, changing the loop area and
closure. The loss-only expression
\eqref{noise:loop-kernel} is then insufficient; the joint noisy
evolution must be used.

For an isolated cubic gate, we model the implemented
strength as $\gamma+\delta\gamma$, where
$\delta\gamma$ is a Gaussian random variable with mean
$\mu_\gamma$ and variance $\sigma_\gamma^2$.
Averaging the gate action over this distribution gives
the following channel in the position basis:
\begin{equation}
\begin{aligned}
\rho(x,x')\longmapsto{}&
e^{i(\gamma+\mu_\gamma)(x^3-x'^3)}\\[-2pt]
&\times e^{-\sigma_\gamma^2(x^3-x'^3)^2/2}\rho(x,x')
\end{aligned}
\label{noise:strength-channel}
\end{equation}
The mean error $\mu_\gamma$ shifts the implemented cubic
strength, while fluctuations with variance $\sigma_\gamma^2$
suppress coherences between position components accumulating
different cubic phases. This produces dephasing in the
position basis without changing position populations during
the isolated gate.

The effect of strength errors depends on both the chosen
implementation and the error model. For ideal basis transformations,
an additive cubic-strength error $\delta\gamma$ produces the
molecular-frame phase error $r_c^3\delta\gamma\hat\ell^3$,
with coefficient variance $r_c^6\sigma_\gamma^2$.
A fixed fractional gain error instead gives a phase error
independent of $r_c$, since the intended single-mode strength
scales as $r_c^{-3}$.

For a sequence of gates, correlations between these errors
also matter. Independent strength errors can spoil the
cancellations used in exact decompositions, whereas a common
fractional gain error preserves them for commuting phase gates
while rescaling the intended phase. In ancilla-mediated
constructions, control errors can additionally alter the
accumulated phase and prevent ancilla-loop closure.
The backend must therefore specify both the form of the
strength errors and their correlations, which are retained
when propagating the complete optical sequence.

\subsection{Integration of hardware noise into \\candidate evaluation}
\label{noise:integration}
For a candidate optical implementation $c$, let
$\mathcal G_{g,\boldsymbol\delta}$ denote the noisy map
for its $g$th scheduled operation, conditional on a
realization $\boldsymbol\delta$ of the calibrated
control errors. Each map includes the operation duration
and the relevant noise, including any resource-state
injection, measurement, and feedforward. Evolution between measurements is described by
Eq.~\eqref{noise:master}, while measurement-induced operations
use the corresponding measurement and feedforward maps
or a calibrated channel. Noise on stored modes during
operations and delays is also included.

Let $N_g(c)$ be the number of scheduled operations,
$\rho$ the initial signal state, and $\hat\sigma_A$
the initial state of the explicitly retained auxiliary
modes, assumed uncorrelated with the signal.
Composing the operation maps in execution order and
tracing out the auxiliary modes gives
\begin{equation}
\mathcal E_{c,\boldsymbol\delta}(\rho)
={\Tr}_A\left[
\mathcal G_{N_g(c),\boldsymbol\delta}\circ\cdots\circ
\mathcal G_{1,\boldsymbol\delta}
(\rho\otimes\hat\sigma_A)\right]
\label{noise:candidate-channel}
\end{equation}
Resource preparation or reset during the sequence is
included in the corresponding operation map. An interaction
ancilla is discarded only after its last use; ideal closure
alone does not justify resetting it during the noisy
construction. Equation \eqref{noise:candidate-channel}
is conditional on the control-error realization
$\boldsymbol\delta$ but includes all measurement outcomes.
Ensemble predictions are obtained by averaging the output
states over the calibrated joint error distribution,
preserving correlations across the full propagation circuit.
For heralded execution, accepted outcomes instead define
a trace-nonincreasing map. These unnormalized accepted
outputs are averaged before normalization, with success
and failure probabilities retained for subsequent assessment.

The construction of Eq.~\eqref{noise:candidate-channel}
must preserve the assumed noise correlations.
The classical variable $\boldsymbol{\delta}$ describes
calibrated control errors, including shared drift and
correlated strength or phase errors. Each realization is
retained over its specified correlation intervals, and
the conditional circuit outputs are averaged afterward.
Quantum environmental memory requires additional
environmental degrees of freedom or a joint process model.
For Gaussian-preserving dynamics, such memory effects can
be characterized through time-resolved homodyne tomography,
which reconstructs effective drift and diffusion matrices
and identifies violations of CP-divisibility
\cite{Naeij2026Tomography}.
Without such an extension, the composition assumes
memoryless environmental noise conditional on
$\boldsymbol{\delta}$.
Consistent composition also requires assigning each noise
contribution to its physical location and counting it only once.
Overlapping operations are treated through their joint
Hamiltonian and dissipative evolution, including storage
noise once per physical interval. Resource imperfections
already modeled explicitly are not added again through
calibrated gate channels, and the same phase fluctuations
are not represented simultaneously by Lindblad diffusion
and random rotations.

Noise and resource costs are evaluated for the same physical
implementation. For the cubic resource state in
Eq.~\eqref{noise:resource-state}, using
$\langle\hat X^2\rangle=V_{\mathrm{res}}$ and
$\langle\hat P^2\rangle=1/(4V_{\mathrm{res}})
+27\gamma_g^2V_{\mathrm{res}}^2$, the mean photon number is
\begin{equation}
\label{eq:mean_number}
\bar n_{\mathrm{res}}(\gamma_g,V_{\mathrm{res}})
=
\frac{1}{2}
\left[
V_{\mathrm{res}}
+\frac{1}{4V_{\mathrm{res}}}
+27\gamma_g^2V_{\mathrm{res}}^2-1
\right]
\end{equation}
where $\gamma_g$ is the required single-mode cubic strength.
We fix $V_{\mathrm{res}}$ across candidates and impose
backend-dependent limits
$\bar n_{\mathrm{res},g}\leq E_{\mathrm{res}}^{\max}$
and $\sum_g\bar n_{\mathrm{res},g}\leq E_{\mathrm{tot}}^{\max}$.
Here, $E_{\mathrm{res}}^{\max}$ bounds the mean photon number
of each resource state, while $E_{\mathrm{tot}}^{\max}$
bounds the sum over all cubic resource states consumed
by the candidate implementation. These limits are expressed
in photon-number units and supplement the resource budget
in Eq. \eqref{eq:budgetvector}; both are enforced before
candidate ranking. Probabilistic resource preparation,
including its success probability and latency, is accounted
for separately. Native nonlinear gates retain their
calibrated noise and resource costs.

To restrict the comparison to physically admissible
states, the prescribed input family satisfies
\begin{equation}
\langle(\hat N_{\mathrm{sig}}+1)^k\rangle
\leq M_k,\qquad k=1,\ldots,k_{\max}
\end{equation}
where $\hat N_{\mathrm{sig}}=\sum_j\hat n_j$ is the total
photon-number operator of the signal modes encoding the
molecular vibrational coordinates, excluding ancillary
and resource modes, and $M_k$ are specified moment bounds.
Backend-dependent occupation limits are also enforced
on intermediate signal and ancilla states.
Numerical calculations employ finite signal and
ancilla Fock-space cutoffs, with refinement tests
monitoring boundary populations and relevant
observable moments. Finite-channel uncertainty
and Fock-space cutoff sensitivity are assessed
separately, as detailed in the Supplemental Material.

These physical and numerical conditions, together with the
resource budget $\mathcal B$, define the candidate implementations
eligible for comparison. Their performance is assessed using
the complete noisy channel in Eq.~\eqref{noise:candidate-channel},
which accounts for errors throughout the optical sequence.
The next section evaluates how these errors affect the encoded
molecular states and vibrational observables, providing the
criteria for candidate screening and final circuit selection.

\section{Evaluation of noisy photonic implementations}
\label{sec:noise-aware-evaluation}
The noisy channel $\mathcal E_{c,\boldsymbol\delta}$
describes each compiled photonic implementation.
We first evaluate these channels on representative
molecular probe states to screen individual implementations.
The surviving candidates are then assessed within complete
molecular propagation circuits, with final selection based
on chemically relevant observables under common
physical-resource constraints.

\subsection{Local assessment of interaction-block implementations}
\label{sec:assessment}
Consider a nonlinear interaction block $\hat W_m$ from Eq. \eqref{eq:interaction-blocks}, and let
$c$ denote one of its physically distinct photonic implementations. The
corresponding ideal block unitary and channel are
\begin{equation}
\hat U_m = e^{-i\Delta t\hat W_m}
\end{equation}
and the corresponding ideal quantum channel is
\begin{equation}
\mathcal U_m(\rho)=\hat U_m\rho\hat U_m^\dagger
\end{equation}
Every implementation of the same block is compared with this identical
ideal channel. The molecular Hamiltonian, propagation step, interaction
partition, and input-state convention are therefore unchanged during the
comparison.

To assess each implementation of interaction block $m$,
we use the same prescribed set of input states, weights,
and observables, collected in the probe ensemble
\begin{equation}
\mathcal P_m =
\left\{
\left(w_\nu,\rho_\nu,\mathcal O_\nu\right)
\right\}_{\nu=1}^{N_p},
\qquad
w_\nu\geq0,
\qquad
\sum_{\nu=1}^{N_p}w_\nu=1
\label{eq:probe-ensemble}
\end{equation}
Here $m$ labels the interaction block, $N_p$ is the
number of probes, and $\nu$ indexes them. Each normalized
density operator $\rho_\nu$ represents an encoded molecular
input state, $w_\nu$ specifies its relative importance,
and $\mathcal O_\nu$ contains the observables evaluated
for that input. The probes cover the excitation and
coordinate ranges relevant to the molecular benchmark,
including coherent superpositions when phase coherence
is chemically relevant. Superpositions of localized
wave packets are normalized using their actual overlaps.
All implementations of a given interaction block are
compared using the same probes, weights, and observable
scales. States used to tune compiler parameters are
separate from the validation states used for circuit
selection and the held-out states used for final testing.

To quantify how closely a noisy output state matches its ideal
counterpart, we use the squared Uhlmann fidelity
\cite{NielsenChuang2010}, which ranges from zero for states
with orthogonal supports to unity for identical normalized states
\begin{equation}
F(\rho,\sigma)
=
\left[
\Tr
\sqrt{\sqrt{\rho}\sigma\sqrt{\rho}}
\right]^2
\label{eq:uhlmann-fidelity}
\end{equation}
For a fixed calibration realization $\boldsymbol\delta$, the average
probe-state error of candidate $c$ or average infidelity error is
\begin{equation}
\epsilon_F(c;\boldsymbol\delta)
=
\sum_{\nu=1}^{N_p}
w_\nu
\left[
1-
F \left(
\mathcal E_{c,\boldsymbol\delta}(\rho_\nu),
\mathcal U_m(\rho_\nu)
\right)
\right]
\label{eq:local-fidelity-score}
\end{equation}
This relation defines a probe-dependent screening score
by comparing normalized output states. For heralded
implementations, fidelity is evaluated on the normalized
accepted output whenever its acceptance probability is
nonzero, with acceptance assessed separately.
Because fidelity does not directly quantify errors in
specific molecular properties, we also compare selected
chemically relevant observables.

Let $\hat O_{\nu k}\in\mathcal O_\nu$ have fixed importance
weight $b_{\nu k}\geq0$ and scale $s_{\nu k}>0$. We define the observable-error score
\begin{align}
\epsilon_O(c;\boldsymbol\delta)
=\sum_{\nu=1}^{N_p}w_\nu
&\sum_{k:\,\hat O_{\nu k}\in\mathcal O_\nu}
b_{\nu k}\nonumber\\
&\times\frac{\left|
\Tr \left[ \hat O_{\nu k}
\left( \mathcal E_{c,\boldsymbol\delta}(\rho_\nu)
-\mathcal U_m(\rho_\nu)\right)\right]\right|}{
s_{\nu k}}
\label{eq:local-observable-score}
\end{align}
The scales $s_{\nu k}$ have the same units as the
corresponding observables, making the score dimensionless.
All weights and scales are fixed across candidates.

For unbounded observables, the score in Eq. \eqref{eq:local-observable-score}
is evaluated only on states with sufficiently
bounded moments, as specified in Section \ref{noise:integration}.
The required signal and ancilla cutoffs are
increased until each observable and its
truncation-tail contribution converge within
a prescribed tolerance. The scales $s_{\nu k}$
are chosen from fixed physical reference values
or characteristic molecular variations, while
the tolerances reflect the desired accuracy
of the corresponding vibrational quantities.
Because a weighted score can conceal a large
error in an individual observable, critical
observables additionally satisfy
\begin{equation}
\label{eq:epsilon_max}
\frac{
\left|\langle\hat O_{\nu k}\rangle_c
-\langle\hat O_{\nu k}\rangle_{\mathrm{ideal}}\right|
}{s_{\nu k}}
\leq \epsilon_{\nu k}^{\max}
\end{equation}
where $\epsilon_{\nu k}^{\max}$ is a prescribed
dimensionless acceptance threshold, fixed
before candidate selection.

Depending on the molecular problem, the observable set may contain mode
populations, coordinate or momentum moments, well populations,
interwell coherence, or other quantities used later in the molecular
benchmark. These observables are fixed before comparing candidates and
are not changed to favor a particular implementation.

Let $\boldsymbol\delta_0$ denote the nominal calibration
point. In addition to the nominal scores
$\epsilon_F(c;\boldsymbol\delta_0)$ and
$\epsilon_O(c;\boldsymbol\delta_0)$, we evaluate their
means and upper $\alpha$-quantiles over the calibrated
joint distribution of $\boldsymbol\delta$, with a fixed
quantile level $\alpha\in(0,1)$. These quantities form
the local screening record
\begin{equation}
\mathbf s_c =
\left(
\epsilon_F^{(0)},
\epsilon_O^{(0)},
\overline{\epsilon}_F,
\overline{\epsilon}_O,
q_{\alpha,F},
q_{\alpha,O},
\mathbf R(c)
\right)
\label{eq:local-screening-vector}
\end{equation}
where $(0)$ denotes evaluation at the nominal calibration
$\boldsymbol\delta_0$, the overbar denotes averaging over the
calibrated error distribution, and $q_{\alpha,F}$ and
$q_{\alpha,O}$ are error thresholds not exceeded in at least
a fraction $\alpha$ of calibration realizations.
The resource vector $\mathbf R(c)$ is defined in
Eq.~\eqref{eq:resourcevector}. Sampling preserves the
calibrated correlations between operations.

Errors are evaluated for each calibration realization before
averaging, so cancellations in the ensemble-averaged output
do not conceal individual errors. For heralded implementations,
scores use normalized accepted outputs without
acceptance-probability weighting; acceptance is assessed
separately. These probe-dependent scores guide screening,
while final selection uses complete noisy propagation and
molecular-observable errors. They do not provide worst-case
channel guarantees.

\paragraph{Heralded implementations.}
If candidate $c$ contains heralded operations, its noisy implementation
is treated as a quantum instrument with accepted and failed branches
\begin{equation}
\mathcal E_{c,\boldsymbol\delta}^{\mathrm{acc}}
+
\mathcal E_{c,\boldsymbol\delta}^{\mathrm{fail}}
=
\mathcal E_{c,\boldsymbol\delta}
\label{eq:heralded-instrument}
\end{equation}
The state-dependent acceptance probability is
\begin{equation}
p_{\mathrm{acc}}
(\rho;c,\boldsymbol\delta)
=
\Tr
\mathcal E_{c,\boldsymbol\delta}^{\mathrm{acc}}(\rho)
\label{eq:state-dependent-acceptance}
\end{equation}
For $p_{\mathrm{acc}}(\rho;c,\boldsymbol\delta)>0$,
the conditional output used in the local scores is
\begin{equation}
\rho_{c,\boldsymbol\delta}^{\mathrm{acc}}
=
\frac{\mathcal E_{c,\boldsymbol\delta}^{\mathrm{acc}}(\rho)}
{p_{\mathrm{acc}}(\rho;c,\boldsymbol\delta)}
\end{equation}
For heralded implementations, both fidelity and observable
errors are evaluated using the normalized accepted output,
provided its acceptance probability is nonzero.
Acceptance probabilities are assessed separately. For local resource screening, the acceptance probability entering
$\mathbf R(c)$ is defined using the same probe ensemble as the local
scores
\begin{equation}
p_{\mathrm{acc}}(c)
=
\sum_{\nu=1}^{N_p}
w_\nu
\,
\mathbb E_{\boldsymbol\delta}
\left[
p_{\mathrm{acc}}
(\rho_\nu;c,\boldsymbol\delta)
\right]
\label{eq:screening-acceptance}
\end{equation}
where $\mathbb E_{\boldsymbol\delta}$ denotes averaging
over the calibrated joint probability distribution
of the control-error parameters $\boldsymbol\delta$. Thus the quantity $-\log p_{\mathrm{acc}}$ in the resource vector has a
fixed and reproducible meaning. During complete molecular propagation,
however, acceptance remains state dependent and is propagated using the
unnormalized accepted branch. Normalization is performed only when a
conditional output state is required. Acceptance probabilities are not
multiplied independently unless the corresponding operations are
actually independent.
Gate-internal measurements and feedforward are already contained in
$\mathcal E_{c,\boldsymbol\delta}$. Final molecular readout is treated
separately through the appropriate noisy POVM and is not counted again as gate noise.

\paragraph{Finite-cutoff validation.}
Numerical evaluation requires finite photon-number cutoffs
for the signal, interaction-ancilla, and explicitly modeled
resource modes. Since Gaussian and cubic-phase operations
can induce rapid photon-number growth \cite{Rudolph2025Energy},
we assess cutoff sensitivity by monitoring intermediate
occupations and performing numerical refinement tests.
 Each cutoff must be increased independently
until the relevant scores and observables converge within
prescribed tolerances, while monitoring intermediate
occupations throughout the optical sequence. A zero-noise
calculation must also verify that the truncated implementation
reproduces the intended ideal interaction within the stated
numerical tolerance.
For small interaction blocks, an optional additional check
is the diamond norm of the difference between the ideal and
noisy maps on a common finite Fock space~\cite{Watrous2009}.
Probability lost through projection must be retained as
leakage rather than removed by renormalization.
For heralded implementations, this comparison uses
unnormalized accepted maps, not normalized conditional outputs.
These checks support numerical validation but do not replace
the molecular-observable criteria for candidate selection.
Extending finite-cutoff conclusions to the full bosonic
channels requires explicit truncation and numerical-error bounds.

\subsection{Propagation-level assessment}
\label{sec:propagation}
Local screening does not determine the final circuit because repeated
use of an implementation can amplify small errors and because different
interaction blocks appear together with the noisy Gaussian layers of the
molecular propagation. Final selection is therefore performed only after
constructing complete compiled circuits.

Let
\begin{equation}
\mathcal C=(c_1,\ldots,c_M)
\label{eq:complete-circuit-choice}
\end{equation}
specify the selected implementations of the $M$ nonlinear
interaction blocks, where $c_m$ is a surviving candidate
for block $\hat W_m$, with $m=1,\ldots,M$.
Together with the prescribed operation schedule, these
choices define the physical step channel
$\mathcal E_{\Delta t,\boldsymbol\delta}^{\mathcal C}$,
which includes the noisy Gaussian kinetic and
quadratic-potential layers and the selected nonlinear
implementations in their execution order.

For identically scheduled propagation steps, with
interaction ancillas reset after their last use and
quasistatic calibration parameters
$\boldsymbol\delta$ held fixed throughout the full
propagation interval, the noisy propagated state is
\begin{equation}
\rho_{\mathcal C}(t_f)
=
\mathbb E_{\boldsymbol\delta}
\left[
\left(
\mathcal E_{\Delta t,\boldsymbol\delta}^{\mathcal C}
\right)^{n_t}
(\rho_0)
\right]
\label{eq:full-noisy-propagation}
\end{equation}
Here $\rho_0$ is the initial encoded molecular state,
$\Delta t$ is the molecular time step, and
$n_t=t_f/\Delta t$ is the integer number of steps
up to the final molecular time $t_f$ defined in Eq. \eqref{eq:deltat}.
The power denotes repeated channel composition, and
$\mathbb E_{\boldsymbol\delta}$ denotes averaging over
the calibrated joint distribution of control errors
after the complete conditional propagation.
In this expression, $\boldsymbol\delta$ is held fixed
throughout all $n_t$ steps.
For quasistatic errors, the same calibration realization
$\boldsymbol\delta$ is retained throughout the propagation,
and outputs are averaged only afterward. Averaging the
step channel before repetition would instead describe
independently resampled errors at each step.
If an auxiliary mode retains memory between steps,
Eq. \eqref{eq:full-noisy-propagation} must be replaced by
joint signal-auxiliary evolution.

To isolate errors caused by the photonic implementation, the reference
state is the noise-free split evolution defined by the same
$\Delta t$
\begin{equation}
\rho_{\mathrm{split}}(t_f)
=
\left(
\mathcal U_{\Delta t}
\right)^{n_t}
(\rho_0)
\label{eq:split-reference-state}
\end{equation}
where $\mathcal U_{\Delta t}$ is the ideal channel associated with
Eq. \eqref{eq:strang}. Comparison with the exact evolution
$e^{-i\hat Ht_f}\rho_0e^{i\hat Ht_f}$ is performed separately when
diagnosing the kinetic-potential splitting error. This separation
prevents product-formula error from being incorrectly attributed to the
photonic implementation.

For end-to-end molecular accuracy, errors are
also assessed relative to the intended molecular
evolution using the same observable scales and
weights as Eq. \eqref{eq:local-observable-score}.
The total error budget distinguishes molecular-model
and input-preparation errors, product-formula
splitting, approximate synthesis when applicable,
hardware noise, and readout and statistical
uncertainties. Each contribution is evaluated
against an appropriate intermediate reference to
avoid double counting. Numerical truncation and
integration errors are reported separately as
simulation uncertainties, rather than physical
device errors. The compiler optimizes the hardware
contribution under a fixed molecular model and
propagation protocol; the complete molecular
benchmark must additionally verify that the
combined observable error meets its prescribed
accuracy target.

To compare complete candidate circuits, we prescribe a
validation ensemble
$\mathcal V=\{(w_\mu^{\mathrm{val}},
\rho_\mu^{\mathrm{val}},
\mathcal O_\mu^{\mathrm{val}})\}$.
Here, $\mu$ labels an initial molecular state
$\rho_\mu^{\mathrm{val}}$, its associated observable set
$\mathcal O_\mu^{\mathrm{val}}$, and its importance weight
$w_\mu^{\mathrm{val}}\geq0$, with
$\sum_\mu w_\mu^{\mathrm{val}}=1$.
These states are separate from the local screening probes
and the held-out states used for final testing.
For each observable $\hat O_{\mu k}$, the weight
$b_{\mu k}\geq0$ specifies its relative importance and
the scale $s_{\mu k}>0$ makes its error dimensionless.
Keeping this ensemble, weights, and scales identical across
candidate circuits, we define the propagation-level score as
\begin{align}
\epsilon_{\mathrm{val}}(\mathcal C)
=&
\sum_\mu
w_\mu^{\mathrm{val}}
\sum_{k:\,\hat O_{\mu k}\in\mathcal O_\mu^{\rm val}}
b_{\mu k}\nonumber\\
&\times
\frac{
\left|
\Tr
\left[
\hat O_{\mu k}
\left(
\rho_{\mathcal C,\mu}(t_f)
-
\rho_{\mathrm{split},\mu}(t_f)
\right)
\right]
\right|
}{
s_{\mu k}
}
\label{eq:propagation-validation-score}
\end{align}
This score quantifies deviations of molecular observables
from the ideal split evolution, isolating the effect of
the noisy photonic implementation. Final-state fidelity
may also be reported when numerically practical, but
circuit selection uses the prescribed molecular observables.

To compare implementations consistently, we keep $\Delta t$
fixed. Reducing $\Delta t$ decreases the formal splitting
error but increases the number of gate applications and
may therefore increase accumulated hardware noise.
Optimizing $\Delta t$ requires recompiling and evaluating
each choice with its corresponding physical schedule
and noise model.
Local scores therefore guide candidate screening, whereas
complete noisy propagation determines molecular-observable
accuracy and final circuit selection under the resource
constraints.

The following section introduces the NAPIC,
which uses these quantities to search over admissible
photonic implementations and select a complete circuit
under the prescribed resource constraints.

\section{Circuit design and validation with NAPIC}
\label{sec:napic-revised}
NAPIC translates the molecular propagation problem into
a photonic circuit by selecting among equivalent interaction
constructions based on their effects on molecular observables
under hardware noise. This section presents the algorithm,
including the construction of alternative photonic implementations, resource-constrained circuit
search, and independent validation, together with its
computational and physical resource requirements.
The complete procedure is summarized in
Algorithm \ref{tab:napic-algorithm}.

\subsection{Inputs and candidate circuit generation and screening}
\label{sec:napic-inputs}
The compiler takes the previously defined molecular specification,
backend, resource budget, ensembles, and scores as inputs.
It uses beam search, a heuristic search method that builds
solutions step by step while retaining only a fixed number
of the most promising partial solutions \cite{Lemons2022}.
Here, each step adds an implementation of the next interaction
block to a partial circuit. Choices that provably exceed the
resource budget are discarded, and at most
$K_{\rm beam}\in\mathbb{N}$ partial circuits with the best
screening priorities are retained. This maximum number is
called the beam width. The parameter $\lambda_{\rm scr}>0$
weights fidelity error relative to observable error in the
ranking. Restricting the search in this way reduces its cost
but does not guarantee the globally optimal circuit.

An executable input specification must provide the coefficient precision
$b$, exact template arithmetic, finite control grids, expression-size
limit, and backend routines for lowering, routing, scheduling,
preparation, measurement, and noise evolution. Decimal molecular inputs
are interpreted as fixed finite-precision data; symbolic identity checks
do not remove their physical uncertainty. Templates must return signed
elementary gates, mode labels, dependencies, and durations, with the
normalization and loop ordering of Section \ref{sec:rewrites}. The specification also fixes
random seeds, finite cutoff and integration-refinement lists, sampling
checkpoints up to $N_\delta^{\max}$, and a wall-time limit. An absent
routine or unsupported observable returns an input-specification failure.

For each interaction block $\hat W_m$, breadth-first enumeration to $D_{\max}$ uses a fixed
template ordering and the structural deduplication of Section \ref{subsec:compiler-layers}.
Candidates outside hardware or resource-energy limits are rejected.
The zero-noise and numerical checks of Section \ref{sec:assessment} precede scoring;
failure to resolve them within the prescribed limits is recorded as
\emph{numerically unresolved}, not as physical infeasibility. The
screening, validation, and test samples are separate. Common random
scenarios across candidates \cite{GlassermanYao1992} preserve the backend's
temporal correlations.

For each component $s_{c,i}$ of candidate $c$'s screening
record, construct an uncertainty interval
$[s^-_{c,i},s^+_{c,i}]$, where $i$ labels the component
and the superscripts $-$ and $+$ denote its lower and
upper bounds. These intervals account for sampling and
numerical uncertainty; exactly known deterministic costs
have zero-width intervals. For independent, identically
distributed calibration samples, the finite-dimensional
model uses Hoeffding bounds for means of bounded
scores~\cite{Hoeffding1963} and inverted
Dvoretzky--Kiefer--Wolfowitz bounds on the empirical
cumulative distribution function (CDF) for
quantiles~\cite{Massart1990}. Observable ranges are
determined from the truncated observable matrices,
and the intervals are enlarged to include separately
assessed numerical-error bounds.

At $n$ independent
samples and allocated failure probability $\eta'$, the CDF radius is
$u_n=\sqrt{\log(2/\eta')/(2n)}$; the mean radius is its product with
the score range, and quantile endpoints are empirical inverse-CDF
values at $\alpha\pm u_n$, using support bounds outside $(0,1)$.
The prescribed cutoff/tail allowance is added separately. Allocate
$\eta_{\rm conf}$ over all candidate comparisons and sampling checkpoints
using a union bound; correlated samples within a run are not counted as
independent runs. Acceptance intervals use bounded trace samples, or
binomial intervals for measured success/failure records. Conditional
output intervals propagate uncertainty in both the unnormalized
numerator and acceptance denominator. A zero observed success count is
not evidence of exactly zero acceptance: if its positive lower bound
cannot be established, conditional evaluation remains unresolved.
These confidence statements concern the declared finite model;
empirical cutoff convergence is not a rigorous continuum certificate.

Let $\mathcal A_m$ denote the evaluable circuit candidates
for interaction block $W_m$. A candidate $c$ conservatively
dominates $c'$ if it is no worse in every screening component
and strictly better in at least one, accounting for uncertainty
\begin{equation}
 c\prec c'\quad\Longleftrightarrow\quad
 \begin{cases}
 s^+_{c,i}\le s^-_{c',i}&\text{for every }i\\
 s^+_{c,j}<s^-_{c',j}&\text{for at least one }j
 \end{cases}
 \label{eq:napic-dominance}
\end{equation}
Unresolved pairs are both retained in $\mathcal A_m^{\rm keep}$.
This pruning remains heuristic because the probe family does not cover
all intermediate molecular states. An empty retained set returns the
affected block and the rejection or resolution failures.

\subsection{Budget-constrained circuit search}
\label{sec:napic-search}
For reproducible resource bounds, the baseline freezes each template's
internal schedule and routing, inserts synchronization at block
boundaries, and performs no merging across blocks or propagation steps.
Parallel operations within a template follow Section \ref{subsec:resources}. The budget in
Eq. \eqref{eq:budgetvector} applies to one attempted propagation to $t_{\rm f}$;
preparation and final readout costs are reported additionally. 

Let
$\mathcal R_{\rm run}(\mathcal{C})$ denote the complete scheduled resource record.
For a partial choice $\mathcal C_m$, lower bounds on additive counts and latency
include mandatory Gaussian layers, the selected templates, and the
minimum cost of each unassigned block, repeated $n_t$ times.
Bounds on peak ancilla use and squeezing are the corresponding maxima.
This construction is valid under the fixed block barriers; a scheduler
that permits cross-block optimization must supply new valid bounds.
The lower bound on $-\log p_{\rm acc}$ is zero until full propagation:
local probe-averaged acceptances are not multiplied. Unsupported bounds
are likewise set to zero, and the number of resulting unpruned choices
is included in the search-cost report.
Using the upper uncertainty bounds $q_{\alpha,O}^{+}$
and $q_{\alpha,F}^{+}$ of the observable-error and
infidelity quantiles in Eq.~\eqref{eq:local-screening-vector},
respectively, we define the screening priority as
\begin{equation}
 h(\mathcal{C}_m)=\sum_{j=1}^{m}
 \left[q^+_{\alpha,O}(c_j)+\lambda_{\rm scr}q^+_{\alpha,F}(c_j)\right]
 \label{eq:napic-priority}
\end{equation}
Starting from the empty choice, extend each retained partial circuit
with every member of $\mathcal A_m^{\rm keep}$, reject only certified
budget violations, and retain the $K_{\rm beam}$ smallest priorities.
Ties use a fixed canonical ordering. This priority is not an error bound;
beam truncation may discard the best complete circuit.

\subsection{Molecular propagation and circuit selection}
\label{sec:napic-selection}
Recompute each shortlisted circuit's full resources and propagate the
validation ensemble with Eq. \eqref{noise:candidate-channel} and Section \ref{sec:propagation}.
Eq. \eqref{eq:full-noisy-propagation} applies only under its stated reset and
quasistatic assumptions; otherwise retain the specified correlated
sequence and auxiliary memory. For heralding, compose accepted maps
without intermediate normalization, average their unnormalized outputs,
and normalize at each measured prefix. No prefix is conditioned on
future success.

To assess molecular-observable accuracy over the propagation
interval, we define $J_{\mathrm{val}}(\mathcal C)$ as the
weighted average of the validation score in
Eq.~\eqref{eq:propagation-validation-score} over the
prescribed evaluation times
\begin{equation}
 J_{\rm val}(\mathcal{C})=\sum_{\ell=1}^{L}w_\ell^{\rm time}\epsilon_{\rm val}(\mathcal{C};t_\ell)
 \label{eq:napic-objective}
\end{equation}
The feasible set contains only circuits passing hardware,
occupation, resource-energy, and numerical checks and
satisfying the following accuracy and acceptance conditions
\begin{equation}
 J_{\rm val}^{+}(\mathcal{C})\le\epsilon_{\rm hw},\qquad
 p_{\rm acc}^{-}(\mathcal{C};\mu,t_\ell)\ge e^{-\mathcal B_{\rm acc}}
 \label{eq:napic-feasibility}
\end{equation}
Here $J_{\rm val}^{+}(\mathcal{C})$ is the upper uncertainty bound on the validation score, $p_{\rm acc}^{-}(\mathcal{C})$ is the lower uncertainty bound on the acceptance probability of circuit \(\mathcal C\), $L$ is the number of evaluation times,
$t_\ell=k_\ell\Delta t$, where
$1\leq k_1<\cdots<k_L=n_t$ are integers.
The time weights satisfy $w_\ell^{\rm time}\geq0$
and $\sum_{\ell=1}^{L}w_\ell^{\rm time}=1$.
The input tolerances $\epsilon_{\rm hw}>0$ and
$\epsilon_{\rm tot}>0$ specify the allowed hardware
contribution and total molecular-observable error,
respectively, using the prescribed observable scales
and aggregation convention.
In the feasibility conditions below, superscripts
denote uncertainty bounds. The acceptance test applies
to every positive-weight validation input and every
evaluation time, including $t_{\rm f}$.
The critical-observable limits in
Eq. \eqref{eq:epsilon_max} are imposed at these times
using the validation inputs and upper error bounds.
These are finite-ensemble conditions, not worst-case
guarantees over the entire input family.

Among feasible circuits, select the one minimizing
$J_{\rm val}^{+}$, resolving ties by lower latency and then
canonical ordering. Overlapping score intervals do not
establish an accuracy advantage. If no circuit passes,
report \emph{no acceptable circuit found by this search},
distinguishing confirmed violations from unresolved
numerical or statistical uncertainty. Fix the selected
circuit before evaluation on held-out states and fresh
calibration samples, and report failures without retuning.
Validation is conditional on the specified molecular and
noise models; a claim of physical molecular accuracy also
requires the total error assessment in
Section~\ref{sec:propagation} to meet $\epsilon_{\rm tot}$,
including molecular-model uncertainty.
If held-out accuracy or acceptance tests fail, report
the circuit and its results as diagnostic only.

Execution requires specified preparation and measurement
circuits, including their errors and costs. Quadrature
moments use calibrated homodyne settings; number
occupations use number detection in
Eq. \eqref{eq:number}, and well populations use coordinate
outcome bins. Interwell coherence requires additional
measurements, such as projections onto superpositions of
orthonormal localized states with relative phases $0$
and $\pi/2$, implemented by specified readout circuits.
It cannot be inferred from well populations alone.
For $J_{\rm meas}$ requested estimates across measurement
settings, input states, and evaluation times, a median-of-means
estimator using independent accepted samples with conditional
variance bounded by $\sigma_O^2$
requires
\begin{equation}
O[\max\{1,\sigma_O^2/\epsilon_{\rm stat}^2\}
\log(J_{\rm meas}/\eta_{\rm conf})]
\end{equation}
accepted shots per estimate. Here, $\epsilon_{\rm stat}>0$
is the absolute statistical precision and
$\eta_{\rm conf}$ is the total failure-probability budget. This bound ensures that all $J_{\rm meas}$ estimates
achieve absolute error at most $\epsilon_{\rm stat}$
with probability at least $1-\eta_{\rm conf}$.
For unbounded observables, the moment and tail controls
of Section \ref{sec:assessment} must also be satisfied.
Destructive measurements require fresh state preparation
for each shot. Estimates that fail to achieve the prescribed
statistical precision within the available shot budget
are reported as unresolved.

\subsection{Computational cost and validation}
\label{sec:napic-cost}
We first quantify the size of candidate generation and circuit
search. For interaction block $m$, let $A_m=|\mathcal A_m|$ and
$K_m=|\mathcal A_m^{\rm keep}|$ be the number retained after
local screening. The total number of evaluable candidates
is $A=\sum_{m=1}^{M}A_m$.
If each rewrite node generates at most $B_{\rm rw}$
children and the maximum rewrite depth is $D_{\max}$,
the total number of generated rewrite nodes is bounded by
$R_{\rm rw}\leq M\sum_{d=0}^{D_{\max}}B_{\rm rw}^{d}$,
including one root node per interaction block.
Using the retained candidates, the number of partial-circuit
extensions performed by beam search satisfies
\begin{equation}
 N_{\rm expand}\le K_1+K_{\rm beam}\sum_{m=2}^{M}K_m
 \label{eq:napic-expansions}
\end{equation}
where $N_{\rm expand}$ counts attempted partial-circuit
extensions before resource rejection and beam pruning.
The first block contributes $K_1$ extensions, while
each subsequent block contributes at most
$K_{\rm beam}K_m$.

Let $C_{\rm sym}(S,b)$ denote the computational cost of
symbolic verification and canonicalization for an expression
of size at most $S$ involving $b$ variables. The total
classical compilation cost $T_{\rm comp}$ can then be expressed as an
asymptotic upper bound $O$, in terms
of the costs of the individual subroutines as
\begin{equation}
\begin{split}
 T_{\rm comp}=O\bigl(&R_{\rm rw}C_{\rm sym}(S,b)+C_{\rm lower}\\
 &+C_{\rm local}+C_{\rm full}+\sum_m A_m^2\\
 &+N_{\rm expand}C_{\rm bound}\\
 &+N_{\rm expand}\log(1+N_{\rm expand})\bigr)
\end{split}
\label{eq:napic-classical-cost}
\end{equation}
Here $C_{\rm lower}$ sums all attempted lowering/scheduling costs,
$C_{\rm bound}$ is the per-extension resource-bound cost, and
$C_{\rm local},C_{\rm full}$ include all probes, calibration samples,
reference calculations, cutoff refinements, and numerical integration.
With dense matrices of joint dimension $D$, a direct master-equation
right-hand-side evaluation costs $O(J_{\rm op}D^3)$ for $J_{\rm op}$
Hamiltonian or jump terms. Thus propagation work scales with this cost
times the accumulated integration evaluations over states, samples,
and candidates, not merely $N_{\rm expand}$.
Explicitly, the accumulated evaluation count is
$\sum_e n_e N_{\delta,e} I_e$, where $e$ runs over attempted candidate
and reference evaluations (including refinements), $n_e$ counts input
states, and $I_e$ counts integration evaluations per state and sample;
deterministic references have $N_{\delta,e}=1$. The dimension $D$ is
the product of the retained dimensions of all explicitly modeled modes.
Sequential evaluation uses $O(D^2)$ state memory, plus operator,
template, candidate, and beam storage; explicit dense superoperators
would instead require $O(D^4)$ memory. A complete assessment of classical compilation
cost should report measured runtime and peak
memory usage, specify the input precision, and
include the computational effort spent on
unsuccessful candidate evaluations.

For a constructive execution bound, let $M_3$ and $M_4$
denote the numbers of nonzero cubic and quartic monomials,
respectively. Each cubic monomial requires at most four
cubic-phase gates using the polarization identities of
Section \ref{sec:rewrites}. For a quartic monomial, the signed-square
construction requires at most two ancilla-mediated loops,
each consisting of four conditional couplings. Each
coupling contains at most two cubic monomials, each
implementable using at most four cubic-phase gates.
Therefore, the unmerged monomial construction satisfies
\begin{equation}
 N_3^{\rm step}\le4M_3+64M_4,\qquad
 N_3^{\rm run}=n_tN_3^{\rm step}
 \label{eq:napic-cubic-count}
\end{equation}
This is a constructive bound, not a claim that every expanded rewrite
is equally short. Exact counts for selected templates include their
Gaussian conjugations, Fourier rotations, injection, and feedforward.
Each collective cubic in this construction has support at most three;
on full connectivity its Gaussian overhead is constant. With maximum
routing overhead $r_{\rm route}$ per elementary operation and Gaussian
propagation cost $G_2$, the per-step gate count is
\begin{equation}
O(G_2+r_{\rm route}(M_3+M_4))
\end{equation}
for fixed injection templates.
Dense force tensors have at most $\binom{N+2}{3}$ and $\binom{N+3}{4}$
such monomials. A generic Gaussian layer can use $O(N^2)$ gates on
full connectivity; hardware restrictions can increase this cost.
We denote by $\tau_{\rm step}$ the scheduled optical
latency of one compiled propagation step and by
$\tau_{\rm run}$ the total propagation latency per
attempt, with $\tau_{\rm run}=n_t\tau_{\rm step}$
under the fixed repeated-step schedule.

Under the block barriers, the per-step circuit depth is the
Gaussian-layer depth plus the sum of template depths, and
the total propagation depth is $n_t$ times this value;
non-Gaussian depth is reported separately. The peak optical
width includes the $N$ signal modes and all simultaneously
required auxiliary and resource modes. The baseline contains
no Kerr or cross-Kerr gates. The synthesis templates are
ideally exact, while numerical cutoff, hardware, and
product-formula errors are assessed separately. The number
of propagation steps $n_t$ is an input whose accuracy
requires convergence checks. Approximate templates, if
introduced, must have gate counts depending explicitly on
their synthesis tolerance. For comparison, $d_j$ denotes
the truncated Fock-space dimension of signal mode $j$,
and $\sum_{j=1}^{N}\lceil\log_2 d_j\rceil$ gives the
corresponding binary-encoding qubit count, not a physical
resource of the CV photonic implementation.

The resource assessment also includes the sampling
overhead associated with probabilistic photonic operations.
If $n_{\rm shot}$ accepted measurement samples are required
and each independent execution succeeds with probability
$p>0$, the expected number of attempts is $n_{\rm shot}/p$.
This overhead is evaluated for each prescribed input state,
measurement setting, and propagation time, including
state preparation and readout costs. For heralded
implementations, early termination following an unsuccessful
event can reduce the actual execution cost, whereas
assigning the full circuit cost to every attempt provides
a conservative upper bound. Probabilistic offline preparation
of non-Gaussian resource states is accounted for separately
through its preparation yield, avoiding double counting.

\begin{table*}[t]
\centering
\caption{Resource bounds and computational costs of NAPIC.
Gate-count, depth, and optical-mode bounds apply to the serial,
unmerged monomial construction with fixed implementation templates;
actual costs depend on the selected circuit and hardware backend.}
\label{tab:napic-summary}
\small
\renewcommand{\arraystretch}{1.35}
\setlength{\tabcolsep}{3pt}
\begin{tabular}{|ccc|}
\hline
\multicolumn{1}{|c}{\textbf{Resource}} &
\multicolumn{1}{c}{\textbf{Bound or specification}} &
\multicolumn{1}{c|}{\textbf{Resource type}} \\
\hline
\hline
Cubic-phase calls
& $N_3^{\rm run}\le n_t(4M_3+64M_4)$
& Non-Gaussian \\

Total elementary gates
& $O \left(n_t[G_2+r_{\rm route}(M_3+M_4)]\right)$
& Gate complexity \\

Circuit depth
& $D_{\rm run}\le n_t \left[D_2+d_{\rm col}(4M_3+64M_4)+16M_4\right]$
& Execution depth \\

Non-Gaussian depth
& $D_{\rm NG}\le n_t(4M_3+64M_4)$
& Non-Gaussian depth \\

Optical modes
& $N_{\rm opt}\le N+2+a_{\rm extra}$
& Hardware width \\

Optical latency
& $n_t\tau_{\rm step}$
& Execution time \\

Expected sampling attempts
& $n_{\rm shot}/p_{\rm acc}$
& Sampling \\

Classical compilation time
& $T_{\rm comp}$
& Classical computation \\

Density-matrix storage
& $O(D^2)$
& Classical memory \\

\hline
\end{tabular}
\end{table*}

Table \ref{tab:napic-summary} summarizes the gate counts,
circuit depths, optical-mode requirements, execution latency,
sampling overhead, and classical computational costs of NAPIC.
The gate-count, depth, and width bounds refer to a serial
realization of the unmerged monomial construction with fixed
implementation templates. Here, $D_{\rm run}$ and $D_{\rm NG}$
denote the total circuit depth and non-Gaussian depth,
respectively, and $N_{\rm opt}$ is the maximum number of
simultaneously required optical modes. The quantity $D_2$
is the combined depth of the Gaussian propagation layers
per step, while $d_{\rm col}$ bounds the depth of one
collective cubic-phase implementation, including its Gaussian
basis changes, injection, and feedforward. The additional
$16M_4$ term bounds ancillary Fourier-rotation layers,
which are excluded from $d_{\rm col}$. Each cubic-phase
call contributes one non-Gaussian layer. Serial injection
uses at most one interaction ancilla and one cubic-resource
mode; $a_{\rm extra}$ is the backend-specified number of
additional simultaneous preparation or readout modes.
Thus, $N_{\rm opt}\le N+2$ when $a_{\rm extra}=0$.
Offline resource preparation is accounted for separately.
Actual resource counts are reported for the selected
photonic circuit and its execution schedule.

\begin{table*}[t]
\centering
\refstepcounter{napicalgorithm}
\label{tab:napic-algorithm}
\begin{tcolorbox}[
  width=\textwidth,
  colback=gray!3,
  colframe=gray!65,
  colbacktitle=gray!25,
  coltitle=black,
  boxrule=0.6pt,
  arc=2mm,
  left=3mm,
  right=3mm,
  top=1.5mm,
  bottom=1.5mm,
  fonttitle=\small\bfseries,
  title={Algorithm \thenapicalgorithm:
  NAPIC for anharmonic molecular vibrational dynamics}
]
\small
\begingroup
\algrenewcommand{\algorithmicrequire}{\textbf{Input:}}
\algrenewcommand{\algorithmicensure}{\textbf{Output:}}
\begin{algorithmic}[1]

\Require Molecular Hamiltonian $\hat H$,
propagation parameters $(t_f,\Delta t)$,
interaction blocks $\{\hat W_m\}_{m=1}^{M}$,
rewrite library $\mathcal T$,
photonic gate library $\mathscr{G}$,
noise model $\mathcal N$,
resource budget $\mathcal B$,
and prescribed input states and observables.

\Ensure Selected photonic circuit and schedule;
molecular observables, errors, and resource costs;
or a documented failure.

\State Fix the molecular model, propagation protocol,
       resource constraints, and numerical tolerances.

\For{$m=1,\ldots,M$}

  \State Generate admissible exact polynomial
         rewrites of $\hat W_m$ using $\mathcal T$.

  \State Verify algebraic equivalence and remove
         duplicate construction structures.

  \State Compile each candidate into Gaussian
         and non-Gaussian photonic gate sequences.

  \State Assign physical schedules, resource costs,
         and elementary-operation noise channels.

  \State Reject hardware-infeasible candidates; record failed
numerical convergence checks as unresolved.

  \State Evaluate local noise scores and acceptance
         probabilities on prescribed probe states.

  \State Apply uncertainty-aware Pareto pruning
         and retain admissible candidates.

\EndFor

\State Construct complete circuits using beam search
       with width $K_{\rm beam}$ and resource budget
       $\mathcal B$.

\For{each shortlisted complete circuit}

  \State Propagate validation states under the
         complete noisy channel, including heralding.

  \State Evaluate molecular-observable errors,
         acceptance probabilities, and resource costs.

  \State Retain circuits satisfying the prescribed
         accuracy, acceptance, and resource limits.

\EndFor

\State \textbf{If} no feasible circuit remains,
       \textbf{return} the failure or unresolved status.

\State Select the feasible circuit minimizing $J_{\rm val}^{+}$
according to the prescribed tie-breaking rule.

\State Evaluate the selected circuit on independent
       test states and calibration samples.
\If{held-out accuracy or acceptance tests fail}
    \State \Return selected circuit and results
           with diagnostic-only status.
\Else
    \State \Return validated circuit, observable
           trajectories, errors, acceptance,
           gate counts, circuit depth, optical latency,
           and classical computational costs.
\EndIf
\end{algorithmic}
\endgroup
\end{tcolorbox}
\end{table*}

\section{Molecular benchmark}
\label{sec:bench}
Anharmonic molecular vibrations have been extensively
investigated using high-level quantum-chemistry methods
and spectroscopic calculations, providing accurate
descriptions of vibrational energies and mode coupling
\cite{Kahn2010,Polyansky2018}.
Classical computational approaches, including discrete
variable representation (DVR) and multiconfiguration
time-dependent Hartree (MCTDH), also provide established
frameworks for treating anharmonic vibrational dynamics
\cite{Light1985,Meyer1990}.
Motivated by these studies, we evaluate the accuracy
and physical performance of NAPIC by considering the
anharmonic vibrational dynamics of the isolated gas-phase
water molecule $\mathrm{H}_2{}^{16}\mathrm{O}$.
The benchmark examines vibrational frequencies,
mode populations, and quantum coherence under
photonic hardware noise arising from photon loss,
finite-resource nonlinear gates, and calibration errors.
The benchmark implements the exact-rewrite generation,
elementary-gate noise propagation, and
molecular-observable evaluation stages of
Algorithm \ref{tab:napic-algorithm} under a fixed
synthetic hardware model. Circuit screening and
selection use the benchmark-specific settings
described in the Supplemental Material.
The resulting implementations are compared in terms
of molecular-observable errors, optical resource
requirements, circuit depth, and execution costs.
Numerical results are compared with vibrational
configuration interaction (CI) calculations for
the same molecular Hamiltonian, while experimental
anharmonic band origins provide independent
spectroscopic reference values \cite{Polyansky2018}.
Throughout the benchmark, the molecular Hamiltonian,
initial states, propagation protocol, and observables
are held fixed across photonic implementations and
same-Hamiltonian CI calculations to distinguish
hardware-induced deviations from molecular-model
and numerical errors.
Numerical convergence checks and independent
validation tests are performed to assess the
reliability of the results.

\subparagraph{Numerical implementation.}
The numerical calculations were performed using
Python with NumPy for numerical operations,
SciPy for vibrational CI calculations and
time propagation, SymPy for symbolic verification
of polynomial identities, and Matplotlib for
visualization. Optical operators were constructed
in truncated Fock spaces, and noisy quantum
dynamics were simulated using a positive low-rank
density-matrix representation. The numerical
implementation directly propagates the specified
photonic noise channels without relying on an
external photonic simulator. Numerical convergence
checks, circuit-resource records, and the resulting
observable trajectories are retained for
reproducibility.
\subsection{Water Hamiltonian and independent references}
For a nonlinear molecule containing $N$ atoms, the number
of independent vibrational normal modes is $3N-6$.
Since $\mathrm{H_2O}$ is a nonlinear triatomic molecule,
it has three vibrational modes: bending, symmetric-stretch and asymmetric-stretch
where $j=(b,s,a)$ labels their coordinates; these map to the position quadratures of three signal modes. The input Hamiltonian is the local rectilinear fourth-order force field of \cite{McArdle2019}, expressed in wavenumber units
\begin{align}
 \tilde H &=\tfrac12\sum_{j=b,s,a}\tilde\omega_j(\hat p_j^2+\hat x_j^2)+\tilde V_3+\tilde V_4\nonumber\\
 \tilde V_r&=\sum_{|\boldsymbol\alpha|=r}g_{\boldsymbol\alpha}
\prod_{j=b,s,a}\hat x_j^{\alpha_j},\quad r=3,4
 \label{eq:water-potential}
\end{align}
Here $\tilde H=\hat H/(hc)$, where $h$ is Planck's constant and $c$ is the
speed of light, $[\hat x_j,\hat p_k]=i\delta_{jk}$ and $(\tilde\omega_b,\tilde\omega_s,\tilde\omega_a)=(1628.377529,3821.859416,3947.689163)\,\mathrm{cm}^{-1}$ \cite{McArdle2019} . All six tabulated cubic and eight quartic distinct monomials are included; the coefficient convention and full numerical list are given in Table \ref{tab:water-coeff} of the Supplemental Material. No additional unreported force constants are fitted. In particular, the unlisted symmetry-allowed $x_b^3x_s$ term is set to zero. Since the supplied pure-bending fourth-order term is negative, this is a \emph{local} near-equilibrium polynomial, not a globally confining water potential. The spectral calculations therefore refer to the
finite-basis representation of this local
near-equilibrium Hamiltonian. The resulting
vibrational levels are interpreted within this
representation, rather than as a globally defined
bound-state spectrum of the unrestricted polynomial
potential.

For a same-model classical reference, we diagonalize this identical polynomial by vibrational CI, using padded oscillator powers before projection. We also calculate harmonic propagation
($\tilde V_3=\tilde V_4=0$) and apply
second-order vibrational perturbation theory (VPT2)
to the same molecular force field.
Experimental anharmonic band origins of gas-phase water
for zero rotational angular momentum ($J'=0$),
including fundamental, overtone, and combination
transitions, are taken from \cite{Polyansky2018}; these are experimentally derived term values, not harmonic frequencies. 
The high-accuracy spectroscopic data in \cite{Polyansky2018} provide an
independent reference based on a refined molecular
potential energy surface. Differences between the
 vibrational CI results and experimental frequencies
therefore reflect, in part, the accuracy of the
molecular potential rather than errors associated
with its photonic implementation.

\subsection{Photonic implementation and resource assessment}
For each initial vibrational state $|\psi_0\rangle$,
we evaluate the survival probability and the mean
occupations of the three signal modes
\begin{equation}
\begin{aligned}
\label{eq:measure}
 S(t)&=\langle\psi_0|\hat \rho_s(t)|\psi_0\rangle\\
 N_j(t)&=\mathrm{Tr}[\hat n_j\hat \rho_s(t)],\quad j=b,s,a
\end{aligned}
\end{equation}
Here, $\hat{\rho}_s(t)$ is the reduced density operator
of the three signal modes. The survival probability
$S(t)$ measures the probability of finding the system
in its initial vibrational state, while $N_j(t)$
denotes the mean vibrational occupation of mode $j$.
Their evolution characterizes
the redistribution of vibrational excitations
induced by anharmonic interactions and hardware noise.

Following the general validation-score definition in
Eq. \eqref{eq:napic-objective}, we define
\begin{equation}
J_i = \frac{1}{80}
\sum_{\mu=1}^{2}
\sum_{k=1}^{10}
\sum_{O\in\{S,N_b,N_s,N_a\}}
\left|
O_{\mu}^{\rm noisy}(t_k)
- O_{\mu}^{i}(t_k)
\right|
\label{eq:water-error}
\end{equation}
where $i\in\{\mathrm{hw},\mathrm{CI}\}$ denotes the
reference calculation, $\mu$ labels the two
validation states, $t_k$ denotes the ten nonzero
molecular propagation times, and $O$ represents
the four observables defined in Eq. \eqref{eq:measure}.
The reference $O_{\mu}^{\rm hw}(t_k)$ is obtained
from ideal split evolution, whereas
$O_{\mu}^{\rm CI}(t_k)$ is obtained from
same-Hamiltonian vibrational CI. Thus, $J_{\rm hw}$ quantifies
hardware-induced observable errors, while
$J_{\rm CI}$ also includes errors associated
with the finite-step propagation. Smaller values of either quantity indicate better
agreement between the noisy photonic simulation
and the corresponding reference dynamics.

Details of the exact polynomial-rewrite search,
decomposition into elementary photonic gates, and
the screening, validation, and independent testing
procedures are provided in Section
\ref{sec:supp-algorithm} of the SM.
Zero-noise gate verification is illustrated in
Figure \ref{fig:supp-gate-audit}.
The SM also describes the numerical implementation
of Algorithm \ref{tab:napic-algorithm} and discusses
the limitations associated with synthetic hardware
parameters and idealized measurement models.

The noisy evolution is simulated using a positive
low-rank density approximation in which small Kraus
contributions are omitted to reduce computational cost.
These omitted contributions produce a trace deficit
$\delta_{\rm tr}$. For any observable satisfying
$0\leq\hat O\leq O_{\max}\hat I$, the exact expectation
value within the finite-dimensional model lies between
the computed unnormalized value and that value plus
$O_{\max}\delta_{\rm tr}$.
This bound quantifies the numerical uncertainty
arising from omitted contributions to the noisy
evolution, but excludes finite Fock-space truncation
and statistical sampling errors. Further details
of the numerical noise propagation and uncertainty
analysis are provided in Section \ref{sec:numerical_noise} of the
SM.
\begin{table}[t]
\centering\small
\renewcommand{\arraystretch}{1.13}
\caption{Resource costs and observable errors for
two complete photonic circuits implementing
10 molecular propagation steps.
The circuits differ only in the realization of
the quartic interaction $\hat{x}_b^2\hat{x}_s^2$.
All other interactions and noise parameters
are identical. Gate counts, serial depths,
and optical latencies refer to the complete
propagation circuits, not to the differing
quartic block alone. The reported latencies
exclude resource preparation, measurement,
feedforward, and heralding overheads.}
\label{tab:water-candidates}
\setlength{\tabcolsep}{5pt}
\begin{tabular}{|ccc|}
\hline
Quantity & $Q_1=\hat x_b\hat x_s$ & $Q_\pm=(\hat x_b^2\pm\hat x_s^2)/2$\\
\hline
\hline
$J_{\rm hw}$ & $[0.000411,\,0.005227]$ & $[0.000377,\,0.004733]$\\
$J_{\rm CI}$ & $[0.000482,\,0.005347]$ & $[0.000448,\,0.004854]$\\
$N_3$ & $2100$ & $2420$\\
$N_G$ & $6250$ & $6290$\\
Serial depth & $8350$ & $8710$\\
$\tau_{\rm opt}$ ($\mu\mathrm{s}$) & $8.350$ & $8.710$\\
\hline\end{tabular}
\end{table}

The numerical benchmark includes all cubic and quartic
anharmonic interactions of the adopted water Hamiltonian,
ensuring that their combined contributions to vibrational
dynamics are retained. Although NAPIC supports alternative
photonic realizations of both cubic and quartic interactions,
we restrict the explicit implementation comparison to one
representative quartic term for simplicity and clarity.
Specifically, we examine two algebraically equivalent
realizations of the quartic coupling
$\hat{x}_b^2\hat{x}_s^2$: the single-square construction
$\hat{Q}_1=\hat{x}_b\hat{x}_s$ and the signed-square
construction
$\hat{Q}_{\pm}=(\hat{x}_b^2\pm\hat{x}_s^2)/2$.
These constructions require different ancilla-mediated
gate sequences and exhibit different sensitivities to
hardware noise. All remaining cubic and quartic
interactions are implemented identically in the compared
circuits, allowing the effect of this specific implementation
choice to be assessed within the full anharmonic molecular
dynamics.

Table \ref{tab:water-candidates} compares two exact
realizations of the quartic interaction
$\hat{x}_b^2\hat{x}_s^2$: 
$Q_1$ and 
$Q_\pm$.
The propagation protocol and hardware-noise
parameters are identical for both implementations.
Here, $J_{\rm hw}$ and $J_{\rm CI}$ denote the observable
errors relative to ideal split evolution and vibrational
CI, respectively; $N_3$ and $N_G$ count cubic-phase
resource calls and Gaussian gates. Serial depth is the
total number of sequential elementary operations,
and $\tau_{\rm opt}$ denotes their physical execution
time.
Although the selected $Q_\pm$ construction exhibits
a smaller estimated validation error, the uncertainty
intervals overlap, and the ordering is sensitive to
numerical refinement. Thus, a lower observable error
is not conclusively established. The convergence
analysis is provided in Table \ref{tab:water-stability}.
The implementation uses three molecular signal modes,
one interaction ancilla, and one injection-resource
mode. The reported optical latency excludes resource
preparation, measurement, feedforward, and heralding
overheads.

\subsection{Anharmonic vibrational dynamics of water}\begin{figure*}\centering
\includegraphics[width=0.85\textwidth]{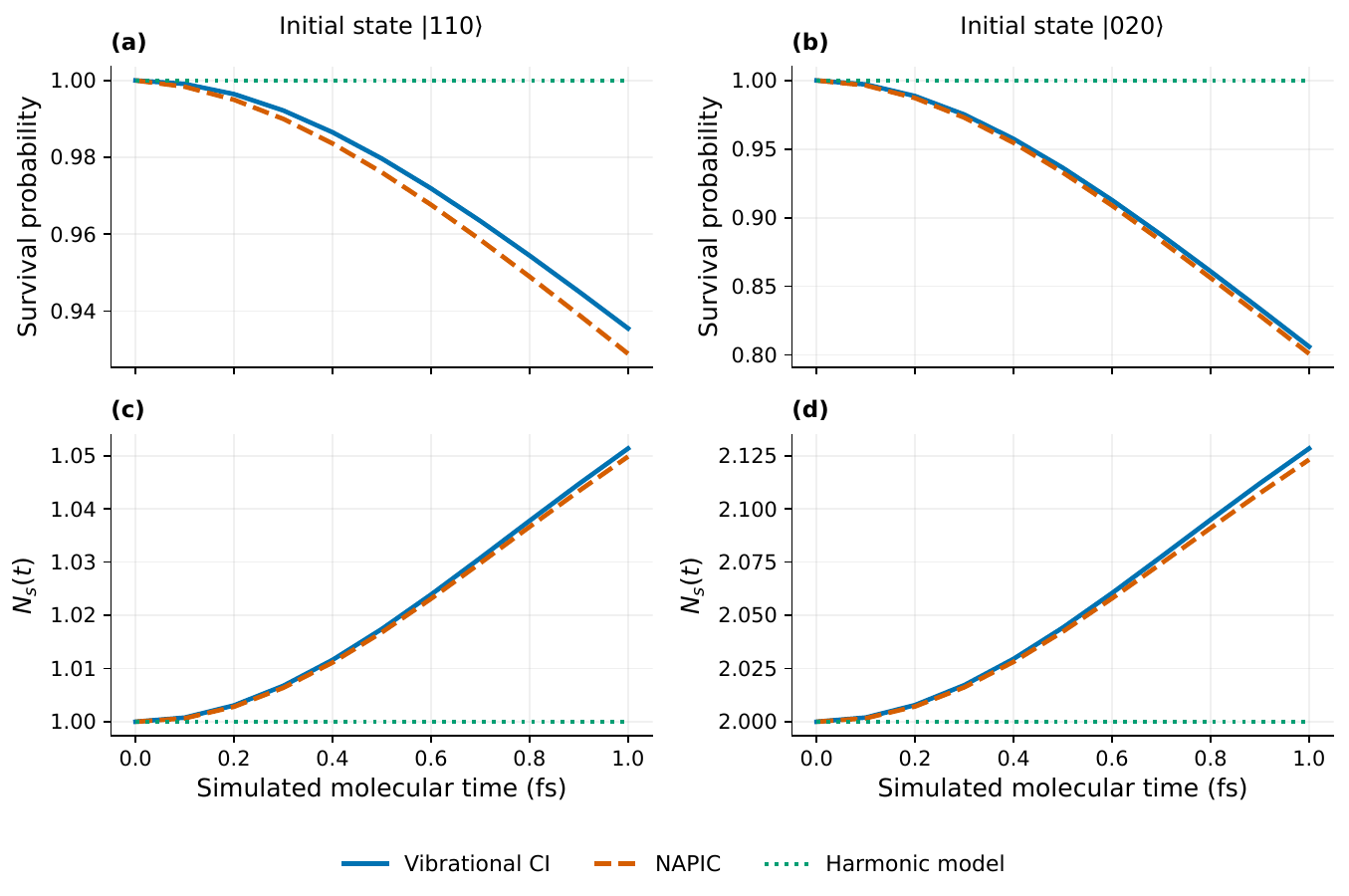}
\caption{Short-time anharmonic vibrational dynamics
of water for initial states $|110\rangle$
(a,c) and $|020\rangle$ (b,d), with mode
ordering $(b,s,a)$. Panels (a,b) show the
survival probability, while panels (c,d)
show the mean symmetric-stretch occupation.
The results compare noisy NAPIC propagation,
vibrational CI,
and the harmonic model.}
\label{fig:water-dynamics}
\end{figure*}

We examine anharmonic vibrational dynamics using two
independent initial states, $|110\rangle$ and
$|020\rangle$, representing coupled bending and
symmetric-stretching excitations and a doubly excited
symmetric-stretching mode, respectively. These states probe complementary aspects of
anharmonic dynamics: intermode coupling between
bending and symmetric stretching for $|110\rangle$,
and higher-excitation anharmonic effects in the
symmetric-stretching mode for $|020\rangle$. These states
are excluded from circuit selection. Throughout the dynamical simulations, vibrational
Fock states are labeled as $|n_bn_sn_a\rangle$,
following the mode ordering $(b,s,a)$ used in the
molecular Hamiltonian. For spectroscopic transitions,
we adopt the conventional assignment
$(v_1,v_2,v_3)$, corresponding to symmetric
stretching, bending, and asymmetric stretching,
respectively.

Figure~\ref{fig:water-dynamics}
compares the noisy photonic propagation with vibrational
CI and the harmonic model for the same molecular force
field. In the harmonic approximation, the initial Fock
states remain unchanged apart from phase evolution,
giving constant survival probabilities and vibrational
occupations. By contrast, cubic and quartic interactions
couple different vibrational configurations, producing
population redistribution and reduced survival
probabilities. The noisy photonic dynamics reproduce
these characteristic anharmonic features, with additional
deviations arising from hardware noise.

\begin{table}[t]\centering\small\renewcommand{\arraystretch}{1.2}
\caption{Comparison of noisy photonic and harmonic
vibrational dynamics against the same-Hamiltonian
vibrational CI reference on independent test states.
The numerical refinement allowance is diagnostic
rather than a rigorous error bound.}
\label{tab:water-heldout}
\setlength{\tabcolsep}{3pt}
\begin{tabular}{|cc|}
\hline
Mean absolute observable error & Value\\
\hline
\hline
Harmonic versus CI, $J_{\rm harmonic}$ & 0.029130\\
NAPIC versus CI, $J_{\rm CI}$ & $[0.001255,0.002039]$\\
Numerical refinement allowance & 0.015864\\
Total compiled error & 0.017902\\
Harmonic-compiled error difference & 0.011227\\
\hline
\end{tabular}
\end{table}

Table~\ref{tab:water-heldout} evaluates the accuracy
of noisy photonic propagation and the harmonic model
against the same-Hamiltonian vibrational CI reference
on independent test states.
The error $J_{\mathrm{harmonic}}$ quantifies the
deviation arising from neglecting cubic and quartic
anharmonic interactions, whereas $J_{\mathrm{CI}}$
measures the deviation of the noisy photonic dynamics
from the full anharmonic CI evolution.
Both quantities are evaluated using the survival
probability and mean occupations of the three
vibrational modes, thereby characterizing the
preservation of the initial states and the
redistribution of vibrational excitations.
Unlike the harmonic model, which predicts constant
populations and survival probabilities for the
considered initial states, the noisy photonic
simulation captures their time-dependent evolution
induced by anharmonic mode coupling.
The numerical refinement allowance accounts for
observed sensitivity to numerical approximations
and is included in the total compiled error. This allowance is obtained by adding the maximum reported enclosures
from the cutoff comparison on the held-out states and the optical-substep
refinement on the validation states; it is a diagnostic quantity, not a
rigorous error bound.
The harmonic-compiled error difference then
quantifies the remaining accuracy improvement
relative to the harmonic reference.
The results indicate that the noisy photonic
simulation reproduces the tested anharmonic
dynamics more accurately than the harmonic
approximation, even after including the numerical
refinement allowance.
However, this allowance does not constitute a
rigorous infinite-dimensional error bound, and
the comparison does not establish superiority
over alternative photonic implementations.
\subsection{Independent comparison of noisy photonic circuits}
\label{sec:water-paired-execution}
To independently assess the minimum-resource
(single-square) and NAPIC-selected (signed-square)
photonic implementations, we recomputed their
complete ten-step noisy propagation at the
elementary-gate level. The comparison includes both the prescribed
validation states and the independent test states
$|110\rangle$ and $|020\rangle$.
The original gate sequences and resource counts in
Table~\ref{tab:water-candidates} are retained,
without repeating circuit selection or sampling
additional hardware calibrations.

To determine whether the selected photonic implementation
reduces the molecular-observable error relative to the
minimum-resource construction, we define the paired
error difference
\begin{equation}
\Delta J_{\rm CI}
=J_{\rm CI}(Q_\pm)-J_{\rm CI}(Q_1)
\label{eq:water-paired-difference}
\end{equation}
where $J_{\rm CI}(Q)$ is the mean absolute
observable error of the noisy circuit implementing
construction $Q$, evaluated against the same
vibrational CI reference. A negative
$\Delta J_{\rm CI}$ indicates a smaller error for
the selected implementation, whereas a positive
value favors the minimum-resource construction.
To account for numerical uncertainty, each error
is represented by an interval rather than a single
estimated value. Denoting the lower and upper
error bounds of the two constructions by
$[L_1,U_1]$ and $[L_\pm,U_\pm]$, respectively,
the paired difference lies within
$[L_\pm-U_1,U_\pm-L_1]$.

\begin{table*}[t]\centering\small
\renewcommand{\arraystretch}{1.56}
\caption{Independent numerical comparison of the
minimum-resource ($Q_1$) and NAPIC-selected ($Q_\pm$)
photonic implementations under identical hardware-noise
conditions. The validation results correspond to
$|010\rangle$ and $|001\rangle$, whereas the
held-out results correspond to $|110\rangle$
and $|020\rangle$. The observable error
$J_{\rm CI}$ is evaluated relative to vibrational
CI, and $\Delta J_{\rm CI}$ denotes the difference
between the two implementations.}
\label{tab:water-independent-pair}
\setlength{\tabcolsep}{5pt}
\begin{tabular}{|cccc|}
\hline
States & Minimum-resource & NAPIC-selected & $\Delta J_{\rm CI}$\\
\hline
\hline
Validation & $[0.000153,0.000185]$ & $[0.000158,0.000192]$ & $[-0.000028,0.000039]$\\
Held-out & $[0.001470,0.002086]$ & $[0.001449,0.002142]$ & $[-0.000637,0.000672]$\\
\hline\end{tabular}\end{table*}

Table~\ref{tab:water-independent-pair} compares the
minimum-resource ($Q_1$) and NAPIC-selected ($Q_\pm$)
photonic implementations under identical noise
conditions. The validation states $|010\rangle$ and $|001\rangle$ are used for
circuit selection, whereas the held-out states
$|110\rangle$ and $|020\rangle$ provide an
independent test. The minimum-resource and NAPIC
columns report the observable errors $J_{\rm CI}$
relative to the same vibrational CI reference
for the $Q_1$ and $Q_\pm$ implementations,
respectively. The paired error difference
$\Delta J_{\rm CI}$ is defined in
Eq. \eqref{eq:water-paired-difference}.
The calculations use $d_s$ Fock levels per signal
mode, $d_a$ ancilla Fock levels, and retained
density-matrix rank $R$. For both validation and
held-out states, the intervals of $\Delta J_{\rm CI}$
include zero, indicating that neither implementation
achieves a numerically resolved reduction in
observable error. These intervals account for
omitted finite-channel contributions but exclude
Fock-space truncation effects. The held-out $J_{\rm CI}$ intervals in Tables \ref{tab:water-heldout} and 
\ref{tab:water-independent-pair} differ because
they were obtained using different values of the numerical settings
defined above, and thus correspond to different finite-dimensional
calculations.
Further details of the independent validation,
numerical refinement, and ideal-gate equivalence
checks for both photonic implementations are
provided in Section \ref{sec:supp-extended-noise} of the SM.

Additional convergence tests reveal residual
differences between the noiseless implementations
on the independent test states, despite their
exact algebraic equivalence. These differences
arise from finite-dimensional numerical
approximations rather than physical hardware noise.
The relative error ordering is also sensitive to
numerical refinement, while non-negligible
Fock-boundary populations indicate incomplete
cutoff convergence. Consequently, the present
results do not establish a reliable accuracy
advantage for either noisy implementation.
Further numerical convergence tests, including
Fock-space cutoff, density-matrix rank,
optical-substep refinement, and ideal-gate
equivalence checks, are presented in
Sections \ref{sec:Numerical_stability} and \ref{sec:supp-extended-noise} of the SM.

\subsection{Anharmonic vibrational frequencies and experimental comparison}
To estimate anharmonic vibrational transition frequencies
from the noisy photonic dynamics, we consider five
initial superposition states
\begin{equation}
|\psi_\ell\rangle=
\frac{|g\rangle+|e_\ell\rangle}{\sqrt{2}}
\end{equation}
where $|g\rangle$ and $|e_\ell\rangle$ denote the
ground and selected excited eigenstates of the
finite-basis vibrational CI Hamiltonian used in
the benchmark. Their preparation and readout
are assumed ideal.

For each transition $\ell$, we evaluate the coherence
\begin{equation}
\label{eq:coherence}
z_\ell(t)=2\langle e_\ell|
\hat{\rho}_s(t)|g\rangle
\end{equation}
where $\hat{\rho}_s(t)$ is the reduced density operator
obtained from the noisy photonic propagation.
For ideal molecular evolution
\begin{equation}
z_\ell(t)=
\exp\left[
-2\pi i c_{\rm fs}
(\tilde E_{e_\ell}-\tilde E_g)t
\right]
\end{equation}
where $\tilde E_{e_\ell}$ and $\tilde E_g$ are the
excited- and ground-state energies in
$\mathrm{cm}^{-1}$, and
$c_{\rm fs}$ is the speed of light expressed
in $\mathrm{cm\,fs}^{-1}$.
The relative phase therefore evolves at a rate
determined by the vibrational transition frequency,
following the Ramsey principle~\cite{Ramsey1950}.

For noisy evolution, we extract an effective transition
wavenumber from a linear least-squares fit to the
accumulated coherence phase. Let $t_k$ denote the
sampled molecular times and $\bar t$ their mean.
We define
$\varphi_{\ell,k}=
\unwrap\{\arg z_\ell(t_k)\}_k$,
where $\it{unwrap}$ removes artificial
$2\pi$ discontinuities by selecting a continuous
phase sequence. This procedure assumes sufficiently dense sampling
and a nonvanishing coherence amplitude.
Following Ramsey-based phase estimation
\cite{Ramsey1950,Degen2017}, we extract the
transition wavenumber by fitting
$\phi_{\ell,k}=\phi_{0,\ell}
-2\pi c_{\rm fs}\tilde{\nu}_{R,\ell}t_k$
using standard linear least squares with a
freely fitted phase offset, yielding
\begin{equation}
\begin{aligned}
\tilde\nu_{R,\ell}
&=
-\frac{
\sum_k(t_k-\bar t)\varphi_{\ell,k}
}{
2\pi c_{\rm fs}\sum_k(t_k-\bar t)^2
}\\
\Delta_{R,\ell}
&=
\tilde\nu_{R,\ell}
-\sum_{j=b,s,a}v_{\ell,j}\tilde\omega_j 
\end{aligned}
\label{eq:water-ramsey-estimator}
\end{equation}
Here, $\tilde\nu_{R,\ell}$ is the estimated
anharmonic transition wavenumber,
$v_{\ell,j}$ denotes the harmonic excitation
quantum number of mode $j$ for transition $\ell$,
and $\tilde\omega_j$ is its harmonic wavenumber.
Consequently, $\Delta_{R,\ell}$ represents
the anharmonic frequency shift relative to the
corresponding harmonic transition.

The transition estimates are obtained directly
from the propagated noisy coherences rather than
from the vibrational CI energy differences.
However, since the initial states and readout
bases are constructed using CI eigenstates,
this calculation tests the preservation of
vibrational transition frequencies under hardware
noise rather than performing independent quantum
eigenvalue estimation. Moreover, the simulated
$1\,\mathrm{fs}$ propagation provides a short-time
phase-slope estimate, not a Fourier-resolved
infrared spectrum. The five reported transitions
use signal and ancilla Fock dimensions of
$(10,16)$, retained density-matrix rank $R=4$,
and two optical substeps per elementary gate.
Additional numerical refinement and noise
tests are reported in the Supplemental Material.

\begin{table}[t]\centering\small\renewcommand{\arraystretch}{1.2}
\caption{Anharmonic vibrational transitions of water
($\mathrm{cm}^{-1}$), comparing Ramsey phase-slope
estimates, vibrational CI, and experimental
band origins~\cite{Polyansky2018}.}
\label{tab:water-main}
\setlength{\tabcolsep}{4.5pt}
\begin{tabular}{|cccccc|}\hline
$(v_1v_2v_3)$ & $\tilde\nu_R$ & $\epsilon_{\rm tr}$ & CI & Experiment & $\Delta_R$\\
\hline
\hline
$010$ & 1554.97 & 7.65 & 1555.56 & 1594.746 & -73.41\\
$100$ & 3691.14 & 6.51 & 3692.38 & 3657.053 & -130.72\\
$001$ & 3799.18 & 8.17 & 3798.75 & 3755.929 & -148.51\\
$020$ & 3081.10 & 11.86 & 3080.39 & 3151.630 & -175.65\\
$110$ & 5197.99 & 16.19 & 5197.20 & 5234.976 & -252.25\\
\hline\end{tabular}
\end{table}

\begin{figure*}[t]\centering
\includegraphics[width=0.8\textwidth]{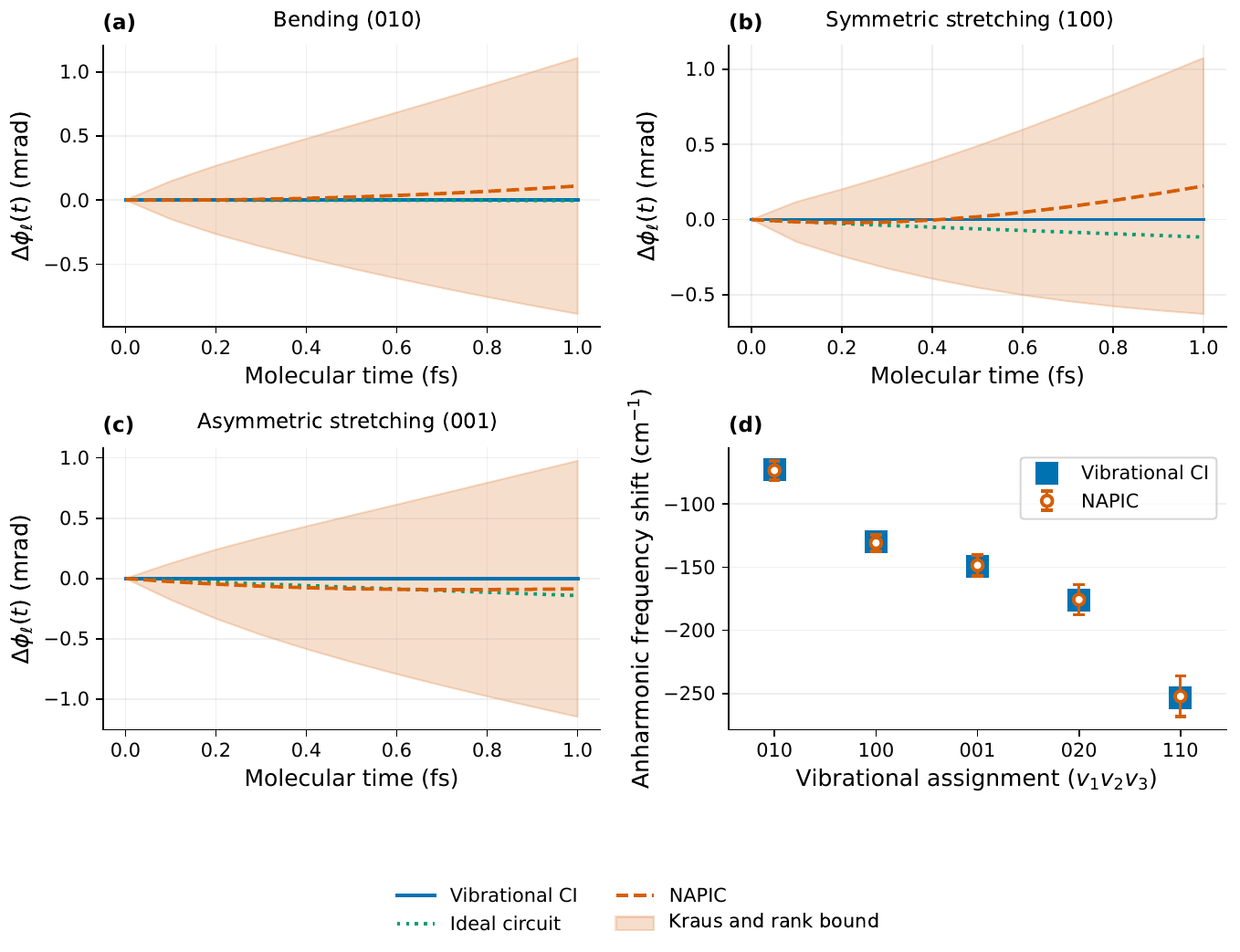}
\caption{Ramsey-based anharmonic vibrational dynamics
of water under photonic hardware noise.
Panels (a)-(c) show the phase deviations
$\Delta\phi_\ell(t)
=\phi_\ell^{\mathrm{NAPIC}}(t)
-\phi_\ell^{\mathrm{CI}}(t)$,
where $\phi_\ell^{\mathrm{NAPIC}}(t)$ is the
Ramsey coherence phase extracted from noisy NAPIC
evolution and $\phi_\ell^{\mathrm{CI}}(t)$
is the corresponding vibrational CI reference phase,
for the bending, symmetric-stretching, and
asymmetric-stretching transitions, respectively.
Panel (d) compares the anharmonic frequency shifts
obtained from noisy NAPIC Ramsey estimates
and vibrational CI for five vibrational transitions.
Shaded regions and error bars indicate numerical
uncertainties from omitted Kraus contributions
and low-rank truncation, excluding Fock-space
cutoff and statistical uncertainties.}
\label{fig:water-ramsey}
\end{figure*}

\begin{figure*}[t]\centering
\includegraphics[width=0.8\textwidth]{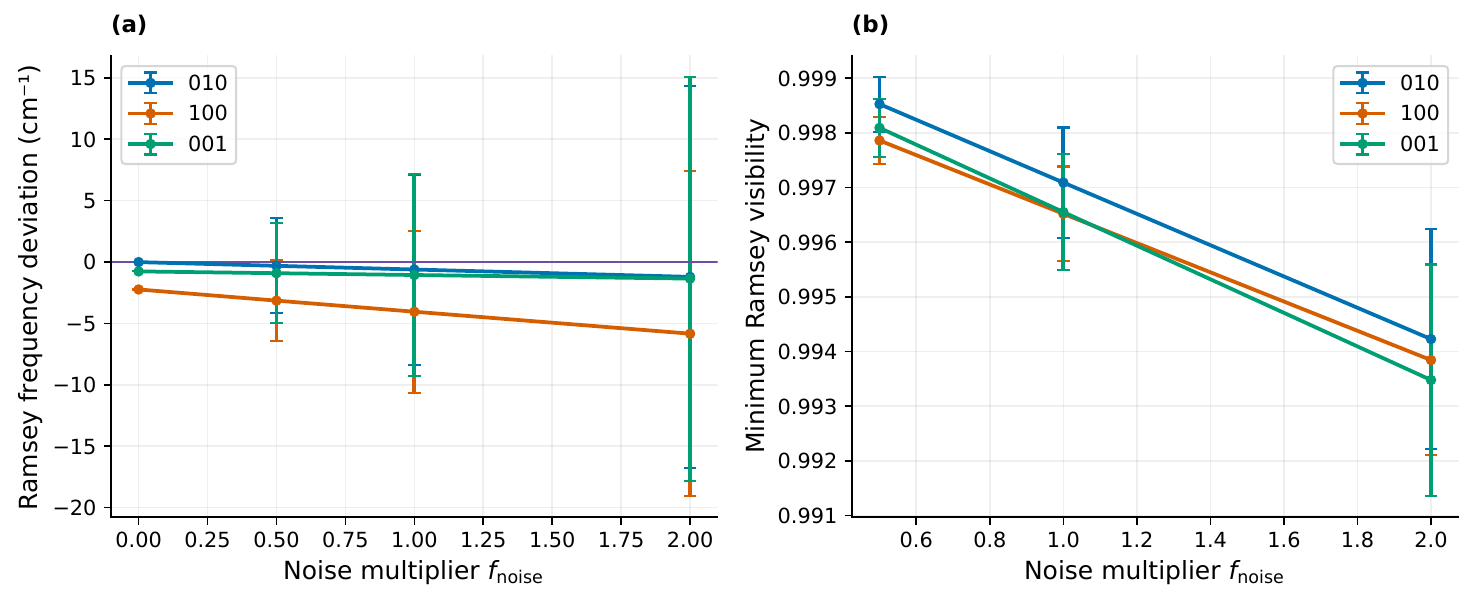}
\caption{Effect of photonic hardware noise on the
Ramsey vibrational observables of water.
(a) Ramsey frequency deviation
$\delta\tilde{\nu}_\ell
=\tilde{\nu}_{R,\ell}-\tilde{\nu}_{\mathrm{CI},\ell}$,
where $\tilde{\nu}_{R,\ell}$ and
$\tilde{\nu}_{\mathrm{CI},\ell}$ denote the
Ramsey-estimated and vibrational CI transition
wavenumbers, respectively.
(b) Minimum Ramsey visibility over the simulated
time interval.
The noise multiplier $f_{\mathrm{noise}}$ scales
the baseline hardware-noise parameters, with
$f_{\mathrm{noise}}=1$ corresponding to the
reference noise model.
The assignments $(010)$, $(100)$, and $(001)$
denote the bending, symmetric-stretching, and
asymmetric-stretching transitions, respectively.
Error bars represent finite-channel numerical
uncertainties from Kraus truncation and
low-rank compression. Panel (b) shows only the finite-noise simulations
($f_{\rm noise}=0.5,1,2$); the noiseless compiled/Trotter reference
($f_{\rm noise}=0$) is shown only in panel (a).}
\label{fig:water-noise}
\end{figure*}
Table \ref{tab:water-main} presents five anharmonic
vibrational transitions of water, comparing the
Ramsey frequency estimates obtained from noisy
photonic propagation with vibrational CI and
experimental spectroscopic references.
Here, $(v_1,v_2,v_3)$ denote the excitation
quantum numbers of the symmetric-stretching,
bending, and asymmetric-stretching modes,
respectively.
The quantity $\tilde{\nu}_{R}$ represents the
transition wavenumber extracted from the
accumulated Ramsey coherence phase, while
$\epsilon_{\rm tr}$ denotes its finite-channel
numerical uncertainty bound arising from
omitted Kraus contributions and low-rank
compression. This bound excludes Fock-space
truncation, statistical sampling, and
molecular-model uncertainties, as detailed
in Section \ref{sec:ramsey} of the SM.
The vibrational CI results provide reference
transition frequencies for the same molecular
Hamiltonian, whereas the experimental values
are anharmonic vibrational band origins of
gas-phase water measured relative to the
vibrational ground state.

All five transitions exhibit negative anharmonic
shifts $\Delta_R$ relative to their corresponding
harmonic frequencies, reflecting the influence
of cubic and quartic interactions on the
vibrational energy levels.
The stretching fundamentals exhibit larger
frequency shifts than the bending fundamental.
The bending overtone $(020)$ shows an additional
anharmonic correction beyond twice the fundamental
bending shift, while the combination transition
$(110)$ exhibits a nonadditive shift associated
with anharmonic coupling between the bending
and symmetric-stretching modes.
The agreement between Ramsey estimates and
vibrational CI is closer than their agreement
with experimental values, indicating that
the underlying molecular force field contributes
substantially to the spectroscopic discrepancies.
These results illustrate the importance of
intramode anharmonicity and intermode coupling
while assessing the preservation of molecular
transition frequencies under photonic hardware noise.

Figure \ref{fig:water-ramsey} examines how these
anharmonic transition frequencies are preserved
during noisy photonic propagation. Panels (a)-(c)
show that the accumulated phase deviations
relative to vibrational CI remain small over the
simulated time interval. Physically, these phase
deviations characterize errors in the relative
energy evolution of vibrational superposition
states, arising from hardware imperfections
and numerical propagation effects. Panel (d)
shows close agreement between the NAPIC and
vibrational CI central estimates of the anharmonic
frequency shifts. However, the finite-channel
uncertainty bounds exceed the observed differences,
so the results do not establish spectroscopic
accuracy at the sub-wavenumber level. The short
propagation window also limits these results to
phase-based transition estimates rather than
resolved infrared spectral peaks.
The differences between the calculated and
experimental transition frequencies are larger
than those between NAPIC and vibrational CI.
Because both calculations employ the same
molecular Hamiltonian, this discrepancy
primarily reflects limitations of the underlying
molecular force field rather than the photonic
gate decomposition. The benchmark therefore
separates the physical effects of molecular
anharmonicity from errors introduced by its
noisy photonic implementation. Additional
numerical convergence and uncertainty analyses
are provided in the Supplemental Material.

Figure \ref{fig:water-noise} examines the sensitivity
of the selected NAPIC circuit to hardware noise.
Panel (a) shows the Ramsey frequency deviation
relative to vibrational CI, characterizing errors
in the accumulated vibrational phase, while
panel (b) shows the minimum coherence visibility,
which characterizes the preservation of quantum
coherence between vibrational states.
To assess these effects, we keep the photonic
circuit and molecular Hamiltonian fixed while
uniformly scaling the photon-loss rates,
phase-diffusion rates, cubic-gate injection
variance, and nonlinear-strength errors
by a dimensionless factor $f_{\rm noise}$.
Here, $f_{\rm noise}=0$ corresponds to noiseless
photonic evolution, $f_{\rm noise}=1$ represents
the baseline synthetic hardware-noise parameters
listed in Table \ref{tab:full-noise-parameters},
and larger values correspond to proportionally
increased noise strengths. As the noise strength increases, the central estimates in Figure \ref{fig:water-noise} show
a gradual decrease in Ramsey visibility for all three fundamental
transitions. The largest change in the estimated transition wavenumber
occurs for the symmetric stretch, although the frequency error bars
overlap across the tested nonzero noise levels.

The noise-sensitivity calculations use
$(d_s,d_a,R)=(8,12,4)$, where $d_s$ and $d_a$
denote the retained Fock-space dimensions of
each signal mode and the interaction ancilla,
respectively, and $R$ is the retained
density-matrix rank. Further details of these
numerical parameters and their convergence
analysis are provided in Sections \ref{sec:numerical_noise} and \ref{sec:supp-extended-noise}
of the SM.
The results demonstrate how increasing
photonic hardware noise influences both
the estimated anharmonic transition frequencies
and the coherence between vibrational states,
highlighting the sensitivity of molecular
phase evolution to imperfections in the
photonic implementation.

\section{Discussion and Conclusion}
\label{sec:conclusions}
The central contribution of NAPIC is to recognize that
algebraically equivalent photonic implementations of
anharmonic molecular interactions can exhibit different
sensitivities to hardware noise. Although these
implementations generate the same ideal molecular
evolution, their intermediate optical states, ancillary
excitations, and execution sequences can differ.
Consequently, information transferred to the environment
during their execution can affect vibrational populations
and coherence differently. NAPIC exploits this freedom
by selecting photonic implementations according to
molecular-observable accuracy under hardware noise,
rather than resource requirements alone.

The water benchmark demonstrates the applicability of
this approach to anharmonic vibrational dynamics.
Including the cubic and quartic interactions produces
population redistribution and reduced survival
probabilities that are absent from the harmonic model.
The noisy photonic results reproduce these characteristic
features and show smaller observable errors relative
to vibrational CI than the harmonic approximation,
even with the prescribed numerical refinement allowance.
The Ramsey frequency estimates also reproduce the
negative anharmonic shifts of the bending and stretching
transitions, including overtone and mode-coupling effects.
Their agreement with vibrational CI indicates that the
relative vibrational phases are approximately preserved
over the simulated interval, within the reported numerical
uncertainties. Larger discrepancies with experimental
frequencies mainly reflect limitations of the adopted
molecular force field, while the short propagation
interval and numerical uncertainties limit claims
of spectroscopic precision.

The single-square and signed-square constructions illustrate how exact
realizations of the same interaction can have different resource costs
and sensitivities to hardware noise. In the present water benchmark,
however, the paired observable-error intervals for the two circuits
include zero, so their relative accuracy remains unresolved. The
finite-resolution selection of $Q_\pm$ therefore does not establish an
accuracy benefit from reduced ancilla-mediated information leakage.
Accordingly, this benchmark demonstrates the NAPIC compilation and
evaluation procedure, but does not establish an accuracy advantage
over the minimum-resource implementation.

We consider photon loss, finite-resource nonlinear-gate
noise, phase diffusion, and nonlinear-strength errors
because they capture the principal mechanisms
affecting excitation loss, coherence preservation,
and accumulated vibrational phases in the considered
photonic constructions. The water benchmark assumes ideal detection and feedforward, unit
injection acceptance, and fixed mode-dependent strength offsets.
Device-specific predictions would require measured detector responses
and calibration data for the magnitudes and correlations of control
errors.

NAPIC establishes a systematic connection between
the physical noise exposure of photonic circuits
and the preservation of anharmonic molecular
vibrational dynamics, providing a foundation for
hardware-adapted photonic quantum simulation.
Further development should incorporate experimentally
calibrated noise channels and strengthen joint
convergence checks for Fock-space cutoffs,
density-matrix rank, and numerical propagation.
More accurate molecular potential-energy surfaces
and longer simulation times would support more
detailed comparisons with experimental transition
frequencies and, with appropriate dipole observables,
infrared spectra. Applications to strongly coupled
vibrations, proton-transfer systems, and larger
molecules would further assess the effectiveness
and scalability of the framework.

\subparagraph{Acknowledgments.}
The authors thank Oskar Leimkuhler for his valuable discussions, insightful comments, and constructive suggestions that contributed to the development of this work. HN acknowledges support from the PhoQuant project, funded by the Bundesministerium für Forschung, Technologie und Raumfahrt (BMFTR).

\subparagraph{Data availability.}
The data supporting the numerical results
of this study are available from the corresponding
author upon request.

\bibliographystyle{unsrt}
\bibliography{refs}

@article{LloydBraunstein1999,
  author       = {Lloyd, S. and Braunstein, S. L.},
  title        = {Quantum Computation over Continuous Variables},
  journal      = {\href{https://doi.org/10.1103/PhysRevLett.82.1784}{\textnormal{Phys. Rev. Lett. \textbf{82}, 1784 (1999)}}}
}

@article{BraunsteinVanLoock2005,
  author       = {Braunstein, S. L. and van Loock, P.},
  title        = {Quantum information with continuous variables},
  journal      = {\href{https://doi.org/10.1103/RevModPhys.77.513}{\textnormal{Rev. Mod. Phys. \textbf{77}, 513 (2005)}}}
}

@article{Weedbrook2012,
  author       = {Weedbrook, C. and others},
  title        = {{Gaussian} quantum information},
  journal      = {\href{https://doi.org/10.1103/RevModPhys.84.621}{\textnormal{Rev. Mod. Phys. \textbf{84}, 621 (2012)}}}
}

@article{Huh2015,
  author       = {Huh, J. and others},
  title        = {{Boson} sampling for molecular vibronic spectra},
  journal      = {\href{https://doi.org/10.1038/nphoton.2015.153}{\textnormal{Nat. Photonics \textbf{9}, 615 (2015)}}}
}

@article{Sparrow2018,
  author       = {Sparrow, C. and others},
  title        = {Simulating the vibrational quantum dynamics of molecules using photonics},
  journal      = {\href{https://doi.org/10.1038/s41586-018-0152-9}{\textnormal{Nature \textbf{557}, 660 (2018)}}}
}

@article{Wang2020,
  author       = {Wang, C. S. and others},
  title        = {Efficient Multiphoton Sampling of Molecular Vibronic Spectra on a Superconducting Bosonic Processor},
  journal      = {\href{https://doi.org/10.1103/PhysRevX.10.021060}{\textnormal{Phys. Rev. X \textbf{10}, 021060 (2020)}}}
}

@article{SefiVanLoock2011,
  author       = {Sefi, S. and van Loock, P.},
  title        = {How to Decompose Arbitrary Continuous-Variable Quantum Operations},
  journal      = {\href{https://doi.org/10.1103/PhysRevLett.107.170501}{\textnormal{Phys. Rev. Lett. \textbf{107}, 170501 (2011)}}}
}

@article{Miyata2016,
  author       = {Miyata, K. and others},
  title        = {Implementation of a quantum cubic gate by an adaptive non-{Gaussian} measurement},
  journal      = {\href{https://doi.org/10.1103/PhysRevA.93.022301}{\textnormal{Phys. Rev. A \textbf{93}, 022301 (2016)}}}
}

@article{Kalajdzievski2018,
  author       = {Kalajdzievski, T. and Weedbrook, C. and Rebentrost, P.},
  title        = {Continuous-variable gate decomposition for the {Bose-Hubbard} model},
  journal      = {\href{https://doi.org/10.1103/PhysRevA.97.062311}{\textnormal{Phys. Rev. A \textbf{97}, 062311 (2018)}}}
}

@article{Killoran2019,
  author       = {Killoran, N. and others},
  title        = {{Strawberry} {Fields}: A Software Platform for Photonic Quantum Computing},
  journal      = {\href{https://doi.org/10.22331/q-2019-03-11-129}{\textnormal{Quantum \textbf{3}, 129 (2019)}}}
}

@article{Muller2020,
  author       = {M{\"u}ller, K. and Luoma, K. and Strunz, W. T.},
  title        = {Geometric phase gates in dissipative quantum dynamics},
  journal      = {\href{https://doi.org/10.1103/PhysRevA.102.032611}{\textnormal{Phys. Rev. A \textbf{102}, 032611 (2020)}}}
}

@inproceedings{Murali2019,
  author       = {Murali, P. and Baker, J. M. and Javadi-Abhari, A. and Chong, F. T. and Martonosi, M.},
  title        = {Noise-Adaptive Compiler Mappings for Noisy Intermediate-Scale Quantum Computers},
  booktitle    = {\href{https://doi.org/10.1145/3297858.3304075}{\textnormal{Proceedings of ASPLOS '19, 1015 (2019)}}}
}

@article{Budinger2024,
  author       = {Budinger, N. and Furusawa, A. and van Loock, P.},
  title        = {All-optical quantum computing using cubic phase gates},
  journal      = {\href{https://doi.org/10.1103/PhysRevResearch.6.023332}{\textnormal{Phys. Rev. Research \textbf{6}, 023332 (2024)}}}
}

@article{Malpathak2025,
  author       = {Malpathak, S. and Das Kallullathil, S. and Izmaylov, A. F.},
  title        = {Simulating Vibrational Dynamics on Bosonic Quantum Devices},
  journal      = {\href{https://doi.org/10.1021/acs.jpclett.4c03480}{\textnormal{J. Phys. Chem. Lett. \textbf{16}, 1855 (2025)}}}
}

@article{Malpathak2026,
  author       = {Malpathak{\relax}, S. and others},
  title        = {Trotter Simulation of Vibrational {Hamiltonians} on a Quantum Computer},
  journal      = {\href{https://doi.org/10.1021/acs.jctc.5c01600}{\textnormal{J. Chem. Theory Comput. \textbf{22}, 95 (2026)}}}
}

@inproceedings{Chen2025,
  author       = {Chen, Z. and others},
  title        = {{Genesis}: A Compiler for {Hamiltonian} Simulation on Hybrid {CV-DV} Quantum Computers},
  booktitle    = {\href{https://doi.org/10.1145/3695053.3731065}{\textnormal{Proceedings of the 52nd Annual International Symposium on Computer Architecture, 1583 (2025)}}}
}

@article{Nielsen2025,
  author       = {Nielsen, K. H. and others},
  title        = {Programmable nonlinear quantum photonic circuits},
  journal      = {\href{https://doi.org/10.1038/s41467-025-66205-w}{\textnormal{Nat. Commun. \textbf{16}, 11397 (2025)}}}
}

@article{Yu2026,
  author       = {Yu, S. and others},
  title        = {Extensible universal photonic quantum computing with nonlinearity},
  journal      = {\href{https://doi.org/10.1038/s41566-026-01962-8}{\textnormal{Nat. Photonics \textbf{20}, 1166 (2026)}}}
}

@article{Vener1994,
  author       = {Vener, M. V. and Scheiner, S. and Sokolov, N. D.},
  title        = {Theoretical study of hydrogen bonding and proton transfer in the ground and lowest excited singlet states of tropolone},
  journal      = {\href{https://doi.org/10.1063/1.467941}{\textnormal{J. Chem. Phys. \textbf{101}, 9755 (1994)}}}
}

@article{Murdock2010,
  author       = {Murdock, D. and Burns, L. A. and Vaccaro, P. H.},
  title        = {Vibrational specificity of proton-transfer dynamics in ground-state tropolone},
  journal      = {\href{https://doi.org/10.1039/C003140B}{\textnormal{Phys. Chem. Chem. Phys. \textbf{12}, 8285 (2010)}}}
}

@article{BowmanCarringtonMeyer2008,
  author       = {Bowman, J. M. and Carrington, T. and Meyer, H.-D.},
  title        = {Variational quantum approaches for computing vibrational energies of polyatomic molecules},
  journal      = {\href{https://doi.org/10.1080/00268970802258609}{\textnormal{Mol. Phys. \textbf{106}, 2145 (2008)}}}
}

@article{KarmakarKeshavamurthy2020,
  author       = {Karmakar, S. and Keshavamurthy, S.},
  title        = {Intramolecular vibrational energy redistribution and the quantum ergodicity transition: a phase space perspective},
  journal      = {\href{https://doi.org/10.1039/D0CP01413C}{\textnormal{Phys. Chem. Chem. Phys. \textbf{22}, 11139 (2020)}}}
}

@article{Baiz2020,
  author       = {Baiz, C. R. and others},
  title        = {Vibrational Spectroscopic Map, Vibrational Spectroscopy, and Intermolecular Interaction},
  journal      = {\href{https://doi.org/10.1021/acs.chemrev.9b00813}{\textnormal{Chem. Rev. \textbf{120}, 7152 (2020)}}}
}

@article{Schmalz2020,
  author       = {Schmalz, F. and Kopp, W. A. and Kr{\"o}ger, L. C. and Leonhard, K.},
  title        = {Correcting Rate Constants from Anharmonic Molecular Dynamics for Quantum Effects},
  journal      = {\href{https://doi.org/10.1021/acsomega.9b03383}{\textnormal{ACS Omega \textbf{5}, 2242 (2020)}}}
}

@article{Conte2023,
  author       = {Conte, R. and others},
  title        = {Anharmonicity and quantum nuclear effects in theoretical vibrational spectroscopy: a molecular tale of two cities},
  journal      = {\href{https://doi.org/10.1007/s00214-023-02993-y}{\textnormal{Theor. Chem. Acc. \textbf{142}, 53 (2023)}}}
}

@article{Christiansen2007,
  author       = {Christiansen, O.},
  title        = {Vibrational Structure Theory: New Vibrational Wave Function Methods for Calculation of Anharmonic Vibrational Energies and Vibrational Contributions to Molecular Properties},
  journal      = {\href{https://doi.org/10.1039/B618764A}{\textnormal{Phys. Chem. Chem. Phys. \textbf{9}, 2942 (2007)}}}
}

@article{MeyerWorth2003,
  author       = {Meyer, H.-D. and Worth, G. A.},
  title        = {Quantum Molecular Dynamics: Propagating Wavepackets and Density Operators Using the Multiconfiguration Time-Dependent {Hartree} Method},
  journal      = {\href{https://doi.org/10.1007/s00214-003-0439-1}{\textnormal{Theor. Chem. Acc. \textbf{109}, 251 (2003)}}}
}

@article{Beck2000,
  author       = {Beck, M. H. and J{\"a}ckle, A. and Worth, G. A. and Meyer, H.-D.},
  title        = {The Multiconfiguration Time-Dependent {Hartree} ({MCTDH}) Method: A Highly Efficient Algorithm for Propagating Wavepackets},
  journal      = {\href{https://doi.org/10.1016/S0370-1573(99)00047-2}{\textnormal{Phys. Rep. \textbf{324}, 1 (2000)}}}
}

@article{Meyer2012,
  author       = {Meyer, H.-D.},
  title        = {Studying Molecular Quantum Dynamics with the Multiconfiguration Time-Dependent {Hartree} Method},
  journal      = {\href{https://doi.org/10.1002/wcms.87}{\textnormal{WIREs Comput. Mol. Sci. \textbf{2}, 351 (2012)}}}
}

@article{UzerMiller1991,
  author       = {Uzer, T. and Miller, W. H.},
  title        = {Theories of Intramolecular Vibrational Energy Transfer},
  journal      = {\href{https://doi.org/10.1016/0370-1573(91)90140-H}{\textnormal{Phys. Rep. \textbf{199}, 73 (1991)}}}
}

@article{Kastner2014,
  author       = {K{\"a}stner, J.},
  title        = {Theory and Simulation of Atom Tunneling in Chemical Reactions},
  journal      = {\href{https://doi.org/10.1002/wcms.1165}{\textnormal{WIREs Comput. Mol. Sci. \textbf{4}, 158 (2014)}}}
}

@article{Eickmann2026,
  author       = {Eickmann, J.-L. and others},
  title        = {Bridging Chemistry and {Gaussian} {Boson} Sampling: A Photonic Hierarchy of Approximations for Molecular Vibronic Spectra},
  journal      = {\href{https://doi.org/10.1038/s41534-026-01250-x} {\textnormal{npj Quantum Inf. \textbf{12}, 89 (2026)}}}
}

@article{SefiVaibhavVanLoock2013,
  author       = {Sefi, S. and Vaibhav, V. and van Loock, P.},
  title        = {Measurement-Induced Optical {Kerr} Interaction},
  journal      = {\href{https://doi.org/10.1103/PhysRevA.88.012303} {\textnormal{Phys. Rev. A \textbf{88}, 012303 (2013)}}}
}

@article{Lindblad1976,
  author       = {Lindblad, G.},
  title        = {On the Generators of Quantum Dynamical Semigroups},
  journal      = {\href{https://doi.org/10.1007/BF01608499} {\textnormal{Commun. Math. Phys. \textbf{48}, 119 (1976)}}}
}

@article{Gottesman2001,
  author       = {Gottesman, D. and Kitaev, A. and Preskill, J.},
  title        = {Encoding a Qubit in an Oscillator},
  journal      = {\href{https://doi.org/10.1103/PhysRevA.64.012310} {\textnormal{Phys. Rev. A \textbf{64}, 012310 (2001)}}}
}

@article{Watrous2009,
  author       = {Watrous, J.},
  title        = {Semidefinite Programs for Completely Bounded Norms},
  journal      = {\href{https://doi.org/10.4086/toc.2009.v005a011} {\textnormal{Theory Comput. \textbf{5}, 217 (2009)}}}
}

@article{Gorini1976,
  author       = {Gorini, V. and Kossakowski, A. and Sudarshan, E. C. G.},
  title        = {Completely Positive Dynamical Semigroups of {$N$}-Level Systems},
  journal      = {\href{https://doi.org/10.1063/1.522979} {\textnormal{J. Math. Phys. \textbf{17}, 821 (1976)}}}
}

@article{Ivan2011,
  author       = {Ivan, J. S. and Sabapathy, K. K. and Simon, R.},
  title        = {Operator-Sum Representation for Bosonic {Gaussian} Channels},
  journal      = {\href{https://doi.org/10.1103/PhysRevA.84.042311} {\textnormal{Phys. Rev. A \textbf{84}, 042311 (2011)}}}
}

@article{Naeij2025,
  author       = {Naeij, H. R.},
  title        = {Open Quantum System Approaches to Superconducting Qubits},
  journal      = {\href{https://doi.org/10.1007/s11128-025-04838-y} {\textnormal{Quantum Inf. Process. \textbf{24}, 220 (2025)}}}
}

@book{Walls2008,
  author       = {Walls, D. F. and Milburn, G. J.},
  title        = {Quantum Optics},
  publisher    = {\href{https://doi.org/10.1007/978-3-540-28574-8}{\textnormal{Springer, 2008}}}
}

@book{Breuer2007,
  author       = {Breuer, H.-P. and Petruccione, F.},
  title        = {The Theory of Open Quantum Systems},
  publisher    = {\href{https://doi.org/10.1093/acprof:oso/9780199213900.001.0001}{\textnormal{Oxford University Press, 2007}}}
}

@book{NielsenChuang2010,
  author       = {Nielsen, M. A. and Chuang, I. L.},
  title        = {Quantum Computation and Quantum Information},
  publisher    = {\href{https://doi.org/10.1017/CBO9780511976667}{\textnormal{Cambridge University Press, 2010}}}
}

@article{Lemons2022,
  author       = {Lemons, S. and Linares L{\'o}pez, C. and Holte, R. C. and Ruml, W.},
  title        = {Beam Search: Faster and Monotonic},
  journal      = {\href{https://doi.org/10.1609/icaps.v32i1.19805} {\textnormal{Proc. Int. Conf. Autom. Plan. Sched. \textbf{32}, 222 (2022)}}}
}

@article{GlassermanYao1992,
  author       = {Glasserman, P. and Yao, D. D.},
  title        = {Some Guidelines and Guarantees for Common Random Numbers},
  journal      = {\href{https://doi.org/10.1287/mnsc.38.6.884} {\textnormal{Manage. Sci. \textbf{38}, 884 (1992)}}}
}

@article{Hoeffding1963,
  author       = {Hoeffding, W.},
  title        = {Probability Inequalities for Sums of Bounded Random Variables},
  journal      = {\href{https://doi.org/10.1080/01621459.1963.10500830} {\textnormal{J. Am. Stat. Assoc. \textbf{58}, 13 (1963)}}}
}

@article{Massart1990,
  author       = {Massart, P.},
  title        = {The Tight Constant in the {Dvoretzky--Kiefer--Wolfowitz} Inequality},
  journal      = {\href{https://doi.org/10.1214/aop/1176990746} {\textnormal{Ann. Probab. \textbf{18}, 1269 (1990)}}}
}

@article{Light1985,
  author       = {Light, J. C. and Hamilton, I. P. and Lill, J. V.},
  title        = {Generalized discrete variable approximation in quantum mechanics},
  journal      = {\href{https://doi.org/10.1063/1.448462}{\textnormal{J. Chem. Phys. \textbf{82}, 1400 (1985)}}}
}

@article{Meyer1990,
  author       = {Meyer, H.-D. and Manthe, U. and Cederbaum, L. S.},
  title        = {The multi-configurational time-dependent {Hartree} approach},
  journal      = {\href{https://doi.org/10.1016/0009-2614(90)87014-I}{\textnormal{Chem. Phys. Lett. \textbf{165}, 73 (1990)}}}
}

@article{Kahn2010,
  author       = {Kahn, K. and Kirtman, B. and Noga, J. and Ten-no, S.},
  title        = {Anharmonic vibrational analysis of water with traditional and explicitly correlated coupled cluster methods},
  journal      = {\href{https://doi.org/10.1063/1.3464837}{\textnormal{J. Chem. Phys. \textbf{133}, 074106 (2010)}}}
}

@article{McArdle2019,
  author       = {McArdle, S. and Mayorov, A. and Shan, X. and Benjamin, S. and Yuan, X.},
  title        = {Digital quantum simulation of molecular vibrations},
  journal      = {\href{https://doi.org/10.1039/C9SC01313J}{\textnormal{Chem. Sci. \textbf{10}, 5725 (2019)}}}
}

@article{Polyansky2018,
  author       = {Polyansky, O. L. and Kyuberis, A. A. and Zobov, N. F. and Tennyson, J. and Yurchenko, S. N. and Lodi, L.},
  title        = {{ExoMol} molecular line lists {XXX}: A complete high-accuracy line list for water},
  journal      = {\href{https://doi.org/10.1093/mnras/sty1877}{\textnormal{Mon. Not. R. Astron. Soc. \textbf{480}, 2597 (2018)}}}
}

@article{Ramsey1950,
  author       = {Ramsey, N. F.},
  title        = {A Molecular Beam Resonance Method with Separated Oscillating Fields},
  journal      = {\href{https://doi.org/10.1103/PhysRev.78.695}{\textnormal{Phys. Rev. \textbf{78}, 695 (1950)}}}
}

@article{Erba2019,
  author       = {Erba, A. and Maul, J. and Ferrabone, M. and Dovesi, R. and R{\'e}rat, M. and Carbonni{\`e}re, P.},
  title        = {Anharmonic Vibrational States of Solids from {DFT} Calculations. {Part II}: Implementation of the {VSCF} and {VCI} Methods},
  journal      = {\href{https://doi.org/10.1021/acs.jctc.9b00294}{\textnormal{J. Chem. Theory Comput. \textbf{15}, 3766 (2019)}}}
}

@article{Kalajdzievski2019,
  author       = {Kalajdzievski, T. and Arrazola, J. M.},
  title        = {Exact gate decompositions for photonic quantum computing},
  journal      = {\href{https://doi.org/10.1103/PhysRevA.99.022341}{\textnormal{Phys. Rev. A \textbf{99}, 022341 (2019)}}}
}

@article{Degen2017,
  author       = {Degen, C. and Reinhard, F. and Cappellaro, P.},
  title        = {Quantum sensing},
  journal      = {\href{https://doi.org/10.1103/RevModPhys.89.035002} {\textnormal{Rev. Mod. Phys. \textbf{89}, 035002 (2017)}}}
}

@article{Rudolph2025Energy,
  author  = {Rudolph, D. and Motamedi, A.
             and Sambrani, D. and Naeij, H. R.
             and Chabaud, U. and Gharibian, S.
             and Mehraban, S.},
  title   = {Energy, Bosons and Computational Complexity},
  journal = {\href{https://arxiv.org/abs/2510.08545}
             {\textnormal{arXiv:2510.08545 (2025)}}}
}

@article{Naeij2026Tomography,
  author  = {Naeij, H. R.},
  title   = {Tomographic reconstruction of non-Markovian
             {G}aussian noise in continuous-variable
             photonic systems},
  journal = {\href{https://arxiv.org/abs/2611.22693}
             {\textnormal{arXiv:2611.22693 (2026)}}}
}

@article{Carlesso2021,
  author  = {Carlesso, M. and Naeij, H. R.
             and Bassi, A.},
  title   = {Perturbative algorithm for rotational decoherence},
  journal = {\href{https://doi.org/10.1103/PhysRevA.103.032220}
             {\textnormal{Phys. Rev. A \textbf{103}, 032220 (2021)}}}
}

\clearpage
\onecolumngrid
% Supplemental numbering
\setcounter{section}{0}
\setcounter{equation}{0}
\setcounter{figure}{0}
\setcounter{table}{0}
\renewcommand{\thesection}{S\arabic{section}}
\renewcommand{\theequation}{S\arabic{equation}}
\renewcommand{\thefigure}{S\arabic{figure}}
\renewcommand{\thetable}{S\arabic{table}}

\renewcommand{\theHsection}{SM.\arabic{section}}
\renewcommand{\theHequation}{SM.\arabic{equation}}
\renewcommand{\theHfigure}{SM.\arabic{figure}}
\renewcommand{\theHtable}{SM.\arabic{table}}

\begin{center}
{\Large\bfseries Supplemental Material}
\phantomsection
\label{sec:Supplemet}
\end{center}
\vspace{1em}
\section{Molecular force constants and photonic encoding}
The following details support the numerical water
benchmark and its photonic implementation.
The molecular force constants are taken from \cite{McArdle2019}. Other studies employing
refined water force fields, vibrational
self-consistent field (VSCF), and vibrational CI  methods provide
additional computational references, although
they do not use the identical molecular Hamiltonian
considered here \cite{Kahn2010,Erba2019}.

The coefficients in Table \ref{tab:water-coeff} are
obtained from the mass-weighted normal-coordinate
force field of \cite{McArdle2019}, with each
distinct monomial included once. To express the
Hamiltonian in dimensionless optical quadratures,
we transform the source coordinates $Q_j$ according to
$x_j=\sqrt{\omega_j^{\rm au}}\,Q_j$, where
$\omega_j^{\rm au}=\sqrt{2k_{jj}}$ and $k_{jj}$
is the quadratic force constant in atomic units.
The coefficients $g_{\boldsymbol{\alpha}}$
appearing in Eq. \eqref{eq:water-potential} are obtained from the
molecular force constants $k_{\boldsymbol{\alpha}}$
through the following coordinate and unit conversion
\begin{equation}
g_{\boldsymbol{\alpha}}
=219474.6313632\,
k_{\boldsymbol{\alpha}}
\prod_j
(\omega_j^{\rm au})^{-\alpha_j/2}
\label{eq:supp-force-conversion}
\end{equation}
where $\boldsymbol{\alpha}=(\alpha_b,\alpha_s,\alpha_a)$
specifies the powers of the three vibrational coordinates. The numerical factor converts
energies from hartree (atomic units of energy) to wavenumber $\mathrm{cm}^{-1}$.
Therefore, Eq. \eqref{eq:supp-force-conversion} converts
the molecular force constants of
\cite{McArdle2019} into the dimensionless
optical-quadrature representation, with energies
expressed in $\mathrm{cm}^{-1}$.
In the tensor convention of Section \ref{sec:molecular}, the
corresponding force-constant tensor elements are
$V^{(r)}_{i_1\cdots i_r}
=g_{\boldsymbol{\alpha}}\prod_j\alpha_j!$, where $r=\sum_j\alpha_j$ is the polynomial degree.
No additional factor of $r!$ is required because
each distinct monomial is counted once.
Force constants not specified in
 \cite{McArdle2019}, including the
symmetry-allowed $x_b^3x_s$ term, are set to zero
in the adopted molecular model.

For the same water Hamiltonian used in the photonic
simulation, the vibrational CI reference is obtained
by diagonalizing the Hamiltonian in a truncated
harmonic-oscillator basis, with operators constructed
in a larger basis before projection. Here, $d$ denotes
the number of Fock states retained per vibrational mode,
$|n_j\rangle$ with $n_j=0,\ldots,d-1$.
Increasing $d$ from 12 to 16 changes the three
fundamental transition frequencies by less than
$1.1\times10^{-5}\,\mathrm{cm}^{-1}$.
This demonstrates stability over the tested basis
sizes for the local model; it does not establish
convergence to a globally bound spectrum of the
unrestricted polynomial Hamiltonian.

\begin{table}[htbp]\centering\renewcommand{\arraystretch}{1.12}
\caption{Anharmonic monomial coefficients in
$\mathrm{cm}^{-1}$ obtained from 
\cite{McArdle2019} using the coordinate
conversion in Eq. \eqref{eq:supp-force-conversion}.}
\label{tab:water-coeff}
\setlength{\tabcolsep}{10pt}
\renewcommand{\arraystretch}{1.3}
\begin{tabular}{|cc|cc|}
\hline
\multicolumn{2}{|c|}{Cubic sector} & \multicolumn{2}{c|}{Quartic sector}\\
$\boldsymbol\alpha$ & $g_{\boldsymbol\alpha}$ & $\boldsymbol\alpha$ & $g_{\boldsymbol\alpha}$\\
\hline
\hline
300 & 41.770767 & 400 & -1.848949\\
210 & 156.574075 & 220 & -76.354309\\
120 & -38.984036 & 130 & 10.617651\\
030 & -298.504985 & 040 & 31.358782\\
102 & -129.677465 & 202 & -91.278451\\
012 & -891.969153 & 112 & 60.497846\\
 &  & 022 & 188.657162\\
 &  & 004 & 31.350427\\
\hline
\end{tabular}
\end{table}

\section{Numerical Implementation of the Compiler}
\label{sec:supp-algorithm}
We keep the molecular Hamiltonian, interaction-block
partition, symmetric kinetic-potential splitting,
initial states, and synthetic hardware parameters
fixed across all circuit implementations.
The molecular dynamics is simulated over
$n_t=10$ propagation steps of
$\Delta t=0.1\,\mathrm{fs}$, corresponding to
$t_f=1\,\mathrm{fs}$.
For the Hamiltonian expressed in wavenumber units,
the time-evolution operator is
$U(t)=\exp[-2\pi i c_{\mathrm{fs}}\tilde H t]$,
where $c_{\mathrm{fs}}=2.99792458\times10^{-5}
\,\mathrm{cm\,fs}^{-1}$ is the speed of light.
The cubic and quartic interactions are implemented
using exact polynomial decompositions, Gaussian
transformations, cubic-phase resources, and an explicit
interaction ancilla \cite{Kalajdzievski2019}.
These decompositions preserve the target molecular
Hamiltonian while allowing different physical
realizations.

For each nonzero cubic or quartic interaction block,
alternative exact decompositions are generated using
polarization identities and signed-square constructions
over a finite parameter grid. Their algebraic equivalence
is verified symbolically before translation into elementary
Gaussian and cubic-phase operations. Quartic interactions
are implemented through explicit ancilla-mediated gate
sequences. Zero-noise calculations are used to assess
the accuracy of these constructions in truncated Fock
spaces, and candidates failing the prescribed numerical
tolerances are excluded.

The resulting implementations are evaluated using
local probe states, with uncertainty-aware Pareto
pruning retaining candidates for which numerical
dominance cannot be established. A resource-constrained
beam search combines the surviving implementations
into complete photonic circuits. These circuits are
evaluated on validation states, and the selected
implementation is subsequently tested on independent
initial states. All comparisons use the same molecular
Hamiltonian, propagation protocol, hardware-noise
parameters, and resource constraints. The search is
heuristic and does not guarantee global optimality.
The numerical assessment uses molecular-observable
errors under fixed synthetic noise parameters.
The broader fidelity and calibration-quantile
criteria specified in Algorithm \ref{tab:napic-algorithm}
are not independently validated in this benchmark.
The reported results therefore assess the implemented
circuit-selection procedure within this specified
noise model.
The screening states are $|0,0,0\rangle$ and
$|1,0,0\rangle$, while $|0,1,0\rangle$ and
$|0,0,1\rangle$ are used for circuit validation.
Independent dynamical tests are performed on
$|110\rangle$ and $|020\rangle$.
The Fock-state ordering is $(b,s,a)$, whereas
spectroscopic assignments follow
$(v_1v_2v_3)=(n_s n_b n_a)$.
The independent test states are excluded from
circuit selection.

The simulations include photon loss in the signal
modes and interaction ancilla, phase diffusion,
finite-resource cubic-gate noise, and fixed
mode-dependent nonlinear-strength errors.
The interaction ancilla is explicitly propagated
through the conditional couplings, whereas
measurement-induced cubic-gate imperfections are
represented by effective noise channels
~\cite{Miyata2016,Muller2020}.
The assumed noise parameters and elementary-operation
duration are summarized in
Table \ref{tab:full-noise-parameters}.
These parameters describe a synthetic hardware model
rather than experimentally calibrated device noise.
Detection and feedforward are idealized, and
all gate injections are assumed successful.

For the numerical benchmark, the enforced resource caps are
$N_3\le3060$, $\tau_{\mathrm{opt}}\le20\,\mu\mathrm{s}$,
$\max_g\bar n_{\mathrm{res},g}\le10^{12}$, and
$\gamma_{\max}\le1$. The compared circuits use one interaction ancilla
and no native direct nonlinear operations; their $N_3$ and
$\tau_{\mathrm{opt}}$ values are reported in Table \ref{tab:water-candidates}, and
$p_{\mathrm{acc}}=1$ is specified in Table \ref{tab:full-noise-parameters}. The benchmark does not
separately evaluate or constrain $\zeta_{\max}$ or $N_{\mathrm{meas}}$,
and it does not impose a total resource-photon budget. Thus, the
numerical benchmark enforces only a subset of the general resource
constraints in Eqs.\eqref{eq:resourcevector}-\eqref{eq:budgetvector}. These are prescribed numerical criteria for
a synthetic model, not experimentally established hardware limits.
\begin{table*}[t]\centering\renewcommand{\arraystretch}{1.12}
\caption{Synthetic hardware-noise parameters used in the numerical
benchmarks. The signal and ancilla photon-loss rates
$\kappa_s$ and $\kappa_a$, and the phase-diffusion rate
$\gamma_\phi$, are expressed in $\mathrm{ns}^{-1}$.
The elementary optical-operation duration $\tau_0$ is
expressed in ns. The added quadrature-noise variance
$\sigma_{\mathrm{add}}^2$, relative cubic-strength
calibration errors $\epsilon_j$, detection efficiency $\eta_{\rm det}$,
and acceptance probability $p_{\rm acc}$ are dimensionless.}
\label{tab:full-noise-parameters}
\setlength{\tabcolsep}{10pt}
\renewcommand{\arraystretch}{1.4}
\begin{tabular}{|cc|}
\hline
Parameter & Value\\
\hline
\hline
$\kappa_s$ & $2.0\times10^{-7}$\\
$\kappa_a$ & $4.0\times10^{-7}$\\
$\gamma_\phi$ & $1.0\times10^{-7}$\\
$\sigma_{\rm add}^2$ & $2.0\times10^{-6}$\\
$\tau_0$ & 1 \\
$(\epsilon_b,\epsilon_s,\epsilon_a,\epsilon_{\rm anc})$ & $(0.001,-0.0015,0.0007,0.0012)$\\
$\eta_{\rm det}$ / $p_{\rm acc}$ & $1\;/\;1$\\
\hline
\end{tabular}
\end{table*}

\section{Numerical noise propagation and uncertainty analysis}
\label{sec:numerical_noise}
This section provides the numerical details underlying
the noisy photonic simulations presented in the main
text. The hardware-noise models introduced in
Section \ref{sec:noise} describe photon loss, phase diffusion,
finite-resource cubic-gate imperfections, and optical
control errors. Following the evaluation procedure
of Section \ref{sec:noise-aware-evaluation}, these noise mechanisms are incorporated
into the elementary optical operations and propagated
through the complete photonic circuits.
The resulting molecular-observable errors and
resource requirements are examined in the water
benchmark of Section \ref{sec:bench}.
Here, we describe the numerical treatment of these
noise channels, the nonlinear resource requirements,
and the estimation of numerical uncertainties.
Particular attention is given to distinguishing
errors arising from the physical noise model from
those introduced by finite Fock-space truncation,
Kraus-operator approximations, and numerical
propagation. These distinctions are essential for
assessing the reliability of the circuit comparisons.

For the measurement-induced cubic-phase gate
introduced in Section \ref{sec:noise}, the resource-state variance
is related to the added momentum-noise variance by
$V_{\rm res}=1/(4\sigma_{\rm add}^2)$.
The corresponding mean photon occupation of the
non-Gaussian resource state is given in Eq. \eqref {eq:mean_number} as
\begin{equation}
\langle\hat n_{\rm res}\rangle=\tfrac12\left(V_{\rm res}+\frac1{4V_{\rm res}}+27\gamma^2V_{\rm res}^2-1\right)
\end{equation}
where $\gamma$ denotes the cubic-phase strength of
the non-Gaussian resource state. The mean photon occupation
$\langle\hat n_{\rm res}\rangle$ quantifies the resource
requirements of the measurement-induced cubic-phase gate.
The solver represents the joint density operator
as $\hat{\rho}_{\rm num}=F_{\rm num}F_{\rm num}^\dagger$ where $F_{\rm num}$ is a numerical matrix whose
columns represent weighted state vectors, providing
a positive semidefinite low-rank representation
of the density operator.
The noisy evolution is evaluated through Kraus-operator
contributions, followed by low-rank compression
without renormalization. For the photon-loss channel,
the retained Kraus operators are \cite{Weedbrook2012}
\begin{equation}
K_0=\eta^{\hat n/2},\qquad
K_1=\sqrt{1-\eta}\,\eta^{\hat n/2}\hat a,
\qquad
\eta=e^{-\kappa\Delta s}
\label{eq:supp-loss-kraus}
\end{equation}
where $\hat n=\hat a^\dagger\hat a$ is the photon-number
operator, $\eta$ denotes the photon transmissivity, $\kappa$ is the photon-loss rate, and
$\Delta s$ denotes the physical optical time interval. The operators $K_0$ and $K_1$ describe zero-
and one-photon loss, respectively.
The complete loss channel satisfies
$\sum_{\ell=0}^{\infty}K_\ell^\dagger K_\ell
=\hat I$.
The omitted higher-order Kraus operators describe
multiple photon-loss events within the interval
and contribute to the numerical trace deficit.

For a Gaussian noise channel
generated by a Hermitian operator $\hat A$,
with fluctuation variance $u_{\rm ch}\geq 0$,
the first two Kraus operators are \cite{Weedbrook2012}
\begin{equation}
M_0=e^{-u_{\rm ch}\hat A^2/2},\qquad
M_1=\sqrt{u_{\rm ch}}\,\hat A
e^{-u_{\rm ch}\hat A^2/2}
\label{eq:supp-dephasing-kraus}
\end{equation}
Here, $\hat A=\hat n$ describes phase diffusion,
with $u_{\rm ch}$ determined by the integrated
phase-diffusion rate, whereas $\hat A=\hat X$
describes the random momentum displacements
introduced by finite-resource cubic gates, with
$u_{\rm ch}=\sigma_{\rm add}^2$.

In the numerical propagation, the loss and phase-diffusion channels
are interleaved with each elementary gate using a symmetric split-step
approximation to Eq. \eqref{noise:dissipator}. An operation of duration $\tau_0$, as
specified in Table \ref{tab:full-noise-parameters}, is divided into $s$ substeps of duration
$\delta t=\tau_0/s$. In each substep, we apply the retained
loss and phase-diffusion Kraus maps for $\delta t/2$, the corresponding
fractional ideal gate, and then the same dissipative maps for
$\delta t/2$. For each half-step, loss is applied before phase
diffusion on each signal mode and the interaction ancilla. The
finite-resource injection channel is applied after each cubic-phase
gate.

The complete channel includes higher-order Kraus
operators. Omitting these contributions and
discarding positive components during low-rank
compression produces a trace deficit
$\delta_{\rm tr}=1-\mathrm{Tr}
(F_{\rm num}F_{\rm num}^{\dagger})$.
Because the omitted contributions are positive
semidefinite, the expectation value of any
observable satisfying
$0\leq\hat O\leq O_{\max}\hat I$
obeys, in exact arithmetic
\begin{equation}
\begin{aligned}
\mathrm{Tr}(\hat O F_{\rm num}F_{\rm num}^{\dagger})
\leq \langle\hat O\rangle_{\rm full}
\leq
\mathrm{Tr}(\hat O F_{\rm num}F_{\rm num}^{\dagger})
+O_{\max}\delta_{\rm tr}
\end{aligned}
\label{eq:trace-enclosure}
\end{equation}
where $\langle\hat O\rangle_{\rm full}$
denotes the expectation value obtained from the
complete noisy channel within the same finite
Fock-space representation.
These bounds quantify the numerical uncertainty
associated with omitted Kraus contributions and
low-rank compression, rather than statistical
measurement uncertainty. The normalized
approximate expectation values also lie within
these bounds when the retained trace is nonzero.
Fock-space cutoff and optical-integration
sensitivities are examined separately through
numerical refinement tests, although complete
cutoff convergence remains unresolved.
These errors, together with floating-point
roundoff errors, are not bounded by
$\delta_{\rm tr}$.

For full-circuit evaluation, we calculate the mean
absolute observable error
\begin{equation}
J=\frac{1}{4N_pN_t}
\sum_{p=1}^{N_p}\sum_{k=1}^{N_t}
\sum_{\ell=1}^{4}
\left|
O_{\ell,p}^{\rm noisy}(t_k)
-O_{\ell,p}^{\rm ref}(t_k)
\right|
\end{equation}
where $N_p$ is the number of initial states,
$N_t$ is the number of nonzero propagation times,
and $O_\ell\in\{S,N_b,N_s,N_a\}$ denotes the
survival probability or mean vibrational occupation.
For $J_{\rm hw}$, the reference is the noise-free
symmetric split evolution, whereas $J_{\rm CI}$
uses vibrational CI for the same molecular Hamiltonian.
Applying Eq.~\eqref{eq:trace-enclosure}
to the individual observable errors provides
the finite-channel uncertainty intervals for $J$.
In contrast, local observable-based screening
normalizes each mode occupation by $d-1$,
where $d$ is the retained Fock dimension per mode. The resulting full-circuit validation errors,
$J_{\rm hw}$ and $J_{\rm CI}$, together with
the corresponding photonic resource requirements,
are reported in Table \ref{tab:water-candidates} of the main text. 
For the validation states, the harmonic-model
error relative to vibrational CI is
$J_{\rm harmonic}=0.017244$.
The maximum numerical trace deficits are
$\delta_{\rm tr}=0.001350$ and $0.001222$
for the $Q_1$ and $Q_\pm$ implementations,
respectively. For the independent test states,
the selected implementation gives a maximum
trace deficit of $0.000313$.
These quantities characterize the numerical
approximations used in the noisy simulations.
The corresponding held-out harmonic comparison
is reported in Table \ref{tab:water-heldout} of the main text.

The convergence of the symmetric molecular splitting
is examined by decreasing the propagation step
from $\Delta t=0.1$ to $0.05$ and $0.025\,\mathrm{fs}$.
The corresponding maximum observable errors relative
to vibrational CI are $9.804\times10^{-4}$,
$2.439\times10^{-4}$, and $6.092\times10^{-5}$,
respectively, at $d=12$.
Their approximately fourfold decrease is consistent
with second-order convergence. This test concerns
the molecular splitting error; optical-integration
accuracy and hardware-noise effects are evaluated
separately.
\begin{figure}[htbp]\centering\includegraphics[width=.7\linewidth]{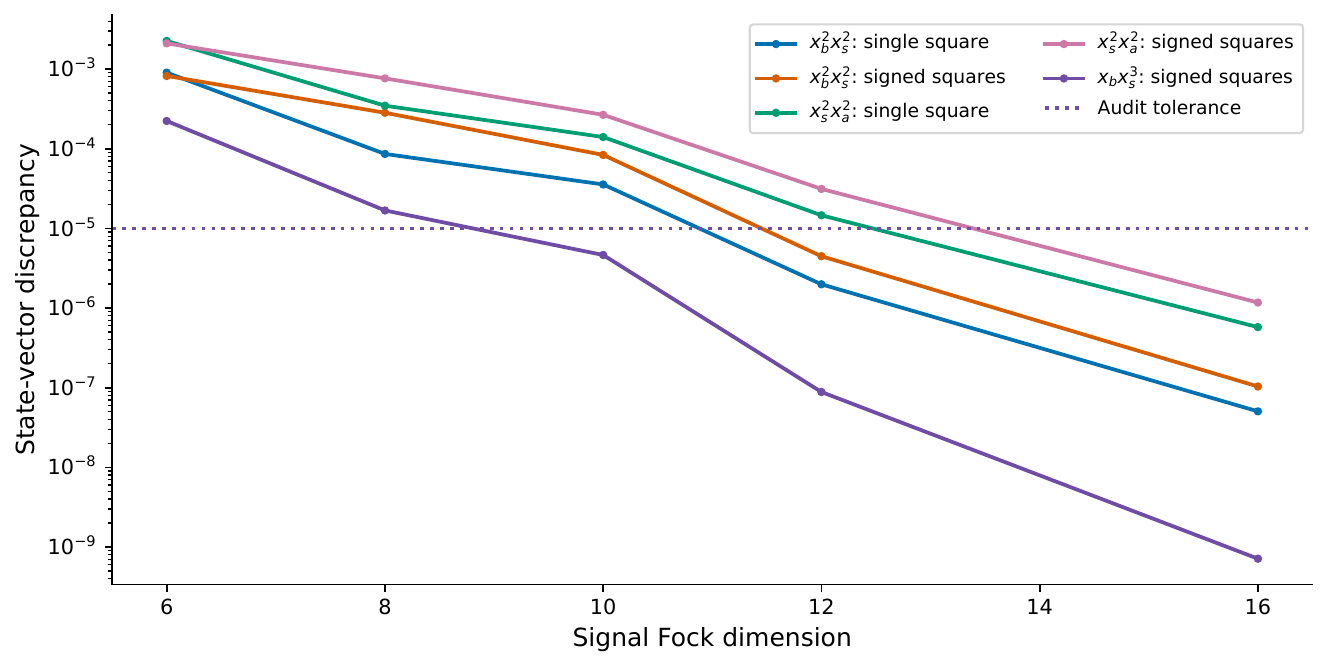}
\caption{Zero-noise convergence of representative
quartic photonic gate constructions.
The horizontal axis gives the retained signal
Fock dimension $d_s$, with the ancilla dimension
increased accordingly, while the vertical axis
shows the state-vector discrepancy between
the compiled and target evolutions.
In the legend, $\hat{x}_b$, $\hat{x}_s$, and
$\hat{x}_a$ denote the bending, symmetric-stretching,
and asymmetric-stretching quadratures, respectively.
For $\hat{x}_b^2\hat{x}_s^2$ and
$\hat{x}_s^2\hat{x}_a^2$, single-square and
signed-square refer to the constructions
$Q_1=\hat{x}_i\hat{x}_j$ and
$Q_\pm=(\hat{x}_i^2\pm\hat{x}_j^2)/2$,
respectively.
The $\hat{x}_b\hat{x}_s^3$ interaction uses
$Q_\pm=(\hat{x}_b\hat{x}_s\pm\hat{x}_s^2)/2$.
The dotted horizontal line indicates the
numerical audit tolerance of $10^{-5}$.
The results assess finite-cutoff gate-synthesis
accuracy in the absence of hardware noise.}

\label{fig:supp-gate-audit}
\end{figure}

Moreover, Figure \ref{fig:supp-gate-audit} shows the
zero-noise convergence of representative quartic
gate constructions as the signal and ancilla Fock
dimensions increase. All curves exhibit decreasing
state-vector discrepancies, reflecting the reduction
of finite-cutoff errors in the optical gate sequences.
The single-square constructions converge faster than
the corresponding signed-square realizations,
consistent with their shorter ancillary gate sequences.
Physically, finite truncation modifies the ancillary
commutation relations and prevents exact phase-space
loop closure. At the largest examined cutoff, all
constructions satisfy the audit tolerance.
These results validate the numerical consistency
of the ideal gate synthesis, but not the accuracy
of the complete noisy simulation.

\section{Ramsey frequency uncertainty and measurement costs}
\label{sec:ramsey}
Ramsey interferometry provides a phase-sensitive
method for estimating vibrational transition
frequencies from quantum coherence \cite{Ramsey1950}. In the water
benchmark, an initial superposition of the
vibrational ground state $|g\rangle$ and an
excited state $|e_\ell\rangle$ accumulates a
relative phase determined by their energy
difference. The phase evolution of the coherence
$z_\ell(t)$, defined in Eq. \eqref{eq:coherence} of the main
text, therefore provides an estimate of the
anharmonic transition frequency. This approach
is particularly useful for assessing how
photonic hardware noise affects both vibrational
coherence and the accumulated molecular phase.

To quantify the numerical uncertainty of the
Ramsey phase-slope estimator, we define the
least-squares fitting weights
\begin{equation}
w_k^{\rm fit}=
\frac{t_k-\bar t}
{\sum_j(t_j-\bar t)^2}
\end{equation}
where $t_k$ denotes the sampled molecular
propagation time, $\bar t$ is the mean of
the sampled times, and $j$ indexes all
time points included in the linear fit.
The weights $w_k^{\rm fit}$ determine the
contribution of each measured coherence
phase to the estimated transition frequency.

Let $\tilde z_k$ denote the coherence obtained
from the unnormalized approximate density
operator and $\delta_k$ its trace deficit.
Since the omitted density contribution is
positive semidefinite, its contribution to the
normalized coherence satisfies
$|z_k-\tilde z_k|\leq\delta_k$.
The resulting bounds on the coherence phase
and fitted transition wavenumber are
\begin{equation}
\begin{aligned}
&|z_k-\tilde z_k|\leq\delta_k\\
&\beta_k=\arcsin\left(
\frac{\delta_k}{|\tilde z_k|}
\right)\\
&\epsilon_{\rm tr}
=\frac{\sum_k|w_k^{\rm fit}|\beta_k}
{2\pi c_{\rm fs}}
\end{aligned}
\label{eq:Ramsey-bound}
\end{equation}
Here, $\beta_k$ bounds the phase error at
time $t_k$, while $\epsilon_{\rm tr}$ bounds
the corresponding error in the fitted transition
wavenumber, expressed in $\mathrm{cm}^{-1}$.
The phase bound requires
$\delta_k<|\tilde z_k|$ and a consistent
unwrapped phase branch connected to $z(0)=1$. Eq. \eqref{eq:Ramsey-bound} bounds the
finite-channel numerical uncertainty of the
Ramsey frequency estimator. It does not include
Fock-cutoff errors, molecular-model inaccuracies,
statistical measurement errors, or experimental
uncertainties. Furthermore, the short-time
Ramsey estimate characterizes the accumulated
coherence phase rather than a fully resolved
vibrational spectrum.

The Ramsey frequencies reported in the main text
are obtained from simulated coherence expectation
values rather than finite-shot measurements.
To estimate the measurement resources required
for an experimental implementation, we consider
the Hermitian coherence observables
\begin{equation}
\begin{aligned}
\hat X_\ell &=
|e_\ell\rangle\langle g|
+|g\rangle\langle e_\ell|\\
\hat Y_\ell &=
i\left(
|e_\ell\rangle\langle g|
-|g\rangle\langle e_\ell|
\right)
\end{aligned}
\end{equation}
Their expectation values determine the complex
Ramsey coherence,
$z_\ell=\langle\hat X_\ell\rangle
+i\langle\hat Y_\ell\rangle$.
Both observables have measurement outcomes
bounded between $-1$ and $1$.
For $n_{\rm time}$ sampled times and
$n_{\rm shot}$ independent measurements of
each observable per time point, Hoeffding's
inequality and a union bound give, with
probability at least $1-p_{\rm fail}$
\begin{equation}
|\hat z_k-z_k|
\leq
\sqrt{
\frac{4\ln(4n_{\rm time}/p_{\rm fail})}
{n_{\rm shot}}
}
\label{eq:ramsey-shot-bound}
\end{equation}
Here, $\hat z_k$ is the finite-shot estimate,
$z_k$ is the corresponding exact coherence,
and $p_{\rm fail}$ is the maximum probability
that the simultaneous bound is violated.
Combining this sampling allowance with the
numerical trace-deficit bound in
Eq. \eqref{eq:Ramsey-bound} gives conservative
frequency-precision estimates, provided the
combined coherence error remains smaller
than the coherence magnitude and the phase
branch is unambiguous.

Table \ref{tab:ramsey-diagnostics} summarizes
the numerical stability and measurement requirements
of the Ramsey frequency estimates for
$p_{\rm fail}=0.05$ and $n_{\rm time}=11$.
The Fock-cutoff sensitivity $\delta_d$ ranges
from $0.020$ to $3.311\,\mathrm{cm}^{-1}$,
whereas optical-substep refinement produces
substantially smaller deviations,
$\delta_s\leq 0.005\,\mathrm{cm}^{-1}$.
The fitting-window sensitivity $\delta_w$
ranges from $0.288$ to $1.990\,\mathrm{cm}^{-1}$,
indicating an additional limitation of the
short-time phase-slope estimates.
For $10^6$ measurements per quadrature and time point,
the combined finite-channel and statistical
uncertainty bounds remain approximately
$82$-$92\,\mathrm{cm}^{-1}$.
Achieving a $10\,\mathrm{cm}^{-1}$ bound from
these two contributions requires approximately
$4.69\times10^8$--$1.70\times10^9$ shots per
measurement setting for the three fundamental
transitions. For the $(020)$ and $(110)$ transitions,
this target remains unresolved because the
finite-channel uncertainty alone exceeds the
specified threshold.
These conservative estimates highlight the
substantial measurement resources required
for precise vibrational spectroscopy and do not
represent optimal measurement costs.
They also exclude additional uncertainties
associated with state preparation, readout,
and molecular-model accuracy.

Independent measurements of both Ramsey
quadratures at $n_{\rm time}=11$ time points
require $2n_{\rm time}n_{\rm shot}$ state
preparations per transition.
With 242 cubic-phase operations per molecular
propagation step, the corresponding total
gate-execution cost is
\begin{equation}
N_3^{\rm meas}
=2n_{\rm shot}\sum_{k=0}^{10}242k
=26620n_{\rm shot}
\end{equation}
This estimate excludes state-preparation,
measurement, and feedforward overheads.
In particular, preparation and readout in
the vibrational CI eigenbasis are assumed
ideal and remain outside the reported
photonic resource budget.

\begin{table*}[t]\centering\small\renewcommand{\arraystretch}{1.15}
\caption{Ramsey frequency uncertainties for water
(in $\mathrm{cm}^{-1}$). Here, $\delta_d$ and
$\delta_s$ measure changes under Fock-cutoff
and optical-substep refinement, respectively,
while $\delta_w$ compares phase slopes from the
two halves of the propagation interval.
$\epsilon_{10^6}$ combines finite-channel and
95\% statistical uncertainty bounds for $10^6$
shots per measurement setting, and $N_{10}$
is the sufficient shot count per setting for a
$10\,\mathrm{cm}^{-1}$ precision bound.
Other numerical and readout errors are excluded.}
\label{tab:ramsey-diagnostics}
\setlength{\tabcolsep}{10pt}
\renewcommand{\arraystretch}{1.4}
\begin{tabular}{|cccccc|}
\hline
Transition & $\delta_d$ & $\delta_s$ & $\delta_w$ & $\epsilon_{10^6}$ & $N_{10}/10^6$\\
\hline
\hline
$010$ & 0.020 & 0.001 & 0.667 & 83.2 & 1029.5\\
$100$ & 2.767 & 0.005 & 1.990 & 82.0 & 468.9\\
$001$ & 1.485 & 0.000 & 0.899 & 83.7 & 1702.4\\
$020$ & 1.373 & 0.000 & 0.856 & 87.5 & unresolved\\
$110$ & 3.311 & 0.000 & 0.288 & 91.8 & unresolved\\
\hline
\end{tabular}
\end{table*}

\section{Numerical stability of photonic circuit selection}
\label{sec:Numerical_stability}
The two competing photonic implementations are
evaluated under identical synthetic hardware-noise
conditions. Table \ref{tab:water-stability}
examines the sensitivity of their full-circuit
validation errors to the signal and ancilla Fock
dimensions and the retained density-matrix rank.
The different rows represent numerical refinements
of the same physical noise model. The reported
intervals bound omitted positive Kraus contributions
and low-rank truncation errors within each finite
representation, while $J_{\rm app}$ denotes the
trace-normalized approximate score.
The uncertainty intervals overlap for both
numerical representations, and the ordering of
the approximate scores changes with numerical
refinement. Consequently, the present results
do not establish that the selected circuit
outperforms the minimum-resource implementation.
A conclusive comparison requires simultaneous
refinement of the Fock cutoffs and retained rank,
followed by complete noisy propagation of both
circuits under identical hardware conditions.

The physical distinction between the two
implementations can be understood through
ancilla-mediated information leakage. For
coordinate configurations related by
$x_b\rightarrow -x_b$, the single-square
construction satisfies
$Q_1(x_b,x_s)-Q_1(-x_b,x_s)=2x_bx_s$,
leading to the coherence-suppression exponent
$D_{Q_1}=2\Lambda_1 x_b^2x_s^2$ as given in Eq. \eqref{noise:exposure}.
In contrast, the signed-square operators
$Q_\pm$ are invariant under this transformation,
giving $D_{Q_\pm}=0$ for the corresponding
ancilla-only loss model. This illustrates how
equivalent ideal interactions can expose
different molecular-coordinate information
to the environment. However, the resulting
noise sensitivity must be determined from
the complete elementary-gate simulations.

For numerical verification, both circuit candidates
were independently propagated through eight paired
ten-step calculations, including validation and
held-out states, rank refinements, and optical-integration
checks. An additional high-cutoff one-step calculation
reproduced the corresponding saved observables
within $1.3\times10^{-13}$, confirming numerical
consistency between independent executions.
These checks support reproducibility but do not
establish complete Fock-space convergence or
a definitive accuracy advantage of the selected circuit.

\begin{table*}[t]\centering\small\renewcommand{\arraystretch}{1.2}
\caption{Numerical stability of photonic circuit
selection under Fock-space and density-rank
refinement. Here, $d_s$ and $d_a$ denote the
signal and ancilla Fock dimensions, respectively,
and $r$ is the retained density-matrix rank.
The $J_{\rm hw}$ intervals bound omitted
Kraus and low-rank contributions within each
finite-dimensional model, while $J_{\rm app}$
is the trace-normalized approximate error.
The overlapping intervals and changing
approximate score ordering prevent a
conclusive ranking of the two circuits.}
\label{tab:water-stability}
\setlength{\tabcolsep}{10pt}
\renewcommand{\arraystretch}{1.5}
\begin{tabular}{|cccc|}
\hline
$(d_s,d_a,r)$ & Circuit & $J_{\rm hw}$ & $J_{\rm app}$\\
\hline
\hline
$(10,16,4)$ & $Q_1$ & $[0.000411,0.005227]$ & $0.000686$\\
$(10,16,4)$ & $Q_\pm$ & $[0.000377,0.004733]$ & $0.000662$\\
$(8,12,8)$ & $Q_1$ & $[0.000716,0.000981]$ & $0.000789$\\
$(8,12,8)$ & $Q_\pm$ & $[0.000743,0.001020]$ & $0.000820$\\
\hline
\end{tabular}
\end{table*}

\section{Independent validation of noisy photonic implementations}
\label{sec:supp-extended-noise}
The independent comparison uses the same three-mode
water Hamiltonian, molecular timestep
$\Delta t=0.1\,\mathrm{fs}$, ten-step propagation
protocol, and synthetic hardware-noise parameters.
The two circuits differ only in the realization
of the quartic interaction $\hat x_b^2\hat x_s^2$:
the single-square construction
$Q_1=\hat x_b\hat x_s$ and the signed-square
construction $Q_\pm=(\hat x_b^2\pm\hat x_s^2)/2$.
The latter was selected by the compiler, while
the independent calculations evaluate both
fixed implementations without repeating the
circuit search. Each uses three signal modes,
one interaction ancilla, and one separately
budgeted cubic-resource mode. Their respective
resource costs are $(2100,2420)$ cubic-phase
calls, $(6250,6290)$ Gaussian gates, and
serial depths $(8350,8710)$, corresponding to
optical latencies of $(8.35,8.71)\,\mu\mathrm{s}$
for a $1\,\mathrm{ns}$ elementary-gate duration as given in Table \ref{tab:water-candidates}.
Resource preparation, measurement, and
feedforward overheads are excluded.

The complete noisy circuits are evaluated
using the mean absolute error $J_{\rm CI}$
of the molecular observables
$O\in\{S,N_b,N_s,N_a\}$ relative to
vibrational CI for the same Hamiltonian.
Table~\ref{tab:water-validation-S5} reports
the independently computed validation errors
for both photonic implementations at different
Fock-space dimensions and retained ranks,
together with their paired difference
$\Delta J_{\rm CI}=J_{\rm NAPIC}-J_{\rm min}$.
Here, $J_{\rm min}$ and $J_{\rm NAPIC}$
denote the observable errors relative to
vibrational CI for the minimum-resource
($Q_1$) and NAPIC-selected ($Q_\pm$)
implementations, respectively.
The reported intervals account for omitted
Kraus contributions and low-rank compression
through the trace deficit $\delta_{\rm tr}$,
as described in Eq.~\eqref{eq:trace-enclosure}.
They do not bound Fock-cutoff errors,
finite-dimensional ideal-gate discrepancies,
measurement uncertainty, or hardware-calibration
errors. Since all intervals for
$\Delta J_{\rm CI}$ contain zero, the numerical
results do not establish a conclusive
accuracy advantage for the selected circuit.

\begin{table*}[t]
\centering\footnotesize
\renewcommand{\arraystretch}{1.16}
\caption{Independently executed ten-step validation score intervals relative
to vibrational CI. Each row specifies signal Fock dimension $d_s$, ancilla dimension
$d_a$, retained rank $R$, and number of optical substeps $s$. The final
column is the conservative interval for $J_{\rm NAPIC}-J_{\rm min}$.
Uncertainties here bound omitted finite-channel branches, not the infinite
bosonic limit. 
The minimum-resource and NAPIC-selected circuits
use the single-square ($Q_1$) and signed-square
($Q_\pm$) constructions, respectively.
}
\label{tab:water-validation-S5}
\setlength{\tabcolsep}{10pt}
\renewcommand{\arraystretch}{1.5}
\begin{tabular}{|cccc|}
\hline
$(d_s,d_a,R,s)$ & Minimum-resource & NAPIC & $\Delta J_{\rm CI}$\\\hline
$(4,6,4,1)$ & $[0.002203,0.003977]$ & $[0.002282,0.003900]$ & $[-0.001695,0.001698]$\\
$(4,6,8,1)$ & $[0.003150,0.003254]$ & $[0.003095,0.003206]$ & $[-0.000160,0.000057]$\\
$(5,8,8,1)$ & $[0.001448,0.001643]$ & $[0.001459,0.001671]$ & $[-0.000184,0.000224]$\\
$(5,8,12,1)$ & $[0.001487,0.001546]$ & $[0.001499,0.001569]$ & $[-0.000047,0.000082]$\\
$(5,8,20,1)$ & $[0.001497,0.001519]$ & $[0.001509,0.001535]$ & $[-0.000009,0.000038]$\\
\hline
\end{tabular}
\end{table*}

To examine the performance of both photonic
implementations beyond the validation states,
we consider the independent held-out states
$|110\rangle$ and $|020\rangle$, with mode
ordering $(b,s,a)$. Both circuits are propagated
over ten molecular steps under identical
hardware-noise conditions. Table \ref{tab:merged-heldout} reports
the corresponding observable errors and their
sensitivity to numerical refinement.
At the highest completed paired held-out
setting, $(d_s,d_a,R,s)=(8,12,8,1)$, the
difference between the selected and
minimum-resource implementations satisfies
\begin{equation}
J_{\rm NAPIC}-J_{\rm min}
\in[-6.3718\times10^{-4},\,
6.7215\times10^{-4}]
\end{equation}
Since this interval contains zero, neither
implementation demonstrates a conclusive
accuracy advantage.

Table \ref{tab:merged-diagnostics} further examines the numerical
equivalence of the two constructions and
their maximum trace deficits. At the same
Fock dimensions and retained rank, the
maximum zero-noise observable discrepancy is
$7.56\times10^{-8}$ for the validation states
and $6.74\times10^{-4}$ for the held-out states.
Although the target quartic interactions are
algebraically identical, finite Fock-space
truncation introduces implementation-dependent
errors. These discrepancies must be controlled
before attributing small differences in noisy
observable errors to physical noise sensitivity.

The importance of Fock-space truncation is
also reflected in the intermediate photon-number
populations. The maximum population in the two
highest retained signal levels decreases from
approximately $7.6\%$ at $d_s=4$ and $2.2\%$
at $d_s=5$ to $0.16\%$ at $d_s=8$ and
$0.016\%$ at $d_s=10$ in the earlier numerical
runs. These populations indicate cutoff
sensitivity but do not provide rigorous
truncation-error bounds. Increasing the
retained rank at $d_s=5$ reduces the channel
trace deficit while leaving an ideal-circuit
discrepancy of approximately $7.53\times10^{-4}$.
At $(d_s,d_a,R,s)=(5,8,20,1)$, the
finite-channel hardware-error intervals
$[0.000794,0.000816]$ and
$[0.000823,0.000848]$ favor the
minimum-resource and selected implementations,
respectively. However, this ordering is
specific to the finite numerical representation
and does not establish superiority in the
converged bosonic limit.
Overall, the independent comparisons confirm
that equivalent quartic interactions can
exhibit implementation-dependent errors,
but the available numerical precision
does not establish an accuracy advantage
for the selected circuit.

\begin{table*}[t]
\centering\footnotesize
\renewcommand{\arraystretch}{1.16}
\caption{Paired ten-step errors on two independent held-out water states,
relative to the same-polynomial vibrational CI. The optical-substep comparison is performed
at fixed finite cutoffs and retained rank.}
\label{tab:merged-heldout}
\setlength{\tabcolsep}{10pt}
\renewcommand{\arraystretch}{1.5}
\begin{tabular}{|cccc|}
\hline
$(d_s,d_a,R,s)$ & Minimum-resource & NAPIC & $\Delta J_{\rm CI}$\\
\hline
\hline
$(5,8,8,1)$ & $[0.003930,0.004396]$ & $[0.003828,0.004350]$ & $[-0.000567,0.000420]$\\
$(5,8,8,2)$ & $[0.003928,0.004390]$ & $[0.003825,0.004344]$ & $[-0.000565,0.000416]$\\
$(8,12,8,1)$ & $[0.001470,0.002086]$ & $[0.001449,0.002142]$ & $[-0.000637,0.000672]$\\
\hline
\end{tabular}
\end{table*}

\begin{table*}[t]\centering\small
\renewcommand{\arraystretch}{1.15}
\caption{Numerical checks of ideal-gate
equivalence and noisy-channel truncation
for the two photonic implementations.
The ideal discrepancy is the maximum
absolute difference between their noiseless
molecular observables, while the maximum
trace deficit quantifies omitted Kraus
contributions and low-rank compression.
The labels {\it Val.} and {\it Test} denote
validation and held-out states, respectively.
Both diagnostics are evaluated within
finite Fock-space representations and
do not establish convergence to the
full bosonic Hilbert space.}
\label{tab:merged-diagnostics}
\setlength{\tabcolsep}{10pt}
\renewcommand{\arraystretch}{1.5}
\begin{tabular}{|cccc|}
\hline
Ensemble & $(d_s,d_a,R)$ & Ideal mismatch & Max. trace deficit\\
\hline
\hline
Val. & $(4,6,4)$ & $7.583e-04$ & $1.350e-03$\\
Val. & $(4,6,8)$ & $7.583e-04$ & $1.117e-04$\\
Val. & $(5,8,8)$ & $7.526e-04$ & $1.891e-04$\\
Val. & $(5,8,20)$ & $7.526e-04$ & $2.464e-05$\\
Val. & $(8,12,8)$ & $7.562e-08$ & $6.128e-06$\\
Test & $(5,8,8)$ & $2.270e-03$ & $4.112e-04$\\
Test & $(8,12,8)$ & $6.735e-04$ & $3.227e-04$\\
\hline
\end{tabular}
\end{table*}

\begin{figure*}[t]\centering
\includegraphics[width=0.7\textwidth]{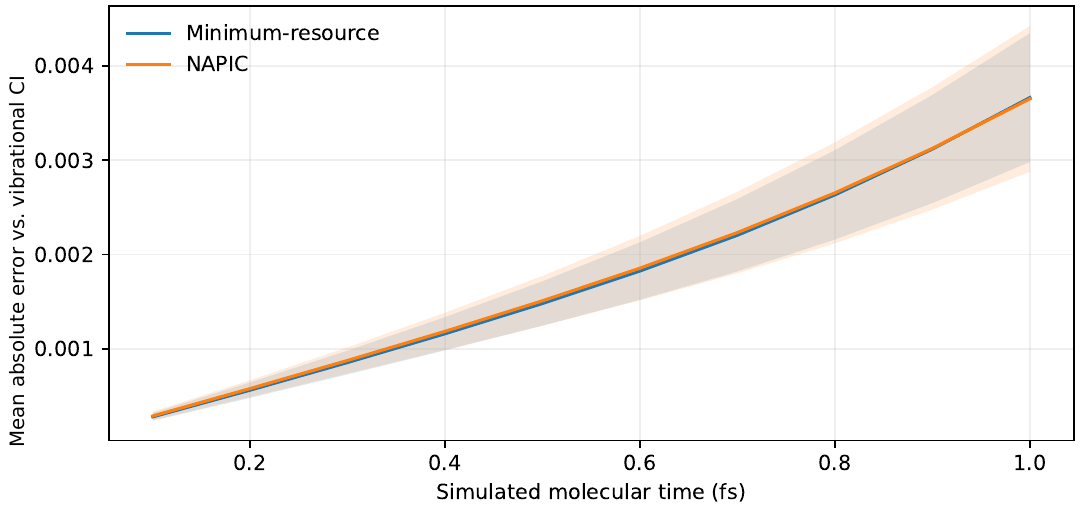}

\caption{Time-dependent errors in the noisy
photonic simulation of water vibrational
dynamics for independent held-out states.
The curves show the mean absolute deviations
of the two photonic implementations from
the same vibrational CI reference over ten
molecular propagation steps. These deviations
reflect accumulated photonic implementation
errors. Shaded regions represent finite-channel
numerical uncertainty arising from omitted
Kraus contributions and low-rank truncation;
they do not include Fock-cutoff, statistical,
or hardware-calibration uncertainties.}
\label{fig:supp-paired-time}
\end{figure*}

Finally, Figure \ref{fig:supp-paired-time}
shows the time-dependent molecular-observable
errors of the two noisy photonic implementations
relative to vibrational CI for the independent
held-out states. Both errors increase over the
simulated molecular evolution, reflecting the
accumulation of deviations during successive
photonic propagation steps. Physically, photon
loss, finite-resource cubic-gate noise, and
control imperfections can alter vibrational
populations and coherences, even though the
two circuits implement the same ideal molecular
Hamiltonian. The nearly overlapping trajectories
indicate that the different intermediate optical
states and gate sequences do not produce a
numerically resolved difference in molecular
accuracy over the examined interval. The shaded
regions represent finite-channel numerical
uncertainty and exclude Fock-space truncation
and statistical errors. Thus, the figure
illustrates the importance of evaluating
complete noisy molecular dynamics rather than
isolated gate-level noise mechanisms, while
providing no conclusive evidence of superiority
for the selected implementation.

\end{document}